\documentclass[superscriptaddress,amsmath,amssymb,longbibliography,nofootinbib,secnumarabic]{revtex4-2}
\usepackage{array}[=2016-10-06]
\usepackage[margin=25mm]{geometry}
\usepackage[T1]{fontenc}
\usepackage{lmodern,microtype}
\usepackage{amsmath,amssymb,amsthm,mathtools,booktabs}
\usepackage{xcolor,graphicx,tikz}
\usetikzlibrary{arrows.meta}
\usepackage[colorlinks=true,linkcolor=blue!42!black,citecolor=blue!42!black,urlcolor=blue!45!black,pdfauthor={Dominic W. Berry, Abhishek S. Rawat, Sophia Simon and Guang Hao Low},pdftitle={Linear-query unitary synthesis with a classically computable Boolean oracle}]{hyperref}
\usepackage{bookmark}\makeatletter\newcommand{\pdfactual}[2]{\ifdefined\pdfliteral\pdfliteral direct{/Span <</ActualText <#1>>> BDC}#2\pdfliteral direct{EMC}\else#2\fi}\newcommand{\@revop}[3]{\mathpalette\@revop@{{#1}{#2}{#3}}}\def\@revop@#1#2{\@revop@@#1#2}\def\@revop@@#1#2#3#4{\setbox\z@\hbox{$\m@th#1#4$}\dimen@\wd\z@\hbox{\pdfactual{#2}{\box\z@}\kern-\dimen@\rlap{\pdfactual{FEFF}{$\m@th#1#3$}}\kern\dimen@}}\renewcommand{\ne}{\mathrel{\@revop{FEFF2260}{\not}{=}}}\renewcommand{\mapsto}{\mathrel{\@revop{FEFF21A6}{\mapstochar}{\rightarrow}}}\renewcommand{\longmapsto}{\mathrel{\@revop{FEFF27FC}{\mapstochar}{\longrightarrow}}}\newcommand{\pdfnorm}[1]{\hbox{\nulldelimiterspace0pt\pdfactual{FEFF2225}{$\displaystyle#1$}}}\newcommand{\pdfabs}[1]{\hbox{\nulldelimiterspace0pt\pdfactual{FEFF007C}{$\displaystyle#1$}}}\let\orig@upbracefill\upbracefill\def\upbracefill{\pdfactual{FEFF23DF}{\orig@upbracefill}}\makeatother

\newcommand{\ket}[1]{| #1 \rangle}
\newcommand{\bra}[1]{\langle #1 |}
\newcommand{\norm}[1]{\lVert #1\rVert}
\newcommand{\eps}{\varepsilon}
\newcommand{\poly}{\operatorname{poly}}
\newcommand{\Tr}{\operatorname{Tr}}
\newcommand{\diag}{\operatorname{diag}}
\newcommand{\Ein}{\mathcal E}
\newcommand{\Rout}{\mathcal R}
\newtheorem{theorem}{Theorem}[section]
\newtheorem{lemma}[theorem]{Lemma}
\newtheorem{proposition}[theorem]{Proposition}
\newtheorem{corollary}[theorem]{Corollary}
\numberwithin{equation}{section}

\renewcommand{\thesection}{\arabic{section}}

\makeatletter
\let\releaseappendix\appendix
\renewcommand{\appendix}{\releaseappendix\renewcommand{\theequation}{\thesection.\arabic{equation}}\renewcommand{\thesubsection}{\thesection.\arabic{subsection}}\renewcommand{\thesubsubsection}{\thesubsection.\arabic{subsubsection}}}
\renewcommand{\l@section}{\@dottedtocline{1}{0em}{2.3em}}
\renewcommand{\l@subsection}{\@dottedtocline{2}{2.3em}{3.2em}}
\renewcommand{\l@subsubsection}{\@dottedtocline{3}{5.5em}{4em}}
\makeatother
\newcommand{\MQ}{\affiliation{School of Mathematical and Physical Sciences, Macquarie University, Sydney, NSW 2109, Australia}}
\newcommand{\UQ}{\affiliation{School of Electrical Engineering and Computer Science, University of Queensland, Brisbane, QLD 4072, Australia}}
\newcommand{\google}{\affiliation{Google Quantum AI, Venice, CA 90291, United States}}

\begin{document}
\title{Linear-query unitary synthesis with a classically computable Boolean oracle}
\author{Dominic W. Berry}\email{dominic.berry@uq.edu.au}
\MQ\UQ
\author{Abhishek S. Rawat}\MQ
\author{Sophia Simon}\UQ
\author{Guang Hao Low}\google

\begin{abstract}
Aaronson and Kuperberg asked whether a polynomial-time quantum algorithm can implement any $n$-qubit unitary to constant error given access to a suitably chosen oracle.
After more than 20 years OpenAI solved this problem, proving that such a circuit exists.
However, the choice of construction uses $\mathcal{O}(n^{52})$ queries and $\mathcal{O}(n^{10})$ qubits, which is impractically large.
Moreover, they do not specify an efficient classical procedure for constructing the oracle.
We solve these problems, giving a scheme that requires only $\mathcal{O}(n)$ queries and $\mathcal{\widetilde O}(n^2)$ qubits, along with an efficient classical algorithm to construct the oracle.
More specifically, for $N=2^n$ the classical complexity is $\mathcal{O}(N^3 n^4)$ at fixed accuracy.
For arbitrary accuracy there are moderate polynomial factors in $\log(1/\eps)$.
\end{abstract}

\maketitle\bookmarksetup{startatroot}

{\small\let\releasenumberline\numberline\renewcommand{\numberline}[1]{\if\relax\detokenize{#1}\relax\else\releasenumberline{#1}\fi}
\tableofcontents}

\section{Introduction}\label{sec:introduction}

Unitary synthesis asks how to implement a given quantum operation from a classical description. Given a unitary $U$ on $n$ qubits, with matrix dimension $N=2^n$, the goal is to implement $\ket\psi\longmapsto U\ket\psi$
for an unknown input state, to within a requested error $\eps$.
In the oracle formulation of this task, the quantum circuit obtains information about $U$ by coherently querying a Boolean function $f\colon\{0,1\}^m\to\{0,1\}$ via the oracle operation
\begin{equation}
 O_f\ket{a,b}=\ket{a,b\oplus f(a)}.
 \label{eq:introoracle}
\end{equation}
For a fixed number of qubits and requested accuracy, the surrounding quantum circuit is the same for every target unitary. All dependence on $U$ enters through $f$.

An early motivation for this task came from state preparation.
In 2002, Grover and Rudolph gave a state preparation method that prepares one qubit at a time, choosing its rotation angle according to the values of the preceding qubits~\cite{gr}. If a suitably chosen oracle supplies these angles, each step takes only a constant number of queries. One can therefore prepare the state with $\mathcal{O}(n)$ queries even though specifying all the angles explicitly can require exponentially many bits.
In 2006, Aaronson and Kuperberg asked whether a polynomial number of queries would also suffice for unitary synthesis.
More precisely, they asked whether every $n$-qubit unitary can be approximated by a polynomial-time quantum algorithm given access to a suitably chosen Boolean oracle~\cite[Section~7]{ak}. This question was subsequently highlighted among open problems in quantum query complexity~\cite{aaronsonqueries}.

After this being an open question for about 20 years, OpenAI solved it in October 2026~\cite{openai}.
However, their method has poor scaling, with the published parameter choices giving upper bounds of $\mathcal{O}(n^{52})$ Boolean queries and $\mathcal{O}(n^{10})$ total qubits, as derived in Appendix~\ref{app:release-count}.
Moreover, although their circuit can be generated uniformly, their proof does not give an efficient classical algorithm for choosing its target-dependent oracle.
Their theorem is also stated only for constant error.
We achieve four advances simultaneously: an explicit deterministic classical compiler and evaluator, arbitrary requested accuracy, $\mathcal{O}(n)$ quantum queries independent of that accuracy, and a total qubit count of $\mathcal{O}(n^2\log n)$ at fixed accuracy\footnote{We write $\log$ for the base-two logarithm and $\ln$ for the natural logarithm.}.

The choice of $f$ is central to achieving this query bound. We design the encoding of the classical information together with the quantum circuit, so that each query supplies information in a form the circuit can use efficiently. Section~\ref{ov:sec:oracleaccess} explains this encoding and how the circuit accesses it.

Our classical input is a dense list of sufficiently accurate approximations to the entries of $U$. Our output is a Boolean circuit that evaluates $f$ on any supplied input string. We construct this Boolean circuit deterministically. At fixed accuracy,
constructing the circuit and writing its gate list takes
\begin{equation}
 \mathcal{O}\!\left(N^3 n^4\right)
 \label{eq:introclassicalcost}
\end{equation}
classical bit operations using schoolbook arithmetic.
Theorem~\ref{thm:refined} gives the bounds at arbitrary accuracy.

\begin{table}[tbh]
\centering\small
\renewcommand{\arraystretch}{1.2}
\begin{tabular*}{\linewidth}{@{}l@{\extracolsep{\fill}}cc@{}}
\toprule
Resource & Arbitrary accuracy & Fixed accuracy \\
\midrule
Boolean oracle queries
  & $\mathcal{O}(n)$ & $\mathcal{O}(n)$ \\
Total qubits (including oracle registers)
  & $\mathcal{O}\!\left(n^2\log(n/\eps)\right)$
  & $\mathcal{O}(n^2\log n)$ \\
Elementary gates outside the oracle
  & $\mathcal{O}\!\left([n^2+\log\log(n/\eps)]\log(n/\eps)\right)$
  & $\mathcal{O}(n^2\log n)$ \\
Boolean gates in the evaluator for $f$
  & $\mathcal{O}\!\left(N^2[N+\log(1/\eps)]\log^2(N/\eps)\right)$
  & $\mathcal{O}(N^3 n^2)$ \\
Time to evaluate $f$ on one input
  & $\mathcal{O}\!\left(N^2[N+\log(1/\eps)]\log^2(N/\eps)
      \log\bigl(N\log(1/\eps)\bigr)\right)$
  & $\mathcal{O}(N^3 n^3)$ \\
Time to generate the gate list for $f$
  & $\mathcal{O}\!\left(N^2[N+\log(1/\eps)]\log^2(N/\eps)
      \log^2\bigl(N\log(1/\eps)\bigr)\right)$
  & $\mathcal{O}(N^3 n^4)$ \\
\bottomrule
\end{tabular*}
\caption{Resource bounds for deterministic synthesis of an $n$-qubit
unitary, with $N=2^n$ and diamond-norm error $0<\eps\le 1/2$.
The quantum circuit counts $O_f$ as one query and uses only
$H$, $T$, $T^\dagger$ and CNOT outside the oracle. Its qubit count includes
the data, work and oracle-query registers.
The classical times are in bit operations: evaluation reads the explicit
gate list for $f$ on one input, and generation includes writing the list.
The classical bounds use schoolbook arithmetic and include the costs of accessing and writing the gate indices, as detailed in Appendix~\ref{subsec:cubic-bits}.}
\label{tab:general}
\end{table}

After discarding the work registers, the implemented operation approximates the channel $\rho\mapsto U\rho U^\dagger$ to diamond-norm error at most $\eps$. Thus the guarantee also applies when the input is entangled with an arbitrary reference system. Appendix~\ref{app:model} gives the precise error conventions.

The total qubit count includes the data register and all simultaneously live work and oracle-query registers. Implementing $O_f$ reversibly would require additional gates and workspace for evaluating $f$. We count each use of $O_f$ as one query and give the classical resources for its evaluator separately in Table~\ref{tab:general}.

\subsection{Relation to previous work}

A natural starting point for implementing $U$ is to prepare its columns. Each column $U\ket j$ is a normalised state, so preparing it from a fixed initial state is an instance of state synthesis. Irani, Natarajan, Nirkhe, Rao and Yuen studied constant-query constructions in polynomial space~\cite{irani}, and Rosenthal subsequently obtained polynomial-time state synthesis with a single Boolean query when workspace may be discarded~\cite{rosenthal}. To implement $U$, however, these preparations must combine correctly on an unknown superposition of inputs. Controlled preparation preserves the input index $j$ in a separate register, entangled with the prepared column. Coherently erasing this index is the central difficulty in turning column preparation into unitary synthesis. Section~\ref{sec:overview} explains this obstacle and introduces the approach developed in Sections~\ref{ov:sec:feedback}--\ref{ov:sec:phasepreparation}.

For general unitary synthesis, Rosenthal gave an oracle algorithm with running time $\widetilde{\mathcal{O}}(2^{n/2})$, based on Grover search~\cite{rosenthalunitary}. Lombardi, Ma and Wright proved that one Boolean query cannot suffice in general for polynomial-size circuits~\cite{lmw}. Their result separates state preparation from implementing an operation on an unknown input, but does not give a lower bound matching the linear query count obtained here. Dong, Lombardi and Ma subsequently proved one-query lower bounds for more structured examples, including randomly chosen permutation unitaries, even though these admit efficient two-query implementations~\cite{dlm}. A separate result shows that polynomially many queries to a uniformly random Boolean oracle cannot synthesise a Haar-random unitary~\cite{hrw}.

The number of qubits in the oracle-query registers also matters. Nehoran, Slote and Yuen give a constant-query synthesis algorithm using three diagonal-phase queries, or six Boolean queries, with an oracle interface of size exponential in $n$~\cite{nsy}. Our construction uses more queries while keeping the oracle-query registers, total qubit count and number of gates outside the oracle polynomial in $n+\log(1/\eps)$.

Our construction builds on OpenAI's recursive reduction~\cite{openai}, which expresses unitary synthesis in terms of smaller controlled unitaries and state-preparation operations. To obtain the bounds in Table~\ref{tab:general}, we combine classical algorithms for supplying the required oracle data with a quantum implementation of the reduction that uses only $\mathcal{O}(n)$ queries.

Kretschmer and Tang asked whether unitaries implementable in polynomial quantum space can also be synthesised in polynomial time using a Boolean oracle computable in polynomial space~\cite{kt}. He, Ou and Zhao answer this question affirmatively. Building on OpenAI's recursive construction, they give an arbitrary-precision synthesis procedure and show that polynomial-space-computable matrix entries lead to a polynomial-space-computable oracle~\cite[Theorem~4.6 and Lemma~4.7]{hoz}. This result is a key ingredient in their interactive characterisation of polynomial-space unitary synthesis. Our focus is the classical running time for a supplied dense matrix: we obtain cubic dependence on its dimension deterministically, together with an $\mathcal{O}(n)$ quantum query bound.

\paragraph{Comparison with gate-based synthesis.}
A separate line of work asks how many non-Clifford gates are needed
when no oracle is supplied. The circuit then encodes the target state
or unitary, and the gate count includes the cost of accessing its data.
For preparation of an arbitrary state of dimension $N$, Low, Kliuchnikov
and Schaeffer obtained a $T$ count of
$\widetilde{\mathcal{O}}(\sqrt{N})$ at fixed accuracy using ancillary
qubits~\cite{lowqrom}. Berry et al.\ improved the Toffoli count of this
approach~\cite{berryRapid2025}\footnote{With all rotation
angles specified to $b$ bits, the leading cost in Appendix~C of
that work is $\sqrt{8Nb}$ Toffoli gates. To obtain
a strict $\mathcal{O}(\sqrt{N})$ upper bound at fixed total error, assign higher precision
to the earlier rotations, whose lookup tables are smaller. This
precision allocation avoids the extra factor incurred by using the
same precision for every rotation.}.
Gosset, Kothari and Wu proved the
stronger result that the optimal $T$ count is
$\Theta\big(\sqrt{N\log(1/\eps)}+\log(1/\eps)\big)$
for target error $\eps$, both for state preparation and for
diagonal-unitary synthesis~\cite{gkw}.

For a general unitary of dimension $N$, Low, Kliuchnikov and Schaeffer
obtained a $T$ count of $\widetilde{\mathcal{O}}(N^{3/2})$ at fixed
accuracy~\cite{lowqrom}. Berry et al.\ retained this dimension exponent
while improving the Toffoli count~\cite{berryRapid2025}\footnote{The reduction is about a
factor of seven over the range of dimensions and rotation precisions
tested in Sec.~III.A and Fig.~9 of that work.}.
Subsequent constructions reduced the
exponent: Tan obtained $\widetilde{\mathcal{O}}(N^{4/3})$~\cite{tan},
Yuan, Zhang and Zi obtained $\widetilde{\mathcal{O}}(N^{5/4})$~\cite{yuan},
and Liu et al.\ obtained $\widetilde{\mathcal{O}}(N^{8/7})$~\cite{liu}.

The remainder of this paper is organised as follows. Section~\ref{sec:overview} explains the difficulty of turning state preparation into unitary synthesis. Section~\ref{ov:sec:feedback} reduces the problem to a smaller unitary by feedback, and Section~\ref{ov:sec:phasepreparation} shows how to implement the encodings with only a constant number of queries per level. Section~\ref{ov:sec:assemblyoverview} describes the oracle and derives the resource bounds. Section~\ref{sec:conclusion} discusses tradeoffs and open questions.

The appendices give the formal guarantees and proofs. Appendix~\ref{app:model} states our deterministic theorem. Appendices~\ref{sec:rows}--\ref{sec:assembly} establish correctness and Appendix~\ref{app:refined} proves the resource bounds in Table~\ref{tab:general} and compares them with OpenAI's bounds.

Appendix~\ref{sec:columns} gives gate bounds for preparing columns under additional assumptions. Appendix~\ref{app:scalar} gives a Householder construction using only $\mathcal{O}(n+\log(1/\eps))$ qubits at the cost of $\mathcal{O}(N)$ queries. Appendix~\ref{sec:lean} describes the scope of the Lean formalisation~\cite{formalisation}, and Appendix~\ref{app:subcubic-random} gives a randomised compiler based on fast matrix multiplication.

\section{From state preparation to unitary synthesis}\label{sec:overview}

To understand the synthesis problem, it is useful to begin with an operation that our oracle can supply directly. For a known normalised vector $\ket{a_j}$, let $P_j$ be an ideal state-preparation unitary satisfying $P_j\ket0=\ket{a_j}$. Since only its action on the initial state $\ket0$ is required, we can choose any orthonormal completion of this first column. If $j$ is stored in a separate register, these preparations can be selected coherently:
\begin{equation}
 \ket j\ket0\longmapsto\ket j\ket{a_j}.
 \label{ov:eq:controlledpreparation}
\end{equation}
Preserving the label $j$ keeps the joint outputs orthogonal for different $j$, even when the target states $\ket{a_j}$ are nonorthogonal. We can therefore choose each state-preparation circuit separately. However, because the control register may be in superposition, these circuits must preserve the specified phases of the prepared vectors, including their relative phases across control labels.

In our oracle model, the data for these preparations can be arranged so that each preparation uses two Boolean queries, with polynomially many additional gates in the register lengths and precision. The classical evaluator computes the data needed for the specified vector, and the substantial work this can require is included in the compilation and evaluation bounds in Table~\ref{tab:general}. We first explain how a Boolean query supplies such data, then identify the extra task that separates state preparation from unitary synthesis. Section~\ref{ov:sec:statepreparation} gives the two-query preparation itself.

\subsection{Loading classical data with a Boolean oracle}\label{ov:sec:oracleaccess}

For each control label $c$, the classical evaluator computes a fixed-length binary string $g(c)$ containing the data required by the selected operation. For state preparation, these data include integer interval endpoints and binary data specifying the required rotations. The evaluator may compute an entire vector to determine these data, but the string supplied to the quantum circuit has only polynomially many bits in $n$ and the requested precision.

We need to load these data coherently and erase them after use. If $g(c)$ has $\ell$ bits, we therefore implement the reversible lookup
\begin{equation}
 \ket c\ket y\longmapsto\ket c\ket{y\oplus g(c)}.
 \label{ov:eq:word}
\end{equation}
When the second register starts in zero, this loads $g(c)$. Applying the same operation again erases the loaded string.

We can implement this lookup with a single Boolean query because the compiler chooses how the data are encoded. To make this explicit, let the oracle input consist of the data-selection label $c$ and an additional $\ell$-bit mask $y$, and define
\begin{equation}
 f(c,y):=g(c)\cdot y\pmod2.
 \label{ov:eq:parity}
\end{equation}
Thus $f(c,y)$ is the parity of the bits of $g(c)$ selected by $y$. With this encoding, the Boolean oracle of Eq.~\eqref{eq:introoracle} acts as
\begin{equation}
 O_f\ket c\ket y\ket b
 =\ket c\ket y\ket{b\oplus f(c,y)}.
 \label{ov:eq:parityoracle}
\end{equation}
Here the last register is the one-qubit output register of the Boolean oracle. Preparing it in $\ket-:=(\ket0-\ket1)/\sqrt2$ makes the bit flip contribute the phase $(-1)^{f(c,y)}$, while leaving that qubit in $\ket-$. Suppressing this unchanged output qubit, the Bernstein--Vazirani identity~\cite{bv} gives the loading operation on a zero-initialised data register:
\begin{equation}
 \begin{aligned}
 \ket c\ket{0^\ell}
 &\xrightarrow{H^{\otimes\ell}}
 \frac1{\sqrt{2^\ell}}\sum_y\ket c\ket y\\
 &\xrightarrow{\text{one phase query}}
 \frac1{\sqrt{2^\ell}}\sum_y(-1)^{g(c)\cdot y}\ket c\ket y\\
 &\xrightarrow{H^{\otimes\ell}}
 \ket c\ket{g(c)}.
 \end{aligned}
 \label{ov:eq:bvlookup}
\end{equation}
The query encodes the whole string in relative phases across the mask register, and the final Hadamards convert those phases into its binary digits. On any initial bit string $y$, the same circuit gives the XOR lookup in Eq.~\eqref{ov:eq:word}, so it also performs the erasure needed after the data have been used. To use this interface for all the required operations, a group of bits in $c$ specifies the type of data being requested. All lookups can therefore use one Boolean function. The lengths of the returned strings contribute to the qubit and gate counts, while loading and erasing each require one oracle call.

\subsection{Column preparation and coherent index erasure}

For the unitary $U$, choose $\ket{a_j}=U\ket j$. The columns determine the action of $U$, so preparing them is a natural first attempt at synthesis. On an unknown input $\ket\psi=\sum_{j=0}^{N-1}x_j\ket j$, the controlled preparation gives
\begin{equation}
 \sum_j x_j\ket j\ket0
 \longmapsto\sum_j x_j\ket j\otimes U\ket j.
 \label{ov:eq:columnproblem}
\end{equation}
The desired output is $U\ket\psi=\sum_jx_jU\ket j$ in one register. In Eq.~\eqref{ov:eq:columnproblem}, the saved input index $j$ still distinguishes the column contributions. Discarding that register would destroy their coherence. Ordinary uncomputation with the preparation circuit would also undo the prepared column.

A direct way to combine the columns is to select the uniform component of the saved-index register. Write $\ket{+_N}:=N^{-1/2}\sum_j\ket j$. Then
\begin{equation}
 (\bra{+_N}\otimes I)\sum_jx_j\ket j\otimes U\ket j
 =\frac1{\sqrt N}U\ket\psi.
 \label{ov:eq:naiveblock}
\end{equation}
Thus a standard block-encoding approach already works, but its normalisation constant is $\sqrt N$. The selected component has probability only $1/N$, independent of the normalised input. For this direct construction, oblivious amplitude amplification~\cite{bccks} turns the selected component into an implementation of $U$ using $\mathcal{O}(\sqrt N)$ calls to the preparation, which is still exponentially expensive in $n$.

To improve that cost, we need to identify which input basis indices can contribute to a given output basis index. For a matrix $U$, these are the column indices $j$ for which the entry $U_{ij}$ in a given row $i$ is nonzero. If the possible indices form a short list that we can recover from the output index, we can combine their amplitudes with a much smaller loss. For a generic dense unitary, however, the list can contain all $N$ input indices. We therefore express $U$ using two structured encoding maps and a smaller unitary. After a Fourier transform, the output indices of these encodings reveal a short list of possible input indices. We will use that information to erase the saved index.

Controlled column preparation is therefore our basic implementation primitive and the starting point for understanding the problem. The actual recursive circuit uses it on the encoders introduced below. The smaller unitary remains a synthesis problem, which we solve by applying the same reduction again.

\section{Dimension reduction via feedback}\label{ov:sec:feedback}

Following OpenAI's recursive reduction~\cite{openai}, we replace synthesis of the current $d$-dimensional unitary $V$ by synthesis of smaller controlled unitaries. At the first level $V=\Pi U$, where $\Pi$ is a row permutation that we undo after decoding. We apply the same construction to the smaller unitaries. Each level has the form
\begin{equation}
 V\simeq\Rout^\dagger\widetilde F\Ein.
 \label{ov:eq:reductiongoal}
\end{equation}
The input encoding $\Ein$ maps the state into a smaller data register together with a register labelling phase choices. This phase dependence retains information from the coordinates removed at this level. The operation $\widetilde F$ applies the corresponding smaller unitary, controlled by the phase register. The output encoding $\Rout$ represents the answer in the same enlarged space, and its adjoint decodes it. We construct the encodings as approximate isometries, so that the encoded state can subsequently be decoded.

Although the active data dimension becomes smaller, the joint space including the phase register is larger. The gain is that the encodings permit efficient erasure of the saved column index, i.e.~the additional register $\ket j$ illustrated in Eq.~\eqref{ov:eq:columnproblem}, while the operation between them is a smaller instance of the synthesis task.

We first construct the smaller unitary by feedback~\cite{low2026multivariatequantumsignalprocessing}. Specifically, we split the current unitary into blocks:
\begin{equation}
 V=\begin{pmatrix}A&B\\ C&D\end{pmatrix}.
 \label{ov:eq:blocks}
\end{equation}
Here $k$ coordinates are retained and $s:=d-k$ are eliminated. The blocks $A$ and $D$ are square matrices of dimensions $k$ and $s$, respectively. The block $A$ maps the first $k$ input coordinates to the first $k$ output coordinates. Simply keeping $A$ would generally lose amplitude into the other $s$ output coordinates and would not leave a unitary. Instead, we impose a feedback condition. To be specific, write $u$ for an input on the retained coordinates and $v$ for an output on the remaining coordinates. For each $u$, we choose $v$ such that
\begin{equation}
 V\binom{u}{Zv}
 =\binom{Au+BZv}{v}.
 \label{ov:eq:feedbackrelation}
\end{equation}
The lower block therefore imposes the feedback equation
\begin{equation}
 v=Cu+DZv.
 \label{ov:eq:feedbackcondition}
\end{equation}
Here $Z$ is a diagonal unitary that multiplies the feedback output amplitudes by phases before returning them to the input. These phases label contributions that pass through the eliminated coordinates. In the next subsection, we will see how retaining this phase dependence lets us recover the full operation from the family of smaller unitaries.

If $\norm D<1$, then $I-DZ$ is invertible, with an inverse given by a convergent geometric series. We can therefore solve Eq.~\eqref{ov:eq:feedbackcondition} for $v$ and substitute it into the retained output $Au+BZv$, obtaining the smaller unitary
\begin{equation}
 \begin{split}
 F(Z)&:=A+BZ(I-DZ)^{-1}C\\
     &=A+BZC+BZDZC+BZDZDZC+\cdots .
 \end{split}
 \label{ov:eq:transfer}
\end{equation}
The map from $Z$ to $F(Z)$ is called the \emph{transfer function}. Its terms describe the different ways amplitude can pass from the retained input to the retained output. The term $A$ takes it there directly, whereas $BZC$ enters the eliminated coordinates, picks up a phase, and returns. Each further factor $DZ$ accounts for another visit before returning.

With $v=(I-DZ)^{-1}Cu$, the full input--output relation becomes
\begin{equation}
 V\binom{u}{Zv}
 =\binom{F(Z)u}{v}.
 \label{ov:eq:feedbackaction}
\end{equation}
Why is $F(Z)$ unitary? In Eq.~\eqref{ov:eq:feedbackaction}, the feedback input $Zv$ and output $v$ have equal norm. Since $V$ preserves the total norm, the retained output must have the same norm as $u$. This holds for every $u$, so the square matrix $F(Z)$ is unitary.

For a useful recursive reduction, $s$ must be a constant fraction of $d$, and $D$ must be bounded away from norm one. Lemma~\ref{lem:stream-rows} in Appendix~\ref{sec:rows} shows that a suitable permutation of the rows makes both possible, with $\norm D<1/2$. The permutation changes which output coordinates are paired with the eliminated inputs and is undone at the end of the reduction. Because $\norm D\le1/2$, each factor of $D$ contributes a factor of at most $1/2$ to the norm bound on a term in the expansion. Contributions with many visits are therefore small, so a finite number of terms can describe the encodings accurately. Meanwhile, choosing $s=\Theta(d)$ gives the constant fractional decrease in dimension. Starting from dimension $N$, the recursion therefore reaches constant dimension in only $\mathcal{O}(\log N)=\mathcal{O}(n)$ levels, compared with the $\mathcal{O}(n^3)$ depth bound in OpenAI's construction. To obtain $\mathcal{O}(n)$ queries, we must realise each level with one call to the smaller unitary and $\mathcal{O}(1)$ additional Boolean queries. We return to the cost of finding the permutation in Section~\ref{ov:sec:classicalcosts}.

\subsection{Input and output encodings}\label{ov:sec:recovery}

At any fixed $Z$, the matrix $F(Z)$ acts on only $k$ coordinates. For an input $\ket\psi=\sum_{j=0}^{d-1}x_j\ket j$, we need to transform all $d$ amplitudes $x_j$ according to the arbitrary unitary $V$. To do this using the smaller operation, we encode $\ket\psi$ in a phase register together with a $k$-dimensional data register. The amplitudes in this smaller data register then depend on the phase label. Applying $F(Z)$ controlled by the phase register converts the input encoding into an encoding of $V\ket\psi$. An output decoding maps this encoded result back to the original $d$-dimensional data space.

We begin with the output encoding, whose terms describe exits from the eliminated coordinates. We keep contributions with at most $L$ visits, where $L$ is a positive integer, and denote this truncated encoding by $\Rout_L$. For a vector $x=(x_{\rm keep},x_{\rm elim})$, define
\begin{equation}
 \Rout_L x
 :=\frac1{\sqrt{|G|}}\sum_{z\in G}\ket z\otimes
 \left[x_{\rm keep}
 +\sum_{m=1}^L BZ(DZ)^{m-1}x_{\rm elim}\right].
 \label{ov:eq:generalencoder}
\end{equation}
Here $G$ is a finite grid of phase choices: its label $z$ specifies the diagonal phases in $Z(z)$, and $L$ is the cutoff on the number of visits. The retained component $x_{\rm keep}$ passes through directly, whereas the eliminated component is represented by its possible exits into the retained space. Its first term, $BZx_{\rm elim}$, picks up a phase and exits immediately through $B$. The next term, $BZDZx_{\rm elim}$, makes one further visit through $D$ before exiting. Unlike the transfer function in Eq.~\eqref{ov:eq:transfer}, this series has no entry factor $C$, because $x_{\rm elim}$ already lies in the eliminated space.

The input encoding uses the same exit construction with the relation read backwards through $V^\dagger$. Exits are then through $C^\dagger$, and the phases are conjugated:
\begin{equation}
 \Ein_L x
 :=\frac1{\sqrt{|G|}}\sum_{z\in G}\ket z\otimes
 \left[x_{\rm keep}
 +\sum_{m=1}^L C^\dagger(Z^\dagger D^\dagger)^{m-1}Z^\dagger x_{\rm elim}\right].
 \label{ov:eq:inputencoder}
\end{equation}
Both maps take $\mathbb C^d$ into $\mathbb C^{|G|}\otimes\mathbb C^k$. The phase-dependent amplitudes in this larger joint space retain the information from the eliminated coordinates. We will see below why the forward and backward choices pair correctly with $F(Z)$. We run the output encoder in reverse. Its block from the encoded space to valid data outputs with zero workspace approximates $\Rout_L^\dagger$.

The phases encoded in $Z$ keep these different exit times distinguishable even though their amplitudes now occupy only $k$ data coordinates. We include a common phase factor in all diagonal entries, writing $Z(z)=\omega W$, where $W$ is a diagonal unitary carrying the remaining phase choices. For each fixed $W$, let $\omega$ range over $M$ equally spaced phases on the unit circle, where the chosen modulus satisfies $M>2L$. Averaging over this common phase gives
\begin{equation}
 \frac1M\sum_{\omega^M=1}\omega^m\overline\omega^{\,m'}
 =\delta_{m,m'},\qquad 0\le m,m'\le L.
 \label{ov:eq:phaseorthogonality}
\end{equation}
A term with $m$ visits in $\Rout_L$ carries $\omega^m$, while the corresponding term in $\Ein_L$ carries $\overline\omega^{\,m}$. Thus different visit counts, including the retained component with no visits, occupy orthogonal states of the phase register. This orthogonality lets us add the squared norms of successive exit contributions, as used in the norm-preservation argument below. Alongside the common phase, we will choose the phases in $W$ to identify which coordinates were visited and thereby make the saved input index inexpensive to erase. Section~\ref{ov:sec:compactphases} gives a compact choice of these phases and the finite grid.

To complete the circuit between the encoder and decoder, we apply the smaller unitary controlled by the phase register. This operation is
\begin{equation}
 \widetilde F:=\sum_{z\in G}\ket z\bra z\otimes F(Z(z)).
 \label{ov:eq:controlledF}
\end{equation}

\paragraph{Example: A one-qubit swap.}
Consider the Pauli $X$ operation, which interchanges $\ket0$ and $\ket1$. This example shows how the phase register can retain information removed from the active data register. Take $k=s=1$ and $V=X$. Then $A=D=0$, $B=C=1$, and $F(z)=z$ is a one-dimensional unitary. Only one visit contributes. For this example choose the four phases $z\in\{1,\mathrm i,-1,-\mathrm i\}$, and write
\begin{equation}
 \ket{\chi_\ell}:=\frac12\sum_{z\in\{1,\mathrm i,-1,-\mathrm i\}}z^\ell\ket z.
 \label{ov:eq:swapfourierstates}
\end{equation}
These are the usual Fourier basis states, with $\ell$ read modulo four. The input encoding sends $\ket0$ to $\ket{\chi_0}$ and $\ket1$ to $\ket{\chi_{-1}}$. The output encoding instead sends these two basis states to $\ket{\chi_0}$ and $\ket{\chi_1}$. Multiplication by $F(z)=z$ shifts the Fourier label by one, so the entire reduction is
\begin{equation}
 \begin{aligned}
 x_0\ket0+x_1\ket1
 &\xrightarrow{\Ein_1}x_0\ket{\chi_0}+x_1\ket{\chi_{-1}}\\
 &\xrightarrow{\widetilde F}x_0\ket{\chi_1}+x_1\ket{\chi_0}\\
 &\xrightarrow{\Rout_1^\dagger}x_1\ket0+x_0\ket1.
 \end{aligned}
 \label{ov:eq:swapreduction}
\end{equation}
The active data space is one-dimensional, but the phase register still carries both input amplitudes. The differing input and output encodings let the simple phase multiplication implement the original swap. For a general $V$, the same relation holds approximately after the visit cutoff, as we now explain.

\paragraph{Recovering the general unitary.}
To verify the connection between the two encodings for a general $V$, temporarily retain all visits, giving maps $\Ein_\infty$ and $\Rout_\infty$ whose sums converge because $\norm D<1$. This lets us first establish an exact feedback identity at each phase. We will then restore the finite visit cutoff and use norm preservation to show that decoding recovers $V$ approximately. For a fixed phase label $z$ and retained vector $u$, the feedback solution $v=(I-DZ)^{-1}Cu$ gives
\begin{align}
 \Ein_\infty^\dagger(\ket z\otimes u)
 &=\frac1{\sqrt{|G|}}\binom{u}{Zv},\label{ov:eq:adjointinput}\\
 \Rout_\infty^\dagger(\ket z\otimes F(Z)u)
 &=\frac1{\sqrt{|G|}}\binom{F(Z)u}{v}.
 \label{ov:eq:adjointfeedback}
\end{align}
The first line follows by summing the visit series in $\Ein_\infty^\dagger$. For the second, applying $V^\dagger$ to Eq.~\eqref{ov:eq:feedbackaction} gives $v=Z^\dagger B^\dagger F(Z)u+Z^\dagger D^\dagger v$, whose geometric expansion is the series in $\Rout_\infty^\dagger$. Equation~\eqref{ov:eq:feedbackaction} says precisely that $V$ maps the vector in Eq.~\eqref{ov:eq:adjointinput} to that in Eq.~\eqref{ov:eq:adjointfeedback}. This holds on every phase branch, so
\begin{equation}
 V\Ein_\infty^\dagger=\Rout_\infty^\dagger\widetilde F
 \quad\Longrightarrow\quad
 \widetilde F\Ein_\infty=\Rout_\infty V.
 \label{ov:eq:exactintertwine}
\end{equation}
Here the implication takes adjoints and uses the unitarity of $V$ and $\widetilde F$. Restoring the cutoff $L$ changes the relation only by the geometrically small omitted tails:
\begin{equation}
 \widetilde F\Ein_L\simeq\Rout_L V.
 \label{ov:eq:intertwine}
\end{equation}

\begin{figure}[htbp]
\centering
\resizebox{\textwidth}{!}{%
\begin{tikzpicture}[x=0.98cm,y=0.9cm,>=Latex,
  every node/.style={font=\small},
  map/.style={draw=blue!50!black,fill=blue!5,rounded corners=2pt,align=center,
              minimum width=1.7cm,minimum height=1.55cm},
  synth/.style={draw=orange!70!black,fill=orange!8,rounded corners=2pt,align=center,
                minimum width=2.5cm,minimum height=0.8cm},
  track/.style={thick},ctrl/.style={circle,fill=black,inner sep=1.7pt}]
\node[anchor=west,font=\bfseries\small] at (0,2.0) {(a) One reduction: dimension $d$ to dimension $k$};
\node[map] (enc) at (3,0.7) {Encode\\$\Ein_L$};
\node[synth] (inner) at (7.4,0.1) {Synthesise\\$F(Z(z))$};
\node[map] (dec) at (11.8,0.7) {Decode\\$\Rout_L^\dagger$};
\node[anchor=east] at (1.8,0.1) {$\ket\psi$};
\draw[track,->] (1.85,0.1)--(2.13,0.1);
\draw[track,->] (3.87,0.1)--(inner.west);
\draw[track,->] (inner.east)--(10.93,0.1);
\draw[track,->] (12.67,0.1)--(13.15,0.1);
\node[anchor=west] at (13.15,0.1) {$\simeq V\ket\psi$};
\draw[track] (3.87,1.2)--(10.93,1.2);
\node[above] at (5.05,1.2) {phase $z$};
\node[ctrl] at (7.4,1.2) {};
\draw[track] (7.4,1.2)--(inner.north);
\node[below] at (4.9,-0.18) {$k$ coordinates};
\draw[blue!55!black,dashed,rounded corners=3pt] (5.92,-0.58) rectangle (8.88,1.57);
\draw[->,blue!55!black,thick] (7.4,-0.62)--(7.4,-2.25);
\node[anchor=west,align=left,text=blue!55!black] at (7.6,-1.42) {Expand this one\\smaller synthesis call};

\node[anchor=west,font=\bfseries\small] at (0,-2.7) {(b) Inside the smaller call: apply the same reduction again};
\node[map] (enc2) at (3,-5.05) {Encode\\$\Ein_{L,z}$};
\node[synth] (inner2) at (7.4,-5.65) {Synthesise\\$F_{\rm next}(z,w)$};
\node[map] (dec2) at (11.8,-5.05) {Decode\\$\Rout_{L,z}^\dagger$};
\draw[track,->] (1.75,-5.65)--(2.13,-5.65);
\draw[track,->] (3.87,-5.65)--(inner2.west);
\draw[track,->] (inner2.east)--(10.93,-5.65);
\draw[track,->] (12.67,-5.65)--(13.2,-5.65);
\node[anchor=east,align=right] at (1.7,-5.65) {$k$ data\\coordinates};
\node[anchor=west,align=left] at (13.2,-5.65) {$k$ data\\coordinates};
\draw[track] (3.87,-4.55)--(10.93,-4.55);
\node[above] at (5.05,-4.55) {new phase $w$};
\draw[track] (1.75,-3.6)--(13.2,-3.6);
\node[anchor=south west] at (1.75,-3.46) {inherited phase $z$: preserved and controlling all three operations};
\foreach \xx in {3,7.4,11.8} {\node[ctrl] at (\xx,-3.6) {};}
\draw[track] (3,-3.6)--(enc2.north);
\draw[track] (11.8,-3.6)--(dec2.north);
\draw[track] (7.4,-3.6)--(inner2.north);
\node[ctrl] at (7.4,-4.55) {};
\node[below] at (4.9,-5.97) {$k'<k$ coordinates};
\node[below,align=center,text=blue!55!black] at (7.4,-6.35) {Continue until the data dimension is constant.};
\end{tikzpicture}%
}
\caption{The logical encoder--synthesis--decoder circuit. Panel (a) represents Eq.~\eqref{ov:eq:fullcomposition}: the encoder introduces a phase register, one controlled smaller-unitary call acts on the retained data, and the decoder recovers the result. Panel (b) expands that call. For each preserved phase $z$, we apply the same construction to $F(Z(z))$, introduce a new phase $w$, and synthesise a still smaller unitary $F_{\rm next}(z,w)$. The subscript $z$ on the new encoder and decoder indicates this dependence. The encoder and decoder each use $\mathcal{O}(1)$ Boolean queries, while the smaller synthesis call is implemented recursively. The boxes represent approximate implementations of the displayed maps and we suppress work registers and row permutations for simplicity. Each row permutation is undone after the corresponding decoding.}
\label{ov:fig:recursion}
\end{figure}
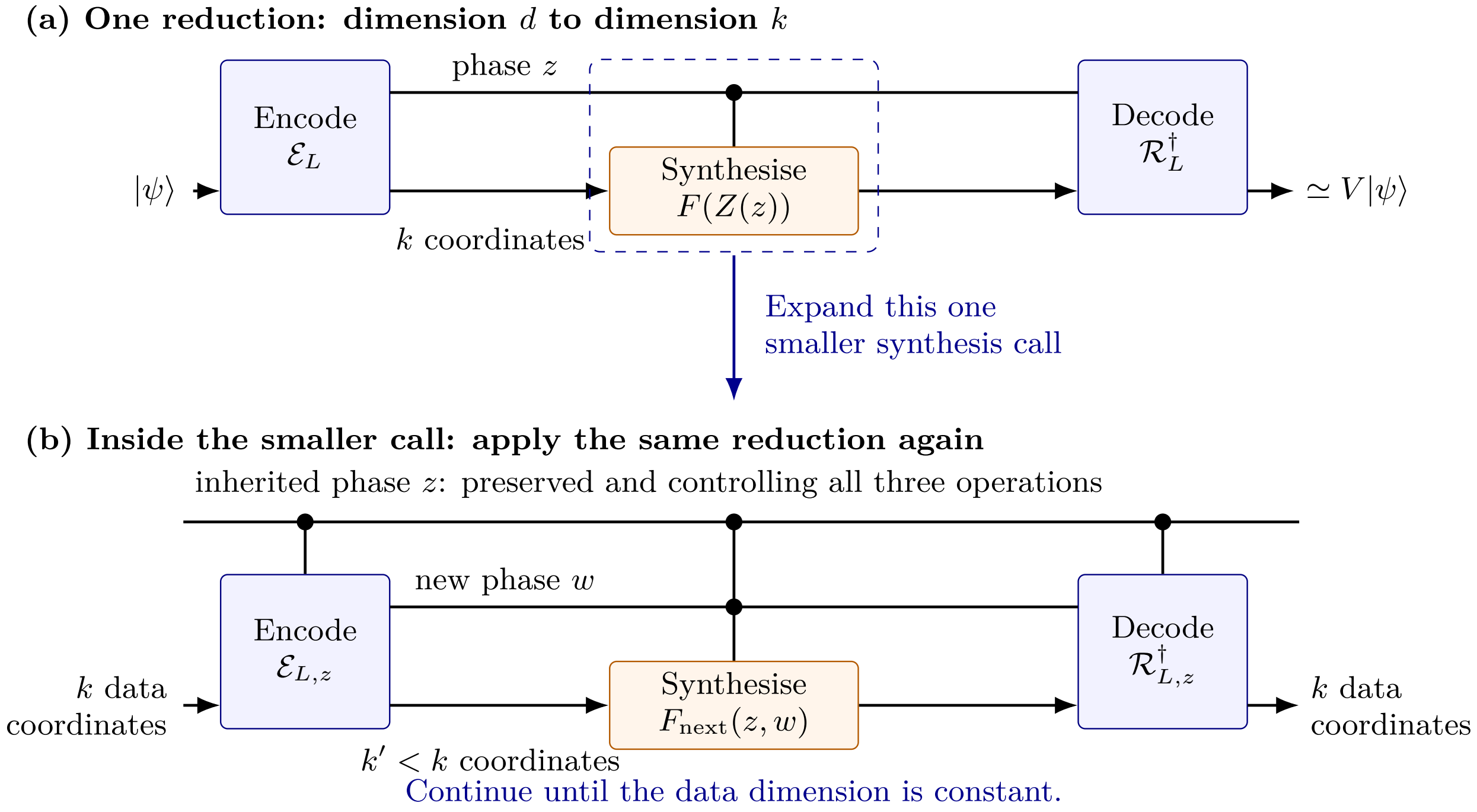

Why does $\Rout_L^\dagger$ recover the output from this relation? We need $\Rout_L^\dagger\Rout_L\simeq I$. At each visit, unitarity splits the squared norm between the amplitude that exits through $B$ and the amplitude that remains for another visit through $D$. The phase register keeps different exit times orthogonal, so collecting their contributions in $\Rout_L$ recovers the original norm, apart from the amplitude still inside after $L$ visits. That remainder decays geometrically because $\norm D\le1/2$. Applying this norm argument to $V^\dagger$ gives the corresponding result for the input encoder $\Ein_L$. Both $\Ein_L$ and $\Rout_L$ are consequently close to isometries. Applying the decoder therefore recovers the full operation:
\begin{equation}
 \Rout_L^\dagger\widetilde F\Ein_L\ket\psi
 \simeq\Rout_L^\dagger\Rout_L V\ket\psi
 \simeq V\ket\psi.
 \label{ov:eq:fullcomposition}
\end{equation}
Lemma~\ref{lem:tail} in Appendix~\ref{sec:feedback} proves these norm and recovery estimates. The recovered-operator error is only of order $2^{-2L}$, even though an individual encoder has an omitted tail of order $2^{-L}$. Averaging over the common phase makes terms with up to $L$ visits orthogonal to those with $L+1,\ldots,2L$ visits. Together with the feedback identity, this gives the stronger recovery estimate. For the query count, the key point is that the reduction uses only one controlled application of the smaller unitary, which remains to be synthesised. We apply the same reduction to $F(Z)$ for every phase label, preserving that label as a control, and continue until the data dimension is constant. Figure~\ref{ov:fig:recursion} shows this circuit and how the same structure reappears inside that application. As shown in Appendix~\ref{sec:assembly}, taking
\begin{equation}
 L=\mathcal{O}\bigl(\log(1/\eps)+\log n\bigr)
 \label{ov:eq:degree}
\end{equation}
visits suffices across all reductions. The remaining challenge is to implement the encoder and decoder at constant query cost, even as $L$ increases.

\paragraph{Relation to transducers.}
For readers familiar with transducers, the feedback relation also has the form studied by Belovs, Jeffery and Yolcu~\cite{bjy}:
\begin{equation}
 V(I_k\oplus Z)(u\oplus v)=F(Z)u\oplus v.
 \label{ov:eq:transducer}
\end{equation}
The auxiliary vector $v$ is returned unchanged while the retained component undergoes $F(Z)$. The usual direction is to use calls to $V(I_k\oplus Z)$ to implement $F(Z)$. Our synthesis reduction uses the relation in reverse: the two encodings allow us to construct $V$ using one controlled application of the smaller family $F(Z)$. The explicit recovery calculation above is what justifies this direction.

\section{Implementing the encoding maps}\label{ov:sec:phasepreparation}

The reduction has isolated the remaining local task: implement $\Ein_L$ and $\Rout_L$ with a constant number of Boolean queries. We therefore return to controlled column preparation and apply it to these encoding maps. Their phase dependence will provide the information that was missing in the direct construction. We first determine how to erase a saved input index, then choose the preparation amplitudes to compensate for the loss incurred by that erasure.

We implement the output encoding $\Rout_L$ by preparing its column contributions while retaining the input index $j$. In Eq.~\eqref{ov:eq:generalencoder}, the contribution from an eliminated coordinate $j$ after $m$ visits is the vector
\begin{equation}
 u_{m,j}(z):=BZ(z)\bigl(DZ(z)\bigr)^{m-1}e_j,
 \qquad 1\le m\le L,
 \label{ov:eq:column}
\end{equation}
where $e_j$ is the coordinate vector on the eliminated subspace. Throughout this construction, $j=1,\ldots,s$ labels an eliminated input coordinate and $x_j$ its amplitude. We write its basis state as $\ket j$, corresponding to $\ket{k+j-1}$ in the full data register. The entries of $u_{m,j}(z)$ are amplitudes in the retained output register, whose basis label we denote by $a$. 
\subsection{Fourier representation of visited indices}

To find the information needed for erasure, consider changing the phase register to the Fourier basis. The phase products in Eq.~\eqref{ov:eq:column} become Fourier modes, whose frequencies will tell us which indices could have been visited. For example, expanding the two-visit term gives
\begin{equation}
 u_{2,j}(z)
 =\sum_{i=1}^{s} (Be_i)D_{ij}\,\zeta_i(z)\zeta_j(z),
 \label{ov:eq:twovisitexpansion}
\end{equation}
where $\zeta_i(z)$ is the $i$th diagonal entry of $Z(z)$. Each term describes a visit to $j$, then to $i$, followed by an exit through $B$. Its phase product labels a Fourier mode. For more visits, several ordered sequences can have the same phase product, and their matrix amplitudes add to give that mode's Fourier coefficient.

Computing all these Fourier coefficients classically by expanding the products can require summing over $d^{\mathcal{O}(L)}$ sequences of visited coordinates. To avoid this enumeration, we evaluate Eq.~\eqref{ov:eq:column} for the requested choice of feedback phases, using successive matrix--vector multiplications and work polynomial in $d$ and $L$. The quantum circuit then prepares these amplitudes over a superposition of phase labels and performs the Fourier transform itself. This division of work keeps the classical calculation polynomial in $d$ and $L$.

What does this change of basis reveal? The common phase $\omega$ introduced in Section~\ref{ov:sec:recovery} records the visit count. An inverse Fourier transform reads it as a basis label:
\begin{equation}
 \frac1{\sqrt M}\sum_{\omega^M=1}\omega^m\ket\omega
 \longmapsto\ket{m\bmod M}.
 \label{ov:eq:fourierpattern}
\end{equation}
To also identify the visited coordinates, suppose for the moment that every eliminated coordinate has its own phase $\eta_i$ in $W$. The phase product in Eq.~\eqref{ov:eq:twovisitexpansion} is then $\omega^2\eta_i\eta_j$. Fourier transformation records those exponents, so the frequency identifies the unordered list of visited coordinates, including repetitions. Each contribution contains the phase of its original input coordinate, so that index belongs to the recovered list, whose length is at most the number of visits. We next use this information to combine the column contributions. Once the erasure mechanism is clear, Section~\ref{ov:sec:compactphases} will show how to store the same information in only polynomially many qubits.

\subsection{Coherent erasure of the input index}\label{ov:sec:erasure}

We now use the recovered list of visited indices to remove the saved input index $j$. The two-visit example shows why a list is enough even when the frequency does not specify the first visit. The sequences $j\to i$ and $i\to j$ both contain the phase product $\zeta_i(z)\zeta_j(z)$, giving the same Fourier frequency, which we denote by $w$. For distinct $i,j$, the saved input index can therefore be either $i$ or $j$, and we prepare
\begin{equation}
 \ket{\phi}:=\frac{\ket i+\ket j}{\sqrt2}.
 \label{ov:eq:twovisits}
\end{equation}
For this frequency $w$ and a retained output coordinate $a$, let $\alpha$ and $\beta$ denote the contributions arriving at $a$ with saved input labels $i$ and $j$, respectively. Thus $\alpha\ket i+\beta\ket j$ is the saved-index component for these fixed output labels, including the unknown input amplitudes. Let $\mathcal P_\phi$ be a circuit such that $\mathcal P_\phi\ket0=\ket\phi$ on the saved-index register. Then
\begin{equation}
 \ket w\ket a\otimes(\alpha\ket i+\beta\ket j)
 \xrightarrow{\mathcal P_\phi^\dagger}
 \ket w\ket a\otimes
 \left(\frac{\alpha+\beta}{\sqrt2}\ket0+r_\perp\right).
 \label{ov:eq:eraseexample}
\end{equation}
Here $r_\perp$ lies in the subspace of nonzero saved-index states. The amplitude on $\ket0$, on the other hand, is the inner product with $\ket\phi$, so both original indices contribute with factor $1/\sqrt2$. Their amplitudes therefore add in the same component, with the saved index erased. Since the operation acts only on the saved-index register, it preserves $w$ and $a$ and applies coherently over their superpositions. We will amplify the zero-index component below to make it usable in the synthesis circuit.

For $m\ge1$ visits, take $\ket\phi$ to be a uniform superposition of $m$ distinct basis labels. If a coordinate is visited more than once, it is included only once, and we fill the remaining positions with auxiliary basis labels outside the original input space. For two visits to the same coordinate, for example, we use $(\ket i+\ket{\mathrm{aux}})/\sqrt2$. Padding to $m$ labels gives $\ket\phi$ amplitude $1/\sqrt m$ on every possible original index. Since the auxiliary labels have zero overlap with the input, the erasure contributes exactly this factor, including when visits repeat.

\subsection{Weighted preparation and amplitude amplification}\label{ov:sec:weightedprep}

We compensate for the index-erasure factor $1/\sqrt m$ in the initial preparation by multiplying the vector for $m$ visits by $\sqrt m$. It is affordable because repeated visits are suppressed by the contraction:
\begin{equation}
 \norm{u_{m,j}(z)}\le 2^{-(m-1)}.
 \label{ov:eq:visitdecay}
\end{equation}
Consequently the squared norm summed over all weighted visit counts satisfies
\begin{equation}
 \sum_{m\ge1}m\norm{u_{m,j}(z)}^2
 \le\sum_{m\ge1}\frac{m}{4^{m-1}}=\frac{16}{9}.
 \label{ov:eq:weightednorm}
\end{equation}
The total weighted norm is bounded independently of $L$. We can therefore prepare the successful part of each column with amplitudes $\sqrt m\,u_{m,j}(z)/2$, completing it to a normalised state using a failure flag.

For each fixed $j$ and $z$, we use the two-query state-preparation routine in Section~\ref{ov:sec:statepreparation} to prepare all visit counts together. Starting with a uniform phase register, the transformation on the eliminated input component is schematically
\begin{equation}
 \begin{aligned}
 &\frac1{\sqrt{|G|}}\sum_{z,j}x_j\ket z\ket0\ket j\ket0
 \longmapsto
 \frac1{2\sqrt{|G|}}\sum_{z,a,j}\sum_{m=1}^L
 x_j\sqrt m\,[u_{m,j}(z)]_a
 \ket z\ket a\ket j\ket m
 +\text{failure component}.
 \end{aligned}
 \label{ov:eq:preparedphasecomponent}
\end{equation}
Here the four registers store the phase, retained output, saved input and visit count, in that order, with an additional success/failure flag suppressed. Keeping the visit count temporarily lets us prepare each contribution with its weight $\sqrt m$, which will cancel the erasure overlap $1/\sqrt m$. The overall factor $1/2$ keeps the successful component's norm below one, leaving room for the failure component to complete the normalisation.

To supply the preparation data for specified $j$ and $z$, the classical oracle evaluator computes the vectors in Eq.~\eqref{ov:eq:column} by successive matrix--vector multiplications. The quantum circuit uses these data to perform Eq.~\eqref{ov:eq:preparedphasecomponent} coherently over $j$ and $z$. The input encoder in Eq.~\eqref{ov:eq:inputencoder} is handled in the same way, using the adjoint matrices and conjugated phases shown there.

Write $\widehat{u}_{m,j}(w)$ for the Fourier coefficients obtained by transforming the uniformly weighted phase register in Eq.~\eqref{ov:eq:preparedphasecomponent}. Thus $\widehat{u}_{m,j}(w)$ is a vector in the retained output space, now labelled by the frequency $w$ instead of the phase label $z$. Including all visit counts in Eq.~\eqref{ov:eq:preparedphasecomponent}, the (unnormalised) prepared component after Fourier transformation is
\begin{equation}
 \frac12\sum_{w,a,j}\sum_{m=1}^L
 x_j\sqrt m\,[\widehat{u}_{m,j}(w)]_a
 \underbrace{\ket w}_{\text{frequency}}\quad
 \underbrace{\ket a}_{\text{retained output}}\quad
 \underbrace{\ket j}_{\text{saved input}}\quad
 \underbrace{\ket m}_{\text{visits}}.
 \label{ov:eq:preparedfouriercomponent}
\end{equation}
The Fourier labels now supply the information needed to cancel the weights in this preparation. Specifically, for each possible saved index $j$, the erasure contributes $\bra0\mathcal P_\phi^\dagger\ket j=\langle\phi\mid j\rangle=1/\sqrt m$, so the two factors combine as
\begin{equation}
 \underbrace{\frac{\sqrt m}{2}}_{\text{preparation}}
 \underbrace{\langle\phi\mid j\rangle}_{\text{index erasure}}
 =\frac{\sqrt m}{2}\frac1{\sqrt m}=\frac12.
 \label{ov:eq:eraseweight}
\end{equation}
We also erase the temporary visit register. Writing $m(w)$ for the visit count determined by the frequency $w$, we subtract that count reversibly:
\begin{equation}
 \ket w\ket m\longmapsto\ket w\ket{m-m(w)}
 =\ket w\ket0.
 \label{ov:eq:erasevisits}
\end{equation}

Thus every visit contribution has the same overall factor $1/2$, and we can transform the frequency register back to the phase basis. To recover the full encoding, we also include the retained input's zero-visit term. For that term, the retained output index already identifies the saved input, so we can erase the saved index reversibly. Including it with the same factor $1/2$, the selected component is
\begin{equation}
\frac1{2\sqrt{|G|}}\sum_{z\in G}\ket z\otimes
 \left[x_{\rm keep}+\sum_{m=1}^L BZ(DZ)^{m-1}x_{\rm elim}\right]
 \otimes\ket0_{\rm work}
 =\frac12(\Rout_L x)\otimes\ket0_{\rm work}.
 \label{ov:eq:erasureoutput}
\end{equation}
Here the zero work state includes the erased input-index and visit registers. This restores the phase basis of the encoding and gives the map $\Rout_L$ defined in Eq.~\eqref{ov:eq:generalencoder} up to an overall factor of $1/2$. Applying the same construction to the adjoint matrices gives $\Ein_L/2$ for input preparation.

We have returned to the block-encoding viewpoint of Eq.~\eqref{ov:eq:naiveblock}, but now the normalisation constant is only $2$ instead of $\sqrt N$. Because the desired map is approximately an isometry, we can apply the familiar oblivious amplitude-amplification polynomial $\sigma\mapsto3\sigma-4\sigma^3$~\cite{gslw}. It maps the ideal singular value $1/2$ to one, so a single round raises the desired amplitude to approximately one. The reflections select the input and output subspaces with their work registers in the specified zero states. Since these subspaces are fixed, the reflections are independent of the unknown input state. Appendix~\ref{sec:encoder} proves the selected-block identities and bounds the error after amplification in terms of the truncation and preparation accuracies. We amplify the circuits for $\Ein_L$ and $\Rout_L$ separately, then run the latter in reverse for decoding. The amplification therefore repeats only these local preparations, leaving the smaller recursive circuit to be called once, as in Fig.~\ref{ov:fig:recursion}. Together with the two-query state-preparation routine of Section~\ref{ov:sec:statepreparation}, this gives a constant Boolean-query cost for each encoding.

\subsection{Compact phase registers}\label{ov:sec:compactphases}

Since the first reduction eliminates $\Theta(2^n)$ coordinates, assigning a separate phase register to each would already require exponentially many qubits. We can reduce this cost because erasure only needs the multiset of visited coordinates, which can be encoded much more compactly. To see how to store this information compactly, we first use the power-sum labels of the earlier transfer-function construction~\cite{openai}. A second choice of labels will then make the Fourier transforms cheaper while preserving the same visit information. For the first choice, the key observation is that the first $L$ power sums determine any list of at most $L$ visited indices. Specifically, we assign each index a short integer vector and use it to define the diagonal entries $\zeta_i(z)$ of $Z(z)$, schematically
\begin{equation}
 \nu_i:=(1,i,i^2,\ldots,i^L).
 \label{ov:eq:phaselabels}
\end{equation}
The diagonal phase associated with this vector is
\begin{equation}
 \zeta_i(z):=\exp\!\bigl(2\pi \mathrm{i}\,\nu_i\cdot z/M\bigr).
 \label{ov:eq:phasecharacter}
\end{equation}
Here $\mathrm{i}$ in the exponential is the imaginary unit, while the subscript $i$ labels an eliminated coordinate. The phase label $z$ is a tuple of $L+1$ discrete coordinates, each taken modulo $M$. For this illustration, take $M$ large enough that the sum of up to $L$ frequency labels does not wrap around in any coordinate. The full phase register therefore has $|G|=M^{L+1}$ basis states. In these coordinates, the Fourier coefficient used in Eq.~\eqref{ov:eq:preparedfouriercomponent} is
\begin{equation}
 \widehat u_{m,j}(w):=\frac1{|G|}\sum_{z\in G}
 e^{-2\pi\mathrm{i}\,w\cdot z/M}u_{m,j}(z).
 \label{ov:eq:fouriercoefficient}
\end{equation}
The factor $1/|G|$ combines the uniform phase amplitude with the normalisation of the Fourier transform. After Fourier transformation, the frequency register's first coordinate records the visit count, while the remaining coordinates record the power sums used to recover the visited indices. To see this on the prepared state, expand the two-visit component of Eq.~\eqref{ov:eq:preparedphasecomponent} using Eq.~\eqref{ov:eq:twovisitexpansion}. Keeping the other visit counts and the failure component implicit, transform the phase register alone:
\begin{equation}
 \begin{aligned}
 &\frac1{\sqrt{2|G|}}\sum_{z,a,i,j}
 x_j B_{ai}D_{ij}\,\zeta_i(z)\zeta_j(z)
 \ket z\ket a\ket j\ket2\\
 &\quad\xrightarrow{\text{inverse Fourier transform}}
 \frac1{\sqrt2}\sum_{a,i,j}x_j B_{ai}D_{ij}
 \ket{\nu_i+\nu_j}\ket a\ket j\ket2.
 \end{aligned}
 \label{ov:eq:twovisitstate}
\end{equation}
With the saved input $j$ and retained output $a$ preserved, the phase product has become the frequency $\nu_i+\nu_j$, whose components in this schematic notation are $(2,i+j,i^2+j^2,\ldots,i^L+j^L)$. The first component tells us there were two visits, and the others contain the power sums of the visited indices. Knowing $i+j$ and $i^2+j^2$ determines $ij$, and hence the unordered pair as the roots of a quadratic. Newton's identities extend this recovery to any list of at most $L$ visits, including repeated indices.

The unreduced powers in Eq.~\eqref{ov:eq:phaselabels} make the recovery easy to see, but storing them directly would require long registers. We therefore keep the labels short by computing these powers modulo a suitable prime. We choose $M$ large enough that sums of up to $L$ such labels can be read without wrapping modulo $M$, allowing the same recovery from the power sums modulo that prime. Taking $M=\Theta(L(N+L))$ then gives a phase register of only $\mathcal{O}(L[n+\log L])$ qubits. Given a Fourier frequency, the classical oracle evaluator recovers the list of visited indices and supplies the preparation data needed to erase the saved input index. For $\Ein_L$, it first reverses the frequency's sign to account for the conjugated phases. Appendix~\ref{sec:feedback} specifies the prime, the modulus and the decoding procedure, including repeated visits.

The power-sum encoding already uses few qubits. However, Fourier transforms can still be expensive if many of these qubits belong to long registers. To obtain the sharper gate bound in Table~\ref{tab:general}, we use different frequency labels that distribute the visit information among many short registers, most containing only one or two qubits. A one-qubit Fourier transform is just a Hadamard, so these transforms are particularly cheap. The new labels still distinguish the visit counts and recover the visited indices with their multiplicities. These are the properties needed by the preceding encoder and erasure arguments, so the same synthesis reduction applies. Appendix~\ref{subsec:binary-grid} gives the new labels and their decoder. Write $\ell_r$ for the number of qubits in its $r$th phase register, including the separate visit-count register. The construction gives
\begin{align}
 \sum_r\ell_r&=\mathcal{O}((n+1)L),\label{ov:eq:phaselengthsum}\\
 \sum_r\ell_r^2&=\mathcal{O}((n+1)L).\label{ov:eq:phasesquaredlengthsum}
\end{align}
The first sum bounds the number of phase qubits. To see why the second controls the gate count, consider the Fourier transform modulo $2^{\ell_r}$ on register $r$. We supply its phases by phase kickback from a shared Fourier state, often called a phase-gradient state~\cite{cleveQuantumAlgorithmsRevisited,nsmqft}. A controlled modular shift of this reference register applies the required phase and returns the state unchanged, allowing us to reuse it. Once the reference state has been prepared, each transform costs $\mathcal{O}(\ell_r^2)$ elementary gates. The second sum therefore bounds the total Fourier cost by only $\mathcal{O}((n+1)L)$ gates per level. Appendix~\ref{subsec:binary-gates} gives the implementation and the cost of preparing the shared state. Recovering the visit multiplicities remains classical work inside the Boolean evaluator, using the decoder of Appendix~\ref{subsec:binary-grid}.

\section{Oracle implementation and resource analysis}\label{ov:sec:assemblyoverview}

We have described the quantum operations using preparation data for the encoder columns and the erasing states, together with a permutation of the output coordinates. We now describe these three types of oracle request in more detail. This also explains why a polynomial-size query register is sufficient even though evaluating its contents can require work polynomial in the matrix dimension.

\subsection{Data supplied by the oracle}\label{ov:sec:records}

A query specifies the recursion depth, the phase values inherited from earlier levels, and the kind of operation being performed. A column-preparation request additionally specifies the saved input index and the current phase label. An erasure request specifies the Fourier frequency $w$, the stored visit count $m$ and the retained output label $a$. The remaining groups of query bits select the required preparation data and the parity mask, as in Eq.~\eqref{ov:eq:parity}. Table~\ref{tab:oraclerecords} separates the computation inside the evaluator from the short binary string supplied to the quantum circuit.

\begin{table}[htbp]
\centering\small
\renewcommand{\arraystretch}{1.2}
\begin{tabular}{@{}
  >{\raggedright\arraybackslash}p{0.20\linewidth}
  @{\hspace{0.04\linewidth}}
  >{\raggedright\arraybackslash}p{0.36\linewidth}
  @{\hspace{0.04\linewidth}}
  >{\raggedright\arraybackslash}p{0.36\linewidth}
  @{}}
\toprule
Request & Computation inside the evaluator & Binary data loaded by the lookup\\
\midrule
Encoder column
  & Compute the weighted amplitudes for one choice of feedback phases and their cumulative probabilities
  & Interval label, endpoints, phase and state-preparation data\\
Saved-index erasure
  & Recover the possible starting indices from the frequency, check the visit count and pad the list
  & Interval data for the corresponding uniform state\\
Output permutation
  & Construct or reconstruct the permutation for the current smaller unitary
  & Image or inverse image of the specified index\\
\bottomrule
\end{tabular}
\caption{The evaluator may compute a dense vector internally, but each lookup supplies the selected binary data string. To implement this lookup, the Boolean function returns the parity of that string with the query mask, and the string is loaded coherently using the identity in Section~\ref{ov:sec:oracleaccess}.}
\label{tab:oraclerecords}
\end{table}

For example, an encoder request fixes $j$ and $z$ and asks for preparation data derived from all entries of $u_{m,j}(z)$, over the retained output coordinates and visit counts. The evaluator computes these known amplitudes and their cumulative probabilities to locate the requested interval. The quantum circuit uses these data to prepare the column contributions coherently over $j$ and $z$. By linearity, each contribution is then multiplied by the corresponding input coefficient $x_j$. The loading and erasing lookups supply identical binary preparation data, allowing the routine below to clear its data registers coherently.

\subsection{Two-query state preparation}\label{ov:sec:statepreparation}

We now explain the state-preparation primitive used above. It serves two purposes in the encoding construction. First, for a specified eliminated input $j$ and phase value $z$, it prepares the weighted column contributions
\begin{equation}
 \frac12\sum_{m=1}^L\sqrt m\,\ket m\otimes u_{m,j}(z),
 \label{ov:eq:preparationtargets}
\end{equation}
completed to a normalised state with the failure flag described in Section~\ref{ov:sec:weightedprep}. Second, for index erasure, it prepares the uniform state $\ket\phi$ over the $m$ distinct labels, including padding when needed, defined in Section~\ref{ov:sec:erasure}. Both preparations use the same routine, with two coherent binary-string lookups, and hence two Boolean queries by Section~\ref{ov:sec:oracleaccess}, to load and erase preparation data. This reduces the query cost compared with OpenAI's implementation, which reads each gate of an approximating sequence separately from the Boolean oracle~\cite{openai}. Constant-query Boolean-oracle state synthesis is already known, including Rosenthal's one-query construction~\cite{rosenthal}. We use an interval construction so that our compiler can compute its preparation data efficiently from the given vector. Lemma~\ref{lem:interval} and Corollary~\ref{cor:state} in Appendix~\ref{sec:interval} give the finite-precision implementation and error bounds.

To describe this common routine, consider a normalised target state
\begin{equation}
 \ket a:=\sum_x a_x\ket x.
 \label{ov:eq:statetarget}
\end{equation}
To obtain the probabilities $|a_x|^2$ from a uniform superposition, partition the integers $0,\ldots,Q-1$, with $Q$ a power of two, into consecutive intervals. We choose integer lengths approximating the desired probabilities and place the intervals consecutively:
\begin{align}
 d_x&\approx Q|a_x|^2,\qquad \sum_xd_x=Q,\label{ov:eq:intervallengths}\\
 \ell_x&:=\sum_{y<x}d_y,\qquad \text{interval for }x=[\ell_x,\ell_x+d_x).\label{ov:eq:intervalstarts}
\end{align}
Thus $d_x/Q$ is the probability assigned to label $x$, and $\ell_x$ is its interval's starting point. Let $x(t)$ denote the label of the interval containing $t$. A lookup supplies this label and a bit string $R_x$ containing $\ell_x$, $d_x$, and binary sine and cosine coefficients for the required rotations. These coefficients specify both the interval-preparation rotation and the phase $\theta_x:=\arg a_x$, with $\theta_x=0$ when $a_x=0$. Starting with a uniform superposition, we obtain
\begin{equation}
 \begin{aligned}
 \frac1{\sqrt Q}\sum_{t=0}^{Q-1}\ket{0,0}\ket t
 &\xrightarrow{\text{first lookup}}
 \frac1{\sqrt Q}\sum_{t=0}^{Q-1}\ket{x(t),R_{x(t)}}\ket t\\
 &\xrightarrow{\text{subtract }\ell_x}
 \sum_x\sqrt{d_x/Q}\,\ket{x,R_x}\ket{u_{d_x}},
 \end{aligned}
 \label{ov:eq:interval}
\end{equation}
Here the sum runs over occupied intervals, and for an interval of length $d\ge1$ we define the uniform state
\begin{equation}
 \ket{u_d}:=\frac1{\sqrt d}\sum_{t=0}^{d-1}\ket t.
 \label{ov:eq:intervalstate}
\end{equation}
Within interval $x$, the offset $t-\ell_x$ ranges from $0$ to $d_x-1$. Thus the number of integers assigned to $x$ produces the amplitude $\sqrt{d_x/Q}$, while the offset register is in $\ket{u_{d_x}}$.

With ideal rotations, the circuit $S_d$ for an interval of length $d$ prepares $\ket{u_d}$ from zero. To construct $S_d$, we start with a uniform superposition over the integers from $0$ to $2^{\lceil\log d\rceil}-1$ and mark the integers below $d$. A controlled rotation of a flag qubit makes the marked amplitude exactly $1/2$, after which one amplitude-amplification round prepares the uniform state on those $d$ integers. The data for this rotation are already included in $R_x$, so running $S_d$ in reverse erases the offset without further oracle calls. We then apply the phase $e^{i\theta_x}$ and use a second lookup, indexed by $x$, to erase $R_x$:
\begin{equation}
 \begin{aligned}
 \sum_x\sqrt{d_x/Q}\,\ket{x,R_x}\ket{u_{d_x}}
 &\xrightarrow{S_{d_x}^\dagger}
 \sum_x\sqrt{d_x/Q}\,\ket{x,R_x}\ket0\\
 &\xrightarrow{\text{phase and second lookup}}
 \sum_x e^{i\theta_x}\sqrt{d_x/Q}\,\ket x\ket0\ket0\\
 &\simeq\left(\sum_x a_x\ket x\right)\ket0\ket0.
 \end{aligned}
 \label{ov:eq:intervaluncompute}
\end{equation}
With finite-precision rotations the second lookup still erases $R_x$ exactly, although the offset and rotation work registers can retain a small amplitude outside zero. Increasing $Q$ and the accuracy of the rotation data improves the approximation while retaining the same two-query circuit. The classical evaluator builds the intervals from cumulative probabilities, taking time nearly linear in the vector length at fixed bit precision.

Supplying the sine and cosine coefficients directly also keeps the rotation cost small: Appendix~\ref{subsec:binary-gates} implements each rotation with a gate count linear in the precision. This implements both kinds of preparation with a low gate cost as well as a constant query count.

\subsection{Classical evaluation along the recursion}\label{ov:sec:compiler}

We now turn to the classical cost of constructing the oracle, which OpenAI's result leaves unspecified. To keep this cost small, we compute the requested preparation data without listing the enormous family of matrices appearing in the coherent recursion. A classical input to $f$ specifies one sequence of earlier phases, the local preparation or permutation data being requested, and the parity mask. The evaluator starts from $U$ and follows only that sequence: choose the output permutation, form the feedback matrix at the specified phase, and repeat at the smaller dimension. Schematically, a request containing phases $z_1,\ldots,z_t$ follows
\begin{equation}
 U\xrightarrow{z_1}V_1\xrightarrow{z_2}V_2\longrightarrow\cdots\xrightarrow{z_t}V_t,
 \label{ov:eq:classicalhistory}
\end{equation}
where $V_\ell$ is the smaller unitary after $\ell$ reductions. Each arrow includes the output-basis choice and feedback evaluation. The quantum query can superpose many such requests, while each classical evaluation follows one specified sequence. The compiler therefore encodes this evaluation algorithm as a Boolean circuit, with the supplied entries of $U$ as constants.

\subsection{Quantum queries, qubits and elementary gates}

Each level now has constant-query input and output encodings, a constant-query permutation, and one controlled smaller synthesis call. As in OpenAI's construction, that single call is implemented recursively, preserving all inherited phase registers and using them as controls. We stop when the active data dimension is constant, where the direct column-preparation approach of Section~\ref{sec:overview} also has constant amplification cost.

The placement of amplification is important. We amplify each encoding separately before placing it around the smaller-unitary call. Amplifying the entire recursive composition would repeat that smaller call and could accumulate a much larger query count.

Before amplification, each encoder uses two queries for column preparation and two to erase the saved input index. One round of amplification triples this cost to twelve queries per encoder. Since undoing the output permutation takes only two more queries, the input encoder, output decoder and inverse permutation together add at most $12+12+2=26$ queries per reduction. Thus, if $q(d)$ denotes the number of synthesis queries at dimension $d$, then
\begin{equation}
 q(d)\le q(d-s)+\mathcal{O}(1).
 \label{ov:eq:queryrecurrence}
\end{equation}
The reduction removes a fixed fraction $s=\Theta(d)$ of the active coordinates at every nonterminal level. It therefore has $\mathcal{O}(\log N)=\mathcal{O}(n)$ levels, and Eq.~\eqref{ov:eq:queryrecurrence} gives $q(N)=\mathcal{O}(n)$. This count includes the preparations, their inverses and their local amplification.

The same linear query bound holds at arbitrary accuracy. The omitted visits decay geometrically, and the errors of the implemented stages can be budgeted across the $\mathcal{O}(n)$ levels. Taking $L=\mathcal{O}(\log(n/\eps))$, together with sufficiently accurate preparations and Fourier transforms, gives the requested final error. Higher precision requires longer binary encodings of the phases and preparation data, and hence more work between queries. However, each preparation still uses two lookups, and the normalisation remains bounded, so local amplification and the full synthesis retain their query counts. Appendix~\ref{sec:assembly} supplies the full error analysis, including the terminal circuit and the variant returning the work registers close to zero.

To count the qubits, we must retain the phase registers from all earlier reductions because their values control the smaller synthesis call. At fixed accuracy $L=\mathcal{O}(\log n)$, so either compact phase register in Section~\ref{ov:sec:compactphases} uses $\mathcal{O}(n\log n)$ qubits per level. The indices, flags and other local work fit within the same bound. There are $\mathcal{O}(n)$ levels, giving $\mathcal{O}(n^2\log n)$ qubits in total, including the oracle input registers. Thus the qubit saving over OpenAI's published bound combines the shallower recursion, a logarithmic visit cutoff and compact phase labels. The operation implementing the Boolean evaluator is costed separately.

To keep the gate count equally small, we use the shorter Fourier registers of Section~\ref{ov:sec:compactphases}. Once the shared phase-gradient state is available, their transforms cost only $\mathcal{O}(nL)$ elementary gates per level. We also avoid copying the accumulated phase history at each query: the stored phase registers themselves form the corresponding part of the oracle input. Additional input bits specify the depth and tell the evaluator how much of this history to read.

Together with the local preparation and permutation gates, these costs sum to $\mathcal{O}(n^2L)$ over the $\mathcal{O}(n)$ levels. Preparing the shared phase-gradient state adds a separate cost, incurred only once. Including it gives $\mathcal{O}(n^2\log n)$ elementary gates outside the oracle at fixed accuracy, or $\mathcal{O}\bigl([n^2+\log\log(n/\eps)]\log(n/\eps)\bigr)$ at arbitrary accuracy. Theorem~\ref{thm:refined} and Appendix~\ref{subsec:binary-gates} give the precision-dependent analysis. Appendix~\ref{app:release-count} gives the detailed comparison of queries and qubits with OpenAI's published parameter choices, including the savings available by retuning those choices.

\subsection{Classical compilation and evaluation costs}\label{ov:sec:classicalcosts}

At a fixed phase history there are two dense matrix calculations: choosing the output permutation and computing the smaller feedback matrix. For the first calculation, choosing the permutation, consider the last $s$ input columns of the current matrix. We need to select $s$ of their rows so that the sum of the selected row outer products has small norm: for the exact columns this sum is precisely $D^\dagger D$. Checking the row lengths individually would miss several rows that point in the same direction.

We read the rows only once, in their given order. The scan maintains a positive matrix that measures the remaining margin in the bound on the accepted rows' outer products. Every inspected row increases the allowance slightly, while accepting a row also uses some of it. The matrix's inverse determines the acceptance test: directions with little remaining margin have a larger influence on the score. After either accepting or rejecting a row, a rank-one formula updates this inverse. Thus each decision requires only a matrix--vector product and an outer-product update, each costing $\mathcal{O}(s^2)$ scalar operations. Appendix~\ref{sec:rows} proves that enough rows are accepted for every row order and that the selected block of the exact unitary has norm below $1/2$. Only $\mathcal{O}(1+\log d)$ bits per component are needed for these decisions, while the full input precision is retained for forming the smaller feedback matrix.

The complete scan therefore takes $\mathcal{O}(ds^2)$ scalar operations, which is only cubic in $d$ when $s=\Theta(d)$. The second calculation, forming the feedback matrix, has the same dimension dependence. For Eq.~\eqref{ov:eq:transfer}, we solve $(I-DZ)X=C$ using a single factorisation for all right-hand sides. The bound $\norm D\le1/2$ keeps this system uniformly well conditioned, so high accuracy requires only a moderate increase in arithmetic precision. Both calculations become cheaper as the dimension decreases, and summing over the recursion preserves the cubic dependence on $N$.

To translate this arithmetic cost into the classical bounds in Table~\ref{tab:general}, we account for finite precision and for the explicit description of the Boolean circuit. At fixed accuracy, schoolbook arithmetic gives an evaluator with $\mathcal{O}(N^3 n^2)$ Boolean gates. Its gate list also identifies each gate's inputs by the labels of input bits or earlier gate outputs. Reading this list to evaluate $f$ on one supplied input takes $\mathcal{O}(N^3 n^3)$ bit operations. Generating the list, including computing these input labels and writing the output, takes $\mathcal{O}(N^3 n^4)$. Appendix~\ref{subsec:cubic-bits} accounts for these description costs and gives the accuracy-dependent bounds for the dense solves, preparation data and classical decoding. The quantum query model counts a coherent call to this evaluator as one query. A reversible implementation would additionally incur the evaluator's gate and workspace costs.

If a shorter quantum recursion is preferable, the variant in Appendix~\ref{subsec:fraction} eliminates a larger constant fraction of the coordinates with the same contraction bound. It trades more classical work at each stage for fewer recursive levels.

To reduce the classical compilation cost instead, the randomised compiler replaces sequential row selection by testing a list of sampled output bases using fast matrix multiplication. Once the lists are fixed during compilation, the evaluator chooses from them a basis giving a contracting block for each phase history. With high probability, those same lists contain a successful choice for every history, giving one fixed oracle that is correct on all coherent queries. Appendix~\ref{app:subcubic-random} proves this simultaneous guarantee and the resulting subcubic compilation bound.

We also give a specialised result that counts non-Clifford gates for preparing a labelled column of a fixed feedback family, under assumptions including efficiently computable phases and a low-rank internal block. Theorem~\ref{thm:columns} in Appendix~\ref{sec:columns} gives those conditions and costs. Since that circuit retains the column label, extending its savings through the erasure and recursive synthesis steps remains a separate task.

\section{Conclusion}\label{sec:conclusion}

We have given a deterministic answer to the classical construction problem left open by the constant-error oracle synthesis theorem of OpenAI~\cite{openai}. For a dense $N\times N$ unitary we can construct a single Boolean evaluator that works for every coherent query and every input to the unitary. At fixed accuracy this evaluator has $\mathcal{O}(N^3 n^2)$ Boolean gates. The quantum circuit uses $\mathcal{O}(n)$ queries and $\mathcal{O}(n^2\log n)$ total qubits and elementary gates outside the oracle. Higher precision increases the sizes of the phase registers, preparation data and classical arithmetic, but does not increase the asymptotic query bound.

The main obstacle we had to overcome is already visible in controlled column preparation: the prepared columns remain entangled with a saved input index. To combine them into the action of a unitary, we must erase that index coherently. The feedback reduction makes this task manageable by expressing the target unitary through encoding maps and a smaller unitary. In the Fourier basis, the encodings identify a short list of input indices that can contribute to each output, providing the information needed for erasure.

This representation also makes the classical computation tractable. We evaluate encoder amplitudes at the particular feedback phases specified by a query, using matrix--vector products. The quantum circuit then performs the Fourier transform that exposes the possible input indices. Consequently, the evaluator can supply the preparation data without enumerating the visit sequences represented by those amplitudes. In addition, the one-pass row test selects a contracting block with cubic work in the matrix dimension by updating a stored inverse after each row.

Finally, we implement each encoding with a constant number of queries before combining it with the smaller unitary operation. Each reduction therefore requires only one smaller synthesis call. Since the dimension decreases by a constant fraction, the recursion has $\mathcal{O}(n)$ levels and the query costs add to $\mathcal{O}(n)$. The classical evaluator likewise follows the single sequence of phases specified by its input, keeping its work polynomial in the matrix dimension without enumerating all phase histories.

The deterministic compiler in Table~\ref{tab:general} generates and writes the oracle gate list in $\mathcal{O}(N^3n^4)$ bit operations at fixed accuracy using schoolbook arithmetic. We can reduce the dependence on $n=\log N$ by using faster integer arithmetic and reusing the circuits for scalar operations. With linear bit cost for adding gate indices, Appendix~\ref{subsec:fast-bits} gives a generation time of $\mathcal{O}_\alpha(N^3n^2(\log n)^\alpha)$ for every fixed $\alpha>1/2$. This estimate uses Zhou's Boolean circuit implementation~\cite{zhouUniformQFT} of the recent integer multiplication algorithm of OpenAI~\cite{openaiIntegerMultiplication}. The classical multiplication algorithms of Sch\"onhage and Strassen~\cite{schonhageStrassen} and Harvey and van der Hoeven~\cite{harveyVanDerHoeven} already give $N^3n^{2+o(1)}$ bit operations.

To reduce the exponent of $N$ itself, the randomised compiler replaces sequential row selection by tests of sampled output bases. Both these tests and the feedback calculation can then use fast matrix multiplication~\cite{openaiMatrixMultiplication,amanovMatrixPolynomials}. At fixed accuracy and fixed failure probability this gives $\mathcal{O}(N^{9/4+\eta})$ bit operations for every fixed $\eta>0$, while retaining $\mathcal{O}(n)$ quantum queries (Theorem~\ref{thm:subcubic-random}). Note that these asymptotic scaling improvements are for galactic algorithms. Table~\ref{tab:general} gives the bounds for the practical schoolbook implementation analysed above.

For state preparation, the oracle construction also leads to an
efficient gate implementation. The rotation angles in the
Grover-Rudolph construction can be provided by quantum read-only
memory (QROM). With the angle precision chosen separately at each
level, the resulting circuit prepares an arbitrary state of dimension
$N$ to fixed accuracy with $\mathcal{O}(\sqrt N)$ Toffoli gates,
including the cost of the lookups~\cite{lowqrom,berryRapid2025}.
We do not obtain a comparable gate-count improvement for unitary
synthesis. In our construction, the data requested at each reduction
depend on the feedback phases retained from earlier reductions.
Tabulating the answers in QROM would therefore require entries for
the different phase histories. Our evaluator avoids that table by
computing only the answer for the supplied history, but the cost of
performing this computation coherently is not included in the
$\mathcal{O}(n)$ query count. Neither direct tabulation nor the
evaluator analysed here gives a competitive worst-case Toffoli bound.
Appendix~\ref{sec:columns} shows how additional structure can reduce
the gate cost for a fixed family of columns; extending that saving
through the full recursion remains open.

Making the classical evaluator cheaper is therefore a central question for further work. Can the classical dimension dependence be reduced further towards the quadratic size of the dense input, for example by avoiding dense feedback solves or reusing their results across requests? Can the quantum workspace be reduced without losing the linear query bound? Appendix~\ref{app:scalar} shows that $\mathcal{O}(n)$ qubits are possible at fixed accuracy with a Householder construction, but its query count is $\mathcal{O}(N)$. The optimal query count with polynomially many qubits is also unresolved: the known one-query obstruction does not establish a lower bound of $\Omega(n)$ queries, and constant-query constructions whose oracle-query registers contain exponentially many qubits do not settle this regime. Progress on these questions would sharpen our understanding of how query count, quantum workspace and classical compilation cost can be traded against one another.

\section*{Acknowledgments}
DWB worked on this project under a sponsored research agreement with Google Quantum AI.
This project is supported by Australian Research Council Discovery Project DP260102543.
ASR is supported by Sydney Quantum
Academy (SQA). Derivations in this work were developed with GPT-6, GPT-6.2, and GPT-6.3 Astra, and further checked with Fable 5.1.
Lean code was developed with Opus 5.5.

\appendix
\section{Oracle model and synthesis guarantees}\label{app:model}

We begin by stating the deterministic synthesis guarantee behind Table~\ref{tab:general}. The compiler receives approximate entries of $U$ and must produce a single Boolean function that supplies all the data used in the recursion. We first recall how the quantum circuit accesses these data, then specify the accuracy of the classical input and the error we allow in the quantum output.

Unless a different norm is specified, we use the operator norm for matrices and the Euclidean norm for vectors. The adjoint is denoted by $\dagger$, and $X\preceq Y$ means that $Y-X$ is positive semidefinite. We write $\sigma_x,\sigma_y,\sigma_z$ for the Pauli matrices.

\subsection{Boolean queries and numerical input}\label{sec:boolean-input}

Recall from Section~\ref{ov:sec:oracleaccess} that the compiler encodes a requested binary data string $g(c)$ through its parity with a query mask $y$. The Bernstein--Vazirani identity~\cite{bv} therefore implements the lookup
\begin{equation}
 \ket{c,y}\longmapsto\ket{c,y\oplus g(c)}.\label{eq:word}
\end{equation}
The Hadamard and phase-query construction is given in Section~\ref{ov:sec:oracleaccess}. We use this same interface for each binary-string lookup and its inverse. A group of bits in $c$ selects the type of data, so all lookups use one Boolean function. This freedom to choose the encoding matters: access restricted to individual bits of a fixed matrix encoding would be a different oracle model. As throughout the main text, one coherent call counts as one query, while evaluating the Boolean function has its separately stated classical cost.

We now specify how the target matrix is supplied to the classical compiler. The target $U$ is an exact unitary of dimension $N=2^n$, with $n\ge1$. The compiler receives a dense matrix $\widetilde U$ of fixed-point binary approximations in its requested format. Each real and imaginary component is an integer divided by the same power of two, hence a \emph{dyadic rational}:
\begin{equation}
 \widetilde U_{ij}=\frac{a_{ij}+\mathrm{i}b_{ij}}{2^{b_{\rm in}}},
 \qquad a_{ij},b_{ij}\in\mathbb Z.
 \label{eq:binaryinputformat}
\end{equation}
Here $b_{\rm in}$ is the number of fractional bits, and $i,j\in\{0,\ldots,N-1\}$ index matrix entries. We assume a bound on the error in each supplied complex entry,
\begin{equation}
 \max_{i,j}|\widetilde U_{ij}-U_{ij}|\le\delta_{\rm in}.
 \label{eq:inputentryerror}
\end{equation}
Under this input assumption, we obtain the operator-norm bound
\begin{equation}
 \norm{\widetilde U-U}\le N\delta_{\rm in},
 \label{eq:inputoperatorerror}
\end{equation}
by bounding the operator norm by the Frobenius norm. Appendix~\ref{sec:precision} chooses a sufficient input accuracy for the requested output error. The fixed-point input convention ensures that the cost bound does not assume free conversion of arbitrarily long rational descriptions. Equivalently, an input procedure may supply approximations to the requested precision, in which case we add the time needed to acquire them.

We assume $0<\eps\le1/2$ and use $2^{-p}\le\eps$ in the circuit, with $p=\lceil\log(1/\eps)\rceil$. 

The circuit uses $H,T,T^\dagger$ and CNOT outside its oracle calls. As in the main text, the qubit count includes the data register, the registers storing earlier phase values, the full oracle input and response registers, and all temporary work qubits. We count the Boolean circuit for evaluating $f$ separately. A reversible implementation of this evaluator would incur its own gate and workspace costs.

For classical computation we use an indexed bit-cost model. In addition to bit operations on the data, we charge for reading and writing memory according to the lengths of the indices and values. In particular, the compiler must write the indices identifying the inputs to each Boolean gate. Appendix~\ref{subsec:cubic-bits} counts this work explicitly. Table~\ref{tab:appendixroute} outlines the proof and lists the additional results.

\begin{table}[!t]
\centering\small
\renewcommand{\arraystretch}{1.13}
\begin{tabular}{@{}
  >{\centering\arraybackslash}p{0.10\linewidth}
  @{\hspace{0.04\linewidth}}
  >{\raggedright\arraybackslash}p{0.52\linewidth}
  @{\hspace{0.04\linewidth}}
  >{\raggedright\arraybackslash}p{0.30\linewidth}
  @{}}
\toprule
\multicolumn{1}{@{}p{0.10\linewidth}@{\hspace{0.04\linewidth}}}{Appendix}
  & Capability established & Use in the argument\\
\midrule
\ref{app:model}
  & Input model, counted resources and output guarantees
  & Specifies the synthesis task\\
\ref{sec:rows}
  & A contracting block of constant-fraction dimension
  & Makes visit tails decay\\
\ref{sec:feedback}
  & Recovery from two encodings and a smaller controlled unitary
  & Defines one reduction\\
\ref{sec:encoder}
  & Constant-query implementations of the encoders
  & Makes the reduction executable\\
\ref{sec:assembly}
  & Recursive circuit and finite-precision evaluation
  & Bounds error and queries\\
\ref{sec:columns}
  & Gate bounds for labelled columns of a fixed family
  & Separate structural result\\
\ref{app:scalar}
  & Reusable-workspace synthesis and exact scalar feedback
  & Alternative constructions\\
\ref{app:refined}
  & Phase registers, elementary gates and classical bit costs
  & Completes the proof of Theorem~\ref{thm:refined}\\
\ref{sec:lean}
  & Summary of the Lean formalisation
  & Records verification scope\\
\ref{app:subcubic-random}
  & Randomised compilation by fast matrix multiplication
  & Proves Theorem~\ref{thm:subcubic-random}\\
\bottomrule
\end{tabular}
\caption{The proof of Theorem~\ref{thm:refined} runs through Appendices~\ref{sec:rows}--\ref{sec:assembly} and~\ref{app:refined}. The other appendices give additional results and describe the scope of formal verification.}
\label{tab:appendixroute}
\end{table}

\subsection{Deterministic synthesis}

We give error bounds for two versions of the circuit. In the first, as in the introduction, we discard the work registers and consider only the error on the data register. In the second, we also require the work registers to return close to their initial state.

To quantify the error on the data register, let $Q_f$ denote the circuit with Boolean oracle $f$ and let $W$ denote its work registers, initially in $\ket0_W$. Discarding $W$ leaves the channel
\begin{equation}
 \mathcal C_f(\rho):=\Tr_W\!\left[Q_f\bigl(\rho\otimes\ket0_W\bra0_W\bigr)Q_f^\dagger\right].
 \label{eq:implementeddatachannel}
\end{equation}
To compare $\mathcal C_f$ with the target channel $\rho\mapsto U\rho U^\dagger$, we use the diamond norm without a factor of $1/2$. Thus, for a linear map $\Theta$ on operators, we take
\begin{equation}
 \norm{\Theta}_{\diamond}
 :=\sup_{\mathcal H_{\rm ref}}\sup_{X\ne0}
 \frac{\norm{(\Theta\otimes{\rm id}_{\rm ref})(X)}_1}{\norm X_1}.
 \label{eq:diamondconvention}
\end{equation}
The first supremum is over finite-dimensional reference systems, and $X$ acts on the system together with the reference. The norm $\norm{\cdot}_1$ is the trace norm, and ${\rm id}_{\rm ref}$ is the identity map on reference operators.

The second version still uses the same Boolean oracle $f$. To bring the work registers closer to zero, we exploit the fact that a single round of amplitude amplification takes a success amplitude of $1/2$ to one. In our construction, $Q_f$ already returns all work qubits to zero with probability close to one. We therefore first halve the corresponding amplitude by adding two fresh qubits to $W$, applying a Hadamard to each and including both in the zero test. As we show in Appendix~\ref{sec:assembly}, one round of amplification then suppresses the amplitude outside the all-zero subspace of $W$.

\begin{theorem}[Deterministic oracle synthesis]\label{thm:refined}
Let $n\ge1$, $N=2^n$ and $0<\eps\le1/2$. Define the parameters used in the bounds by
\begin{subequations}\label{eq:refined-count-parameters}
\begin{align}
 p&:=\lceil\log(1/\eps)\rceil,\\
 b&:=n+p+1,\\
 v&:=1+n+\lceil\log(b+2)\rceil .
\end{align}
\end{subequations}
For each $n,p$, a uniform algorithm generates a quantum circuit $Q_f$ in time polynomial in $n+p$, independently of $U$. Given a target in the input model of Eqs.~\eqref{eq:binaryinputformat}--\eqref{eq:inputoperatorerror} with the accuracy specified in Appendix~\ref{sec:inputprecision}, a deterministic classical compiler constructs a Boolean circuit for $f$. It suffices to supply $\mathcal{O}(b)$ fractional bits per real and imaginary component.

\begin{enumerate}
\item With the workspace initially zero, $Q_f$ implements the channel $\rho\mapsto U\rho U^\dagger$ on the data register to diamond-norm error at most $\eps$ after the workspace is discarded.
\item The amplified circuit, which calls $Q_f$ twice and $Q_f^\dagger$ once, approximates the isometry $x\mapsto Ux\otimes\ket0_W$ to operator-norm error at most $\eps$. Its joint output channel on the data and workspace approximates $\rho\mapsto U\rho U^\dagger\otimes\ket0_W\bra0_W$ to diamond-norm error at most $\eps$.
\end{enumerate}
Both circuits make $\mathcal{O}(n)$ Boolean queries, use $\mathcal{O}\bigl(n^2\log(n/\eps)\bigr)$ total qubits including the oracle input register, and use $\mathcal{O}\bigl([n^2+\log\log(n/\eps)]\log(n/\eps)\bigr)$ elementary gates outside the oracle.

The compiler produces a single bounded-fan-in Boolean evaluator of size
\begin{equation}
 S=\mathcal{O}\!\left(N^2[N+\log(1/\eps)]\log^2(N/\eps)\right).
 \label{eq:refined-table-size}
\end{equation}
In the indexed bit-cost model, evaluating its explicit gate list at one input takes $\mathcal{O}(Sv)$ bit operations and generating the list takes $\mathcal{O}(Sv^2)$, where $v=\Theta\bigl(\log(N\log(1/\eps))\bigr)$.
\end{theorem}

At fixed accuracy the number of qubits and the number of elementary gates outside the oracle are both $\mathcal{O}(n^2\log(n+1))$. Increasing the precision lengthens the oracle inputs and increases the work between queries, while the query count stays linear in $n$. On the classical side, fixing $p$ gives $S=\mathcal{O}(N^3n^2)$ and $v=\Theta(n)$. Thus we spend $\mathcal{O}(N^3n^4)$ bit operations once per target to generate and write the list. Each subsequent evaluation at a given input takes $\mathcal{O}(N^3n^3)$ bit operations.

To prove Theorem~\ref{thm:refined}, we first show how to choose the output permutation at each step of the recursion (Appendix~\ref{sec:rows}). This choice makes repeated visits to the eliminated coordinates decay geometrically. We can then recover the unitary from two encodings and a single smaller unitary (Appendix~\ref{sec:feedback}), implement the encodings (Appendix~\ref{sec:encoder}) and bound the error and query count of the whole recursion (Appendix~\ref{sec:assembly}).

For the gate and qubit counts it matters how we store the phases and perform the rotations. Appendix~\ref{app:refined} gives the implementation used in Table~\ref{tab:general} and counts the cost of constructing and evaluating its oracle. Readers following the proof can go directly there from Appendix~\ref{sec:assembly}.

\section{Selection of a contracting submatrix}\label{sec:rows}

At a step of the recursion we want to eliminate the last $s$ inputs of a $d$-dimensional unitary, leaving $k=d-s$ inputs for the smaller problem. Each additional visit to the eliminated coordinates contributes a factor of the $s\times s$ block $D$ in the feedback expansion of Section~\ref{ov:sec:feedback}. To make these contributions decay rapidly, we need $\norm D\le1/2$ even when $s$ is a constant fraction of $d$.

We can choose which $s$ outputs to pair with the eliminated inputs. Let $Y$ consist of the last $s$ columns of the unitary and write $v_i^\dagger$ for its $i$th row. If we move the rows indexed by $\mathcal I$ to the last $s$ positions, then $D=Y_{\mathcal I}$ in the chosen row order, so
\begin{equation}
 \norm D^2=\lambda_{\max}\!\left(\sum_{i\in\mathcal I}v_i v_i^\dagger\right).
 \label{eq:chosen-gram}
\end{equation}
Even short rows can contribute to the same eigenvalue if they point in the same direction. Bounding the row lengths separately could therefore lose a factor of $\sqrt s$ in $\norm D$. Following the idea of a moving upper bound on the eigenvalues~\cite{bss}, we instead keep track of how much we can still add in each direction. The key to the cubic cost in Section~\ref{ov:sec:classicalcosts} is that we can decide whether to accept each row as we encounter it, without revisiting any earlier row.

\begin{lemma}[One-pass selection]\label{lem:stream-rows}
Let $1\le s\le d/64$, and let $Y'$ approximate a $d\times s$ matrix $Y$ with $\norm Y\le1$ and $\norm{Y'-Y}\le1/16$. A deterministic scan of the rows of $Y'$ selects $s$ distinct indices $\mathcal I$ such that $\norm{Y_{\mathcal I}}<1/2$. Given the rounded entries specified below, the scan uses $\mathcal{O}(ds^2(1+\log d)^2)$ Boolean gates.
\end{lemma}
\begin{proof}
In the recursion, $Y'$ consists of the last $s$ columns of our numerical approximation to the current unitary. The scan has to guarantee a norm bound for the \emph{exact} columns $Y$. We therefore leave room for the input error and for rounding during the scan.

We need only make the row decision to constant operator-norm accuracy. Round each real and imaginary component of $Y'$ to $\lceil\log d\rceil+10$ fractional bits. The rounded matrix $Y_0$ satisfies $\norm{Y_0-Y'}\le\norm{Y_0-Y'}_{\mathrm F}\le1/64$. Write $x_i^\dagger$ for row $i$ of $(7/8)Y_0$. This scaled matrix is a contraction, since $(7/8)(1+1/16+1/64)<1$. Thus the sum of $x_i x_i^\dagger$ over any subset is at most $I_s$. Only the row decision uses these short binary approximations. We permute the original full-precision numerical matrix before computing the feedback.

Number the rows from $1$ to $d$. Put $b_0=\alpha=1/16$ and $\nu=1/256$. If $j$ rows have been scanned, the exact expression whose inverse we want to maintain is
\begin{equation}
 B_j=b_0 I+\alpha\sum_{i\le j}x_i x_i^\dagger
            -\sum_{i\le j,\ i\ \mathrm{accepted}}x_i x_i^\dagger .
 \label{eq:stream-barrier}
\end{equation}
The first two terms give the allowance for the sum of the accepted outer products. Each row increases this allowance by $\alpha x_i x_i^\dagger$, and accepting the row uses $x_i x_i^\dagger$ of it. Since the allowance is at most $(b_0+\alpha)I$, keeping $B_j$ positive would give the upper bound $(b_0+\alpha)I$ on the sum of their outer products. We show below how much this bound changes when we round.

To test a new row $x^\dagger$, we maintain a positive definite
matrix $R$, initially $b_0^{-1}I$, such that $R^{-1}$ approximates
$B_j$.
The inverse weights directions in which we have little remaining allowance more heavily. We compute
\begin{equation}
 y:=Rx,\qquad l:=x^\dagger y,\qquad w:=l+\nu\norm y^2 .
 \label{eq:stream-score}
\end{equation}
We accept the row if $w\le1/2$. The term $l$ controls whether the updated matrix stays positive. The additional term $\nu\norm y^2$ lets us track how much the trace of the inverse changes. This will let us bound both the number of accepted rows and the number of bits needed to store $R$, since $\norm R\le\Tr R$ for positive $R$.

On acceptance we add $\sigma xx^\dagger$ to $B_j$ with $\sigma=\alpha-1$, and on rejection we do the same with $\sigma=\alpha$. In either case the rank-one inverse formula gives the update before rounding,
\begin{equation}
 R'=R-\frac{\sigma yy^\dagger}{1+\sigma l}
    =(R^{-1}+\sigma xx^\dagger)^{-1}.
 \label{eq:stream-update}
\end{equation}
For positive $R$, the denominator is at least one on rejection and greater than $1/2$ on acceptance, since $l\le w\le1/2$ there. Thus $R'$ remains positive. There is one dense matrix--vector product and one outer-product update per inspected row.

To see why the rule selects enough rows, let $A_j$ denote the number accepted and consider
\begin{equation}
 \Psi(R,A_j)=\ln\det(R^{-1})-\nu\Tr R+A_j .
 \label{eq:stream-potential}
\end{equation}
Each acceptance increases $A_j$ by one, but reduces the remaining allowance. A rejection, on the other hand, increases the allowance in precisely the direction that gave a large score. We will show that in either case $\Psi$ increases by at least $1/33$. Since the two matrix terms together have an upper bound independent of the number of rows scanned, this forces the scan to accept enough rows.

For the unrounded update, the determinant lemma and Eq.~\eqref{eq:stream-update} give
\begin{equation}
 \Psi(R',A_{j+1})-\Psi(R,A_j)
 =\ln(1+\sigma l)+\frac{\nu\sigma\norm y^2}{1+\sigma l}
   +(A_{j+1}-A_j).
 \label{eq:stream-potentialchange}
\end{equation}
Using $\ln t\ge1-1/t$ for $t>0$, the first two terms are at least $\sigma w/(1+\sigma l)$. On acceptance, $\sigma=\alpha-1$ and $A_{j+1}-A_j=1$. Since $l\le w\le1/2$, we obtain
\begin{equation}
 \Psi(R',A_{j+1})-\Psi(R,A_j)
 \ge1-\frac{(1-\alpha)w}{1-(1-\alpha)l}
 \ge\frac{2}{17}.
 \label{eq:stream-acceptgain}
\end{equation}
On rejection, the accepted-row count stays fixed, but $\sigma=\alpha$ and $w>1/2$. Because $l\le w$, the matrix terms alone give
\begin{equation}
 \Psi(R',A_{j+1})-\Psi(R,A_j)
 \ge\frac{\alpha w}{1+\alpha l}
 >\frac{\alpha}{2+\alpha}=\frac1{33}.
 \label{eq:stream-rejectgain}
\end{equation}
Thus both decisions make the required progress. The potential is used only in the proof. The algorithm needs just the score $w$.

We choose the rounding so that it cannot decrease either matrix term in Eq.~\eqref{eq:stream-potential}. Use the power-of-two mesh $h_{\rm row}=2^{-\lceil\log(2^{14}ds)\rceil}$. Round each independent real and imaginary part of $R'$ to this mesh, with conjugate entries rounded together and a real diagonal, then subtract $2s h_{\rm row}I$. The stored new inverse is $R'+E_{\rm round}$, where $-4s h_{\rm row} I\preceq E_{\rm round}\preceq0$: before the subtraction the Hermitian entrywise error has operator norm at most $2s h_{\rm row}$. Provided the rounded inverse stays positive, $\Tr(R'+E_{\rm round})\le\Tr R'$ and $\det(R'+E_{\rm round})\le\det R'$. Thus the rounded update still gains at least $1/33$ per row.

For positivity and the norm of the selected block, compare the matrix $R^{-1}$ with $B_j$ in Eq.~\eqref{eq:stream-barrier}, using the rows \emph{actually} accepted. The two matrices initially coincide. At the next decision both change by $\sigma xx^\dagger$ before rounding, so
\begin{equation}
 C_{\rm step}-B_{j+1}=R^{-1}-B_j,\qquad C_{\rm step}:=(R')^{-1}.
 \label{eq:stream-same-update}
\end{equation}
Suppose inductively that $\norm{R^{-1}-B_j}\le1/1024$. Since $C_{\rm step}$ is positive and $B_{j+1}\preceq(b_0+\alpha)I$, we have $\norm{C_{\rm step}}\le b_0+\alpha+1/1024<1$. In particular $R'\succeq I$, so rounding by $E_{\rm round}$ preserves positivity and changes the inverse of the stored matrix by at most
\begin{equation}
 \norm{(R'+E_{\rm round})^{-1}-C_{\rm step}}\le\frac{\norm{E_{\rm round}}}{1-\norm{E_{\rm round}}}\le8s h_{\rm row}.
 \label{eq:stream-backward}
\end{equation}
Summing these changes gives $\norm{R^{-1}-B_j}\le8ds h_{\rm row}\le1/2048$ after every initial sequence of inspected rows, closing the induction.

We can now turn the potential increase into a lower bound on the number of accepted rows. Initially,
\begin{equation}
 \Psi(b_0^{-1}I,0)=s\ln b_0-\frac{\nu s}{b_0}.
 \label{eq:stream-initialpotential}
\end{equation}
After the scan, the potential is at least this value plus $d/33$. On the other hand, $\lambda_{\max}(R^{-1})\le b_0+\alpha+1/2048$ and $-\nu\Tr R\le0$, so
\begin{equation}
 \Psi(R,A_d)\le s\ln(b_0+\alpha+1/2048)+A_d.
 \label{eq:stream-finalpotential}
\end{equation}
Combining the lower and upper bounds gives
\begin{equation}
 A_d\ge \frac d{33}-s\ln\!\frac{b_0+\alpha+1/2048}{b_0}
                        -\frac{\nu s}{b_0}>s \qquad (d\ge64s).
\end{equation}
We return the first $s$ accepted indices. Their outer products sum to at most the sum over all acceptances, which is bounded by $(b_0+\alpha+1/2048)I$ by Eq.~\eqref{eq:stream-barrier} and the bound on $\norm{R^{-1}-B_d}$. Undoing the factor $7/8$ and allowing for both errors in the columns gives
\begin{equation}
 \norm{Y_{\mathcal I}}
 \le \tfrac87\sqrt{1/8+1/2048}+1/64+1/16<1/2 .
 \label{eq:stream-trueblock}
\end{equation}

It remains to bound the cost of the scan. This is where the trace term in Eq.~\eqref{eq:stream-potential} is particularly useful. After any number of inspected rows, the potential is at least its initial value. Using $A_j\le d$ and the same upper bound on the log determinant as above therefore bounds $\nu\Tr R$ by $d+s\ln[(b_0+\alpha+1/2048)/b_0]+\nu s/b_0$. Thus $\norm R=\mathcal{O}(d)$, so the dyadic entries of $R$ require only $\mathcal{O}(1+\log d)$ bits including the integer part. In the formulae for $y,l,w$ and the new inverse, each sum contains at most $s$ terms and there are only constantly many successive products. Exact numerators and denominators before rounding therefore have the same asymptotic bit length. Schoolbook multiplication and long division on these binary numbers each cost $\mathcal{O}((1+\log d)^2)$ Boolean gates, giving the claimed bound for the scan. A fixed circuit reads all $d$ rows and keeps the first $s$ acceptance flags. Software may stop at its $s$th acceptance.
\end{proof}

For Theorem~\ref{thm:refined} we take $s=\lfloor d/128\rfloor$ whenever $d\ge256$. We leave the unselected rows in their original relative order and place the selected rows last, in the order of acceptance. Reordering the selected rows would leave $\norm D$ unchanged. What matters for the recursion is that every evaluation with the same earlier phases chooses the same permutation. We apply it to the full-precision matrix before computing the smaller feedback matrix.

The quantum circuit undoes this reordering on the output. To implement a permutation we compute the new index into a zero register, swap the two registers and use the inverse permutation to erase the old index. Appendix~\ref{sec:assembly} specifies the action of the two lookups on the extra binary labels.

Since $s\ge d/256$, after $J=\mathcal{O}(n+1)$ reductions the dimension is below $256$. Thus the dimensions are fixed in advance even though the permutations depend on the phases. Summing the scan costs along any one history gives $\mathcal{O}(N^3(n+1)^2)$ Boolean gates. Lemma~\ref{lem:stream-rows} also permits $s=\lfloor d/64\rfloor$. Appendix~\ref{subsec:fraction} gives a different test that permits a still larger fraction.

\section{Recovery of the unitary from feedback}\label{sec:feedback}

Section~\ref{ov:sec:feedback} introduced the feedback map, and Section~\ref{ov:sec:recovery} explained how the phase register retains the eliminated amplitudes. We now give the finite encodings and prove their recovery bound. By Appendix~\ref{sec:rows}, we can permute the outputs so that $\norm D\le r$ with $r=1/2$. When we keep at most $L$ visits, each omitted geometric tail is of order $r^L$. We will show why the error after decoding is only of order $r^{2L}$. We first recall the feedback identity for that permuted unitary, then use its phase dependence to encode all $d$ input coordinates in $k=d-s$ data coordinates per phase value.

After the row permutation, the current unitary has the form
\begin{equation}
 V=\begin{pmatrix}A&B\\C&D\end{pmatrix}.
\end{equation}
Here $A\in\mathbb C^{k\times k}$ acts on the retained coordinates, while $D\in\mathbb C^{s\times s}$ acts on the eliminated coordinates and satisfies $\norm D\le r$ for a fixed $r<1$; the synthesis uses $r=1/2$. The off-diagonal blocks map between these spaces: $B\in\mathbb C^{k\times s}$ and $C\in\mathbb C^{s\times k}$. The $s$-dimensional unitary $Z$ maps the last output $v$ to the last input $Zv$. For a retained input $u\in\mathbb C^k$, the lower block equation is $v=Cu+DZv$. Solving it and substituting the result in the upper block gives the \emph{transfer function} already defined in Eq.~\eqref{ov:eq:transfer}, namely
\begin{equation}
 F(Z)= A+BZ(I-DZ)^{-1}C.\label{eq:feedback}
\end{equation}
Since $\norm{DZ}\le r$, the inverse exists and has norm at most $(1-r)^{-1}$. As in Eq.~\eqref{ov:eq:feedbackaction}, the feedback relation is
\begin{equation}
 V\binom{u}{Zv}=\binom{F(Z)u}{v}.
 \label{eq:appendixfeedbackaction}
\end{equation}
The two entries of each column are components of a direct sum. Since $V$ and $Z$ preserve norms, this identity implies
\begin{equation}
 \norm u^2+\norm v^2=\norm{F(Z)u}^2+\norm v^2.
 \label{eq:feedbacknormcancellation}
\end{equation}
Cancelling the feedback contribution gives $\norm{F(Z)u}=\norm u$. The square matrix $F(Z)$ is therefore unitary. This argument permits any unitary $Z$. We next choose diagonal $Z$ so that each visit to an eliminated coordinate contributes its own identifiable phase.

\subsection{Input and output encodings}

Our next task is to recover the full unitary $V$ from a controlled family of the smaller unitaries $F(Z)$. We will encode the eliminated coordinates in the dependence on the phases, so that reducing the data dimension from $d$ to $k$ does not discard their information. The phases have two distinct jobs. A common phase separates contributions with different numbers of visits and gives the orthogonality needed for recovery. Additional phases will identify which eliminated coordinates were visited, including repetitions. We need this second property when implementing the encoders in Appendix~\ref{sec:encoder}, where it allows us to erase a saved input index. We first prove recovery using the common phase. This proof works for either choice of phase registers in Section~\ref{ov:sec:compactphases}.

For concreteness, we write the proof for registers of equal length. With this choice we can see directly how to decode the visits from power sums (Appendix~\ref{sec:phasegrid}). We use these registers in the randomised construction of Appendix~\ref{app:subcubic-random}. For Theorem~\ref{thm:refined} we use the shorter registers of Appendix~\ref{subsec:binary-grid}, which give the same orthogonality and decoding properties at a lower Fourier transform cost.

Fix the implemented visit cutoff $L\ge1$. To make the phase averaging in Section~\ref{ov:sec:recovery} exact for the visit counts used below, take a modulus $M>2L$ (Appendix~\ref{sec:phasegrid} fixes a power of two) and the finite phase set
\begin{equation}
 G:=(\mathbb Z/M\mathbb Z)^{L+1}.
 \label{eq:appendixphaseset}
\end{equation}
A label $z\in G$ specifies $L+1$ discrete phase coordinates. For a frequency $w\in G$, the associated Fourier phase, or character, is
\begin{equation}
 \chi_w(z):=\exp(2\pi i\,w\cdot z/M).
 \label{eq:appendixcharacter}
\end{equation}
Assign each eliminated coordinate $i\in\{1,\ldots,s\}$ a frequency $\nu_i\in G$ whose zeroth coordinate is one, and define its diagonal phase through
\begin{equation}
 Z(z):=\operatorname{diag}(\chi_{\nu_1}(z),\ldots,\chi_{\nu_s}(z)).
 \label{eq:appendixphasematrix}
\end{equation}
We choose the remaining frequency coordinates in Appendix~\ref{sec:phasegrid}. Writing $\omega=\exp(2\pi i z_0/M)$, we have $Z=\omega W$, where the diagonal unitary $W$ depends only on the other phase coordinates. A term with $m$ visits therefore carries the common factor $\omega^m$, or $\overline\omega^m$ when the phases are conjugated. Averaging over $z_0$ gives
\begin{equation}
 \frac1M\sum_{\omega^M=1}\omega^{m-m'}=\delta_{m,m'},
 \qquad 0\le m,m'\le2L.
 \label{eq:degreeorthogonality}
\end{equation}
Here $\delta_{m,m'}$ is one when the visit counts agree and zero otherwise. Thus different visit counts occupy orthogonal Fourier components. We allow counts through $2L$ for the error comparison, although the circuit itself will only use counts through $L$.

For each $z$, the feedback solution tells us which extra $s$ components accompany an input $u$ in the retained space. The full input to $V$ is $(u,Z(I-DZ)^{-1}Cu)$. We also want to describe its full output in terms of the retained output $y=F(Z)u$. Applying $V^\dagger$ to $(y,v)$ gives $Zv=B^\dagger y+D^\dagger v$, and hence $v=Z^\dagger B^\dagger y+Z^\dagger D^\dagger v$. Each visit contributes one phase factor, so the visit count is also the degree in these factors. Expanding the two solutions and keeping terms with at most $t$ visits gives the following $d\times k$ matrices, with $Z=Z(z)$,
\begin{align}
 E_t(z)&:=\begin{pmatrix}I_k\\ \sum_{m=1}^t Z(DZ)^{m-1}C\end{pmatrix},\label{eq:fields}\\
 R_t(z)&:=\begin{pmatrix}I_k\\ \sum_{m=1}^t (Z^\dagger D^\dagger)^{m-1}Z^\dagger B^\dagger\end{pmatrix}.\label{eq:reversefields}
\end{align}
The matrices themselves take a smaller vector to a larger one. We use their \emph{adjoints} to encode a vector $x\in\mathbb C^d$ in the smaller data space together with the phase register. In terms of these matrices, the input and output encodings from Section~\ref{ov:sec:recovery}, with a general visit cutoff $t$, are respectively
\begin{align}
 \Ein_t x&=|G|^{-1/2}\sum_{z\in G}\ket z\otimes E_t(z)^\dagger x,\label{eq:fieldmaps}\\
 \Rout_t x&=|G|^{-1/2}\sum_{z\in G}\ket z\otimes R_t(z)^\dagger x .\label{eq:outfieldmap}
\end{align}
In particular, the directions of the maps are
\begin{align}
 E_t(z),R_t(z)&:\mathbb C^k\longrightarrow\mathbb C^d,\\
 \Ein_t,\Rout_t&:\mathbb C^d\longrightarrow\mathbb C^{|G|}\otimes\mathbb C^k.
 \label{eq:encoderdomains}
\end{align}
The adjoints in the definitions above are therefore essential: they convert the $d$ input coordinates into amplitudes on the smaller data register together with the phase register. For example, a retained basis vector appears in every phase branch with the same amplitude. For an eliminated basis vector the lower blocks in Eqs.~\eqref{eq:fields} and~\eqref{eq:reversefields} give phase-dependent amplitudes instead. This is where the missing coordinates are stored. Recall that $\widetilde F=\sum_z\ket z\bra z\otimes F(Z(z))$ is one controlled application of the smaller unitary. Our aim is to implement $V$ by encoding with $\Ein_L$, applying $\widetilde F$, and decoding with $\Rout_L^\dagger$.

To connect these definitions with the swap example in Section~\ref{ov:sec:recovery}, recall the case $k=s=1$ in which $V$ interchanges the two coordinates. Then $A=D=0$ and $B=C=1$. Denote the single diagonal phase by $\zeta$. Only one visit is possible, and the smaller unitary is simply the scalar $F(\zeta)=\zeta$. For an arbitrary input $(x_0,x_1)$ the input encoder puts $x_0+\overline\zeta\,x_1$ in the phase branch $\zeta$, apart from the common uniform amplitude. Multiplying by the smaller unitary gives
\begin{equation}
 \zeta(x_0+\overline\zeta\,x_1)=x_1+\zeta x_0.
 \label{eq:swapfeedback}
\end{equation}
By the definition of $R_t$ this is precisely the output encoding of $(x_1,x_0)$. The constant and phase-dependent terms have exchanged roles. Because the constant and first harmonics are orthogonal in the phase register, the output decoder recovers both coordinates. This example is exact at degree one. Appendix~\ref{sec:scalarfactor} gives a separate exact factorisation when one coordinate is eliminated, identifying the two-dimensional operation that restores that coordinate. For a general $D$, repeated visits give higher harmonics, and we must bound the error caused by discarding them.

\begin{lemma}[Truncation in the recovered block]\label{lem:tail}
For $t\in\{L,2L\}$ and $T\in\{\Ein_t,\Rout_t\}$, we have $0\preceq I-T^\dagger T\preceq r^{2t}I$. The recovered operator satisfies
\begin{equation}
 \norm{\Rout_L^\dagger\widetilde F\Ein_L-V}
 \le\left(3+\frac{2(1+r^L)}{1-r}\right)r^{2L}.
 \label{eq:sandwich}
\end{equation}
\end{lemma}
\begin{proof}
Each omitted geometric tail has norm of order $r^L$. We need to explain why the error after decoding is of order $r^{2L}$. We first show that different degrees are orthogonal on averaging over the common phase. This gives both the norm preserved by each encoder and an orthogonality relation between its retained and omitted terms.

Fix the other phases and write $Z=\omega W$, where $\omega$ ranges over the $M$th roots of unity and $W$ is fixed. The lower block of $E_t$ at degree $m$ is $\omega^m (WD)^{m-1}WC$. In $\Ein_t^\dagger\Ein_t$ the average over $\omega$ removes all cross terms between distinct degrees, including those with the degree-zero upper block. Write $T_0=WD$. Unitarity gives $CC^\dagger=I-DD^\dagger$, so the part on the eliminated indices is
\begin{equation}
 \sum_{a=0}^{t-1} T_0^a(I-T_0T_0^\dagger)(T_0^a)^\dagger
 = I-T_0^t(T_0^t)^\dagger.
\end{equation}
Each summand is the difference between two successive powers times their adjoints. The missing positive term thus has norm at most $r^{2t}$. The retained indices contribute the identity. For the output encoder the common phase is conjugated, and the same telescoping sum uses $W^\dagger D^\dagger$ and $B^\dagger B=I-D^\dagger D$. Averaging over the other phase variables proves the first assertion.

Let $E_\infty(z)$ and $R_\infty(z)$ denote the matrices of Eqs.~\eqref{eq:fields} and~\eqref{eq:reversefields} with every degree $m\ge1$ included. The two series converge because $\norm{DZ}\le r$, and the lower blocks are $Z(I-DZ)^{-1}C$ and $(I-Z^\dagger D^\dagger)^{-1}Z^\dagger B^\dagger$. The forward and reverse feedback equations then give $VE_\infty(z)=R_\infty(z)F(Z)$. Taking adjoints and using the unitarity of $F(Z)$ and $V$ yields $F(Z)E_\infty(z)^\dagger=R_\infty(z)^\dagger V$. The two tails after degree $t$ each have norm at most $r^t/(1-r)$ for every choice of feedback phases. The same bound applies to the corresponding maps into the uniformly weighted phase register. It follows that
\begin{equation}
 \norm{\widetilde F\Ein_t-\Rout_t V}\le 2r^t/(1-r).\label{eq:inter}
\end{equation}

To gain the second factor $r^L$, use degree $2L$ just for the comparison. Let $X=\Ein_{2L}-\Ein_L$ and $Y=\Rout_{2L}-\Rout_L$ contain the degrees $L+1,\ldots,2L$. Within each encoder these degrees are orthogonal to its first $L$ degrees. In particular,
\begin{align}
 \Ein_L^\dagger X&=0,\label{eq:tailorthogonality}\\
 \Rout_L^\dagger Y&=0,\label{eq:outputtailorthogonality}\\
 X^\dagger X&=\Ein_{2L}^\dagger\Ein_{2L}-\Ein_L^\dagger\Ein_L
 \preceq r^{2L}I.\label{eq:inputtailnorm}
\end{align}
Equation~\eqref{eq:inputtailnorm} uses the first assertion of the lemma and gives $\norm X\le r^L$. The same argument gives $\norm Y\le r^L$. The discrepancy $H:=\widetilde F\Ein_{2L}-\Rout_{2L}V$ already has norm at most $2r^{2L}/(1-r)$ by Eq.~\eqref{eq:inter}. Substitution now gives
\begin{equation}
 \Rout_L^\dagger\widetilde F\Ein_L-V
  =(\Rout_L^\dagger\Rout_L-I)V+\Rout_L^\dagger H-\Rout_L^\dagger\widetilde F X .
\end{equation}
Only the last term could still be of order $r^L$. Write $\Rout_L^\dagger=\Rout_{2L}^\dagger-Y^\dagger$ and take the adjoint of the definition of $H$. This gives $\Rout_{2L}^\dagger\widetilde F=V\Ein_{2L}^\dagger-VH^\dagger\widetilde F$. Its first term acts on $X$ through $\Ein_{2L}^\dagger X=X^\dagger X$, since $\Ein_L^\dagger X=0$. Consequently
\begin{equation}
 \norm{\Rout_L^\dagger\widetilde F X}
   \le\norm X^2+\norm H\norm X+\norm Y\norm X .
\end{equation}
The formerly linear term in $X$ now contributes only products of two tail norms or a tail norm times $\norm H$. Combining the estimates gives Eq.~\eqref{eq:sandwich}. The circuit itself only needs the degree-$L$ encoders.
\end{proof}

\subsection{Finite phases and visit decoding}\label{sec:phasegrid}

We have used the common phase to distinguish the number of visits. To erase the saved input index in Appendix~\ref{sec:encoder}, we also need to know \emph{which} coordinates were visited. As in Section~\ref{ov:sec:compactphases}, we encode the first $L$ power sums of their indices in the remaining phase coordinates. We now choose the prime and modulus so that we can recover the full unordered list, including repetitions, from a Fourier frequency.

Choose one prime $N+L<P\le 2(N+L)$ by Bertrand's postulate. Fix $M$ to be the smallest power of two strictly greater than $\max\{2L(2(N+L)-1),4L+1\}$. Thus $P>\max(s,L)$, $M>2L(P-1)$ and $M\ge4L+2$. This specifies the modulus in the phase set $G$ used above. Recall that $\chi_w(z)=\exp(2\pi i\,w\cdot z/M)$. We now fix the previously unspecified frequency coordinates by assigning to each eliminated index $i\in\{1,\ldots,s\}$ the frequency $\nu_i$ and the corresponding diagonal phase,
\begin{align}
 \nu_i&:=(1,i\bmod P,i^2\bmod P,\ldots,i^L\bmod P),\\
 Z(z)&=\diag(\chi_{\nu_1}(z),\ldots,\chi_{\nu_s}(z)).\label{eq:grid}
\end{align}
For $m$ visits to $i_1,\ldots,i_m$, multiplication of characters adds frequencies. The resulting frequency is $w=\sum_{j=1}^m \nu_{i_j}$ or its negative if the phases are conjugated. After removing the known sign, coordinate zero gives $m$. For $m\le L$ none of the sums of integer representatives in the other coordinates wraps modulo $M$. Reducing them modulo $P$ therefore gives the power sums in $\mathbb F_P$, the field of residues modulo $P$. Division by a nonzero residue in this field means multiplication by its inverse modulo $P$. We now recover the indices from these power sums. Denote the recovered $j$th power sum by $p_j$ and the elementary symmetric coefficient of degree $\ell$ by $e_\ell$. Newton's identities give a successive calculation, starting from $e_0=1$:
\begin{equation}
 \ell e_\ell=\sum_{j=1}^{\ell}(-1)^{j-1}e_{\ell-j}p_j,
 \qquad 1\le\ell\le m.
 \label{eq:newtondecoding}
\end{equation}
Each division by $\ell$ is permitted in $\mathbb F_P$ because $P>m$. The coefficients specify the monic polynomial
\begin{equation}
 \sum_{\ell=0}^{m}(-1)^\ell e_\ell\lambda^{m-\ell}
   =\prod_{j=1}^{m}(\lambda-i_j).
 \label{eq:visitpolynomial}
\end{equation}
Its roots are precisely the visited indices, with their visit multiplicities. We scan $1,\ldots,s$, dividing repeatedly by $\lambda-i$ when $i$ is a root. Since $P>s$, distinct allowed indices remain distinct in the field, and this bounded scan recovers the entire list. To handle arbitrary oracle inputs the evaluator checks the degree and recomputes the frequency from the proposed list.

Decoding visits through degree $L$ only needs that $P$ is prime, $P>\max(s,L)$ and $M>L(P-1)$. The last condition keeps the sums from wrapping and, since $P\ge2$, gives $M>L$, so the degree coordinate is unambiguous. We also use the register to distinguish \emph{degrees} up to $2L$ in the error analysis. There we compare exponents of the same sign, so $M>2L$ suffices even when two longer lists with the same degree have the same frequency. Any prime $P>\max(s,L)$ and any modulus $M>\max\{L(P-1),2L\}$ therefore meet both requirements. Our choice meets these requirements at every depth. The quantum circuit uses $\log M$-qubit binary Fourier transforms and can compute their size from $n,p$ without finding a prime. The phase register has $K=(L+1)\log M=\mathcal{O}(L[n+\log(L+1)])$ qubits. The classical evaluator finds $P$ once by testing candidates in the stated range.

\section{Implementation of the encoders}\label{sec:encoder}

Section~\ref{ov:sec:phasepreparation} explained how weighted column preparation and Fourier-based erasure implement the encodings. We now specify the circuit on its binary registers and prove its error bounds, including repeated visits and unused basis labels. The recovery estimate of Appendix~\ref{sec:feedback} reduces our remaining task to implementing the two maps $\Ein_L$ and $\Rout_L$. We will construct each with a constant number of Boolean queries, even though the phase register can have exponentially many basis states. The key is to prepare the amplitudes at a specified phase value, where the classical evaluator computes a vector with only $\mathcal{O}(d(L+1))$ entries, and then let the quantum circuit change to the Fourier basis for index erasure.

We first prepare a column while retaining its input index. The Fourier frequency will tell us which input indices can contribute to that output, allowing us to erase the saved index with a controlled overlap. After also erasing the visit count, we obtain half the desired encoder as a selected block. We then amplify this block and bound the error in the complete output, including the work registers. Both column preparation and index erasure use a two-query state-preparation subroutine. Appendix~\ref{sec:interval} constructs this subroutine and shows that its Boolean evaluator takes time nearly linear in the vector length at fixed precision.

\subsection{Column preparation and coherent erasure}

We retain the distinction from Section~\ref{ov:sec:phasepreparation} between the saved original input and a local eliminated coordinate. Here $j\in\{0,\ldots,d-1\}$ is the global binary label saved from the original input. The retained coordinates have labels $0,\ldots,k-1$. An eliminated coordinate has a local index $i\in\{1,\ldots,s\}$ and global label $\mathrm{elim}(i)=k+i-1$. Write $e^{(k)}_a$, $0\le a<k$, and $e^{(s)}_i$, $1\le i\le s$, for the coordinate basis vectors in the retained and eliminated spaces, respectively.

For a local eliminated coordinate $i$, take the adjoints in Eqs.~\eqref{eq:fields} and~\eqref{eq:reversefields} and apply the degree-$m$ term to $e^{(s)}_i$. The resulting vectors in the $k$ retained coordinates are
\begin{align}
 u^{\rm in}_{m,i}(z)&=C^\dagger(Z^\dagger D^\dagger)^{m-1}Z^\dagger e^{(s)}_i,\label{eq:incol}\\
 u^{\rm out}_{m,i}(z)&=BZ(DZ)^{m-1}e^{(s)}_i,\qquad 1\le m\le L.\label{eq:outcol}
\end{align}
Either vector has Euclidean norm at most $r^{m-1}$. For a retained input label $j<k$, the only term is the degree-zero vector $e^{(k)}_j$. We shall arrange the Fourier erasure to contribute $1/\sqrt m$ on a term with $m>0$ visits. We compensate for this overlap during preparation by weighting that term by $\sqrt m$. The degree-zero term requires no compensation, so the common expression for the weight is $\sqrt{\max\{1,m\}}$.

To use a single global label in the circuit, define $u_{m,j}$ as follows. For $j=\mathrm{elim}(i)$ and $1\le m\le L$, it is $u^{\rm in}_{m,i}$ for the input encoder and $u^{\rm out}_{m,i}$ for the output encoder. For $j<k$, set $u_{0,j}=e^{(k)}_j$. Set all remaining terms to zero. We preserve the global input label $j$ and prepare a uniform phase register. For a requested pair $(j,z)$ and the earlier phase values, the classical evaluator computes the amplitudes needed for that branch. The quantum circuit queries the resulting binary preparation data, with these labels retained as controls. The visit count $m$ is also the degree in the phase factors, since each visit contributes one such factor. We prepare a register storing this count and a $k$-dimensional output register whose component with the success flag is
\begin{equation}
 b_j(z):=\frac12\sum_{m=0}^L\sqrt{\max\{1,m\}}\,\ket m\otimes u_{m,j}(z).
 \label{eq:pointprep}
\end{equation}
For the synthesis choice $r=1/2$, the successful component for an eliminated input has squared norm bounded by
\begin{equation}
 \norm{b_j(z)}^2\le\frac14\sum_{m=1}^L m r^{2(m-1)}
 \le\frac1{4(1-r^2)^2}=\frac49.\label{eq:normalisation}
\end{equation}
For a retained input its squared norm is $1/4$. The factor $1/2$ thus leaves room to complete each pointwise vector to a normalised state. Put the single coefficient
$\sqrt{1-\norm{b_j(z)}^2}$ on an orthogonal failure flag with fixed degree and output labels.
This specifies a unit vector, including its overall phase. Corollary~\ref{cor:state} prepares this state from zero with arbitrarily small vector error, leaving the failure flag outside the selected block. On an input $\sum_{j=0}^{d-1}x_j\ket j$, before erasure the successful component of the state is
\begin{equation}
 \frac{1}{\sqrt{|G|}}\sum_{j=0}^{d-1}\sum_{z\in G}x_j\ket j\ket z\otimes b_j(z).
 \label{eq:beforeerase}
\end{equation}
The index $j$ is still present and the failure flag is kept separately. For an eliminated label $j\ge k$ there are at most $kL$ success entries, computed by successive matrix--vector multiplications in $\mathcal{O}(L(s^2+ks))$ arithmetic operations for the specified $(j,z)$. The circuit implements these preparations in superposition, while each classical evaluation uses only its specified $z$.

The original input index still occupies its own register. We cannot simply discard it, for the same reason that keeping a column label prevents us from applying $U$ to a superposition. Before attempting to erase it, change the phase register to the Fourier basis. An amplitude with visits to specified indices is a product of their phase factors, so its frequency now tells us which values of the original index could have produced it.

The two bases serve different computational purposes. At a fixed phase value $z$, the matrix--vector products in Eqs.~\eqref{eq:incol} and~\eqref{eq:outcol} sum the contributions of all visits without enumerating their paths. The quantum Fourier transform then makes the possible saved indices identifiable from the frequency. The classical decoder will recover only this support information for a requested frequency, rather than computing its Fourier coefficient or the entire Fourier spectrum. Thus the preparation oracle works where amplitudes are easy to calculate, while erasure works where their possible input labels are easy to recognise.

We apply the inverse Fourier transform, with forward convention $\ket w\mapsto |G|^{-1/2}\sum_z\chi_w(z)\ket z$. Write
\begin{equation}
 \widehat u_{m,j}(w)_a=|G|^{-1}\sum_z\overline{\chi_w(z)}\,(u_{m,j}(z))_a.
\end{equation}
Here $a\in\{0,\ldots,k-1\}$ labels a retained output coordinate of the prepared vector, and $j$ remains the global input label. Thus the successful component of Eq.~\eqref{eq:beforeerase} becomes
\begin{equation}
 \frac12\sum_{j=0}^{d-1}\sum_{w\in G}\sum_{a=0}^{k-1}\sum_{m=0}^L
 x_j\sqrt{\max\{1,m\}}\,\widehat u_{m,j}(w)_a
 \ket j\ket w\ket m\ket a.
 \label{eq:encoderfouriercomponent}
\end{equation}
The saved index $j$ has not yet been changed. Our next step will combine its contributions at a fixed frequency $w$, degree $m$ and retained output $a$.

At degree $m>0$, each nonzero Fourier coefficient in \eqref{eq:incol} comes from a multiset of $m$ visits, one of which is the local eliminated input index $i$, because the rightmost $Z^\dagger$ supplies its conjugated character. Its saved global label is $j=\mathrm{elim}(i)$. The sign of the frequency is negative. The corresponding sign in \eqref{eq:outcol} is positive (the rightmost phase acting on $e^{(s)}_i$ is $Z$). Thus the decoder of Appendix~\ref{sec:feedback} applied to $-w$ or $+w$, respectively, returns the multiset and in particular its distinct labels. At degree zero the only nonzero coefficient has $w=0$ and retained input $j=a$.

For $m>0$ we want every contributing saved index to have the same overlap $1/\sqrt m$. To achieve this we allow extra basis labels that have zero amplitude in the original input. These dummy labels fill the unused places when a visit is repeated. For a valid triple $(w,m,a)$ with decoded multiset of size $m>0$, let $\mathcal I\subseteq\{1,\ldots,s\}$ be its set of distinct local indices. Form the ordered list of the $|\mathcal I|$ global labels $\mathrm{elim}(i)$ for $i\in\mathcal I$ and the first $m-|\mathcal I|$ dummy labels. We use the resulting uniform superposition as an erasure state: taking its inner product with the saved-index component combines the contributions to this output $(w,m,a)$. Explicitly,
\begin{equation}
 \ket{\phi_{w,m,a}}:=m^{-1/2}
 \mathopen{\hbox{\nulldelimiterspace0pt\pdfactual{FEFF0028}{$\displaystyle\left(\vphantom{\sum_{t'=0}^{m-|\mathcal I|-1}}\right.$}}}\sum_{i\in\mathcal I}\ket{\mathrm{elim}(i)}
            +\sum_{t'=0}^{m-|\mathcal I|-1}\ket{\mathrm{dummy}(t')}\mathclose{\hbox{\nulldelimiterspace0pt\pdfactual{FEFF0029}{$\displaystyle\left.\vphantom{\sum_{t'=0}^{m-|\mathcal I|-1}}\right)$}}}.
\end{equation}
As above, $\mathrm{elim}(i)=k+i-1$, and the dummy labels are $\mathrm{dummy}(t')=d+t'$. Thus every ket in this erasure state uses the same global binary labels as the saved input register. We use the retained basis vector $\ket a$ at degree zero. A repeated visit supplies only one valid label. At degree two, two different visited labels each have amplitude $1/\sqrt2$, whereas a visit repeated twice gives one valid label and one dummy, each with that same amplitude.

If $W_{w,m,a}$ prepares this erasure state from zero, applying $W_{w,m,a}^\dagger$ to the saved index and selecting its all-zero output takes the inner product with the erasure state. For $m>0$ the inner product is $1/\sqrt m$ on every contributing input index. At $m=0$ it is one on the only contributing input, $j=a$. The extra basis labels affect the normalisation but have zero amplitude in the original input. This is why repeated visits are handled with the same factor as distinct visits.

We must also erase the visit-count register to allow all the correctly prepared amplitudes to contribute to the selected output. Write $\deg(w)$ for the signed zeroth frequency coordinate, represented in $\{0,\ldots,M-1\}$. For the input encoder we take $\deg(w)=(-w_0)\bmod M$ and for the output encoder $\deg(w)=w_0\bmod M$. When this is at most $L$, subtract it reversibly from the stored degree. Otherwise mark a fresh rejection flag, which must be zero in the selected output block. Together the zero test on the degree and the rejection flag select exactly the intended degree, including for frequency labels whose exact Fourier coefficients vanish. We uncompute the test workspace using the preserved frequency. In the exact encoder a nonzero coefficient satisfies both
\begin{align}
 m&=\deg(w),\\
 \sqrt{\max\{1,m\}}\,\langle\phi_{w,m,a}\mid j\rangle&=1 .
\end{align}
The first equality makes the visit-count register zero. The second cancels the preparation weight against the erasure-state overlap. Consequently, on an input vector $\sum_j x_j\ket j$, the selected amplitude at $(w,a)$ after both erasures is
\begin{equation}
 \frac12\sum_{m,j}x_j\widehat u_{m,j}(w)_a.
 \label{eq:encodererasedamplitude}
\end{equation}
For example, a two-visit input-encoder output component with distinct local visited indices $i,i'$ has amplitude
\begin{equation}
 \frac12\left(x_{k+i'-1}\overline{C_{ia}D_{i'i}}
             +x_{k+i-1}\overline{C_{i'a}D_{ii'}}\right).
 \label{eq:encodertwovisitamplitude}
\end{equation}
The term carrying $x_{k+i'-1}$ begins at the local eliminated coordinate $i'$, whose saved label is $k+i'-1$, while the term carrying $x_{k+i-1}$ begins at local coordinate $i$, whose saved label is $k+i-1$. Their saved indices have now both been erased, so the two terms occupy the same output state and add as complex amplitudes. Applying the forward Fourier transform returns the phase register to $z$. Summing the degrees recovers the definitions in Eqs.~\eqref{eq:fieldmaps} and~\eqref{eq:outfieldmap}. Thus the block from the valid input with work zero to the chosen output with flags and workspace zero is the rectangular map $T/2$, $T=\Ein_L$ or $\Rout_L$. Equivalently the output identity follows from the input one for $V^\dagger$ by relabelling $z\mapsto-z$.

\paragraph{Binary registers and finite erasure-state preparations.}
We have identified the ideal selected block. We now specify the binary register space and finite erasure-state preparations that realise it. These details also define the circuit away from the ideal Fourier support, which is necessary when bounding errors in its physical implementation.

For this erasure we allow $L$ extra basis labels in the register containing the original index. Its first $d=k+s$ labels denote retained and eliminated coordinates as before. The next $L$ labels will only fill out the superposition onto which we project. We use $\lceil\log(d+L)\rceil=\mathcal{O}(n+\log(L+1))$ qubits, adding leading zero qubits to the input-index register even at $d=2^n$. The given register has room even when $L>d$.

For $0\le a<k$ and $0\le m\le L$, we use the retained basis vector $\ket a$ as the erasure target if multiset decoding fails or the decoded number of visits differs from the stored count $m$. If the supplied indices satisfy $a\ge k$ or $m>L$, both erasure lookups return a string of zeros. For column preparation, an allocated dummy input $d\le j<d+L$ selects the failure state. For a binary input index $j\ge d+L$, both column lookups return a string of zeros. The degree-consistency and rejection tests above remain part of the final selected-output conditions.

To obtain this inner product with two queries, we use the interval preparation of Lemma~\ref{lem:interval}. If the ordered list has length $t_*=m$ (or $t_*=1$ at degree zero or for a default), give its successive labels the integer intervals between $\lfloor \ell Q/t_*\rfloor$ and $\lfloor(\ell+1)Q/t_*\rfloor$ for $0\le \ell<t_*$, $Q$ a power of two. The two interval lookups can be computed from the decoded list, without allocating a quantum register that stores all $m$ indices. Rounding the two endpoints changes an interval's probability by at most $2/Q$. Let $p_\ell=1/t_*$ and $\widehat p_\ell$ be the ideal and rounded probabilities for list position $\ell$. The endpoint errors give
\begin{equation}
 \sum_{\ell=0}^{t_*-1}|\widehat p_\ell-p_\ell|\le\frac{2t_*}{Q}.
 \label{eq:rowprobabilityrounding}
\end{equation}
Since $(\sqrt p-\sqrt q)^2\le|p-q|$ for nonnegative $p,q$, the Euclidean error between the corresponding erasure states is at most $\sqrt{2t_*/Q}$. For a chosen tolerance $0<\delta\le1$ in preparing the erasure state, we therefore take
\begin{align}
 Q&\ge\frac{8\max\{1,L\}}{\delta^2},\label{eq:rowgridchoice}\\
 \sqrt{\frac{2t_*}{Q}}&\le\frac\delta2.\label{eq:rowstategriderror}
\end{align}
This assigns at most half the error allowance to rounding the intervals. Preparing the resulting interval state to a further error of at most $\delta/2$ gives total erasure-state error at most $\delta$. The reversible adjoint uses the same number of oracle calls. The saved input-index register has $\lceil\log(d+L)\rceil$ qubits and can therefore hold the extra basis labels even when they exceed the original $n$-bit index range. The classical evaluator decodes the list in a fixed order for both lookups. For the second lookup it finds the position of the supplied label in that list.

The register allocation above is convenient rather than minimal. A nonempty list needs at most $L-1$ extra labels, so $\lceil\log(d+L-1)\rceil$ qubits would suffice if only those labels were allocated. This refinement does not change the stated asymptotic qubit count.

\subsection{Amplification and encoder error}

The preceding circuit produces $T/2$ on its selected output, where $T$ is either $\Ein_L$ or $\Rout_L$. By Lemma~\ref{lem:tail}, $T$ is already close to an isometry. We can therefore bring its amplitude from approximately $1/2$ to approximately one with a single amplification round. To use the resulting encoder inside the recursion, we need to control both its selected output and the amplitude left in the other work-register states. We first bound the selected block of the finite circuit, then use the amplification identity to control the whole output.

Let $K_0$ be the actual selected block, including all Fourier and state-preparation errors. We seek $\norm{2K_0-T}\le\eta$. We allocate error at most $\eta/8$ to each of the column preparation, erasure-state preparation, inverse Fourier transform and forward Fourier transform. The preparation tolerances refer to their complete output states from clean inputs, including workspace. The Fourier tolerances are in operator norm. Arithmetic on the preparation data, encoded phases and gate compilation are included in these allowances.

For the column preparation, the input index and phase label remain as controls. Outputs for distinct controls lie in orthogonal subspaces, so the error of the controlled preparation is at most the largest individual state error. Selecting the success flag and zero workspace cannot increase that norm. The erasure-state preparation requires a different use of the same state guarantee. For $w\in G$, $0\le m\le L$ and $0\le a<k$, we require the following bound, with $\ket{\phi_{w,m,a}}=\ket a$ in the default case.
\begin{equation}
 \mathopen{\pdfnorm{\big\|}}W_{w,m,a}\ket{0}_{\rm index}\ket{0}_{\rm row}
       -\ket{\phi_{w,m,a}}\ket{0}_{\rm row}\mathclose{\pdfnorm{\big\|}}\le\delta.
 \label{eq:rowstateaccuracy}
\end{equation}
Taking adjoints gives
\begin{equation}
 \mathopen{\pdfnorm{\big\|}}\bra{0}_{\rm index}\bra{0}_{\rm row}W_{w,m,a}^\dagger
       -\bra{\phi_{w,m,a}}\otimes\bra{0}_{\rm row}\mathclose{\pdfnorm{\big\|}}\le\delta.
 \label{eq:rowfunctionalaccuracy}
\end{equation}
Here the subscript ${\rm row}$ denotes the workspace of the erasure-state preparation. Equation~\eqref{eq:rowfunctionalaccuracy} bounds a linear functional on every input to these registers. It therefore controls the inner product with the erasure state even though the saved index is generally entangled with the other registers. We need no estimate for the remaining columns of $W_{w,m,a}$. Since $(w,m,a)$ are preserved controls, we take the maximum error over these ranges. For $m>L$ or $a\ge k$ the degree or retained-index test rejects the branch, so we leave the erasure operation unchanged there in the comparison below.

We now identify exactly how these local estimates enter the selected block of the whole encoder. Give the column and erasure-state preparations disjoint workspace, and retain the column's success flag until the end. Let $U_{\rm col}$ denote the column circuit, including preparation of the uniform phase register. Let $\mathcal F_-$ and $\mathcal F_+$ be the implemented inverse and forward Fourier transforms. The circuit $U_{\rm row}$ applies $W_{w,m,a}^\dagger$ to the saved index and its own workspace, preserving $(w,m,a)$. Finally, $U_{\rm deg}$ is the exact degree subtraction and consistency test described above. It changes only the visit-count register, its rejection flag and its test workspace. Thus the complete unamplified circuit is
\begin{equation}
 \mathcal K=\mathcal F_+ U_{\rm deg}U_{\rm row}\mathcal F_-U_{\rm col}.
 \label{eq:encoderstepcircuit}
\end{equation}
We write $\mathcal K$ and the projection identity below on the encoder registers. These include the column, erasure and degree-test workspaces, with the rotation work qubits included in their respective preparations. The local reflections act as the identity on additional ancillas such as the shared phase reference of Appendix~\ref{subsec:binary-gates}. We omit such ancillas only in a circuit in which each operation and its inverse restore their prescribed state for every encoder input. We bound errors in realising this circuit separately.

The final selection tests can be grouped according to the last operation that changes their registers. Let $P_{\rm col}$ select the column's success flag, zero column workspace and a valid retained output index $a<k$. Let $P_{\rm row}$ select zero saved index and zero workspace used for erasure. Let $P_{\rm deg}$ select zero degree, zero rejection flag and zero test workspace. These three projections act on disjoint sets of registers and hence commute. Let $\mathcal J_{\rm in}$ embed a valid original index with all other registers zero, and let $\mathcal J_{\rm out}$ embed a phase label and valid retained output index with all flags and workspace in their selected values. Their domains are $\mathbb C^d$ and $\mathbb C^{|G|}\otimes\mathbb C^k$, respectively. In particular,
\begin{equation}
 \mathcal J_{\rm out}\mathcal J_{\rm out}^\dagger
       =P_{\rm col}P_{\rm row}P_{\rm deg}.
 \label{eq:encoderoutputprojection}
\end{equation}

After $U_{\rm col}$, no operation changes the column flag or column workspace, and the retained output index is only read as a control. We may therefore move $P_{\rm col}$ backwards to immediately after $U_{\rm col}$. Similarly, $U_{\rm deg}$ and $\mathcal F_+$ leave the saved index and workspace used for erasure untouched, so $P_{\rm row}$ can be moved to immediately after $U_{\rm row}$. The final Fourier transform leaves all registers tested by $P_{\rm deg}$ untouched. Starting from $\mathcal J_{\rm out}^\dagger=\mathcal J_{\rm out}^\dagger P_{\rm col}P_{\rm row}P_{\rm deg}$ and moving only these commuting projections gives
\begin{equation}
 K_0=\mathcal J_{\rm out}^\dagger\mathcal F_+
       (P_{\rm deg}U_{\rm deg})(P_{\rm row}U_{\rm row})
       \mathcal F_-P_{\rm col}U_{\rm col}\mathcal J_{\rm in}.
 \label{eq:encoderblockfactorisation}
\end{equation}
Here the projections identify the selected matrix block for the analysis, while the physical circuit itself remains coherent throughout.

To justify this factorisation, it is important to track which registers each projection tests. The inverse preparation of the erasure state can send a dummy basis label to the selected zero state: when a visit is repeated, the erasure state has a nonzero component on such a label. Such dummy-label components can therefore contribute to the selected output. We account for these contributions by moving each final projection only across operations that leave its tested registers unchanged. The actual input starts with a valid original index, and both the column preparation and inverse Fourier transform preserve that index. The separate work registers for erasure and the consistency test start in zero. Equation~\eqref{eq:rowfunctionalaccuracy} covers every input to the saved index and erasure workspace for the controls in range, including components created by earlier errors.

Every factor in Eq.~\eqref{eq:encoderblockfactorisation} is a contraction. Replace the column block by its ideal successful preparation, the erasure block by the functional specified by $\ket{\phi_{w,m,a}}$, and the two transforms by their exact versions. The degree operation is exact. The resulting product is precisely $T/2$, as established by the two-erasure calculation above. Replacing one factor at a time therefore gives
\begin{equation}
 \norm{K_0-T/2}\le
 \frac{\eta}{8}+\frac{\eta}{8}+\frac{\eta}{8}+\frac{\eta}{8}
 =\frac{\eta}{2}.
 \label{eq:encoderlocalaccuracy}
\end{equation}
There is no factor for the number of indices, phase values or inherited histories: each preparation estimate is already uniform in its preserved controls. We use the resulting bound $\norm{2K_0-T}\le\eta$ when budgeting error across the reductions.

It remains to amplify this selected block and bound the rest of the output. Let $S_{\rm in}$ and $S_{\rm out}$ be the identity minus twice the projection onto the clean input space and selected output space, respectively. One round of oblivious amplitude amplification is
\begin{equation}
 -\mathcal K S_{\rm in}\mathcal K^\dagger S_{\rm out}\mathcal K,
 \label{eq:encoderamplificationcircuit}
\end{equation}
with the sign convention derived in Appendix~\ref{sec:interval}. Expanding the reflections gives the selected block $3K_0-4K_0K_0^\dagger K_0$. Equivalently, on the singular-vector plane associated with a singular value $x$ of $2K_0$, the selected amplitude becomes
\begin{equation}
 g(x):=\frac{3x-x^3}{2}.
 \label{eq:ampfn}
\end{equation}
For a right singular vector $v$ of $2K_0$, this plane is spanned by the selected and unselected components of $\mathcal K\mathcal J_{\rm in}v$. If one component vanishes, only one direction is needed. Because $K_0$ is a selected matrix block of a unitary, $0\le x\le2$. The probability outside the selected output on this plane is
\begin{equation}
 1-g(x)^2=\frac{(1-x^2)^2(4-x^2)}4.
 \label{eq:amplify}
\end{equation}
The factor $(1-x^2)^2$ is what we need: the leakage amplitude is controlled linearly by the departure of $x^2$ from one, rather than by its square root.

Write $S=2K_0$ and $\Delta_S:=\norm{I-S^\dagger S}$. We have $\norm S\le2$ because it is twice a selected block of a unitary, $\norm T\le1$ by Lemma~\ref{lem:tail}, and
\begin{equation}
 \Delta_S\le r^{2L}+(\norm S+\norm T)\norm{S-T}
       \le r^{2L}+3\eta.
 \label{eq:encoderisometrydefect}
\end{equation}
The amplified selected block is $S+S(I-S^\dagger S)/2$. Its distance from $T$ is at most $\eta+\Delta_S$, since $\norm S/2\le1$. On the orthogonal output space, Eq.~\eqref{eq:amplify} gives leakage amplitude at most $\Delta_S$, using $\sqrt{4-x^2}/2\le1$ on every singular-vector plane. Adding these two contributions bounds the error of the actual amplified encoder, including all workspace, by
\begin{equation}
 \eta+2\Delta_S\le 2(r^{2L}+4\eta).
 \label{eq:encoderfullaccuracy}
\end{equation}
The comparison target is $T$ embedded in the selected output space. The output decoder uses the inverse of the actual amplified output-encoder circuit. Both amplification rounds are local to their respective encoders, so neither repeats the recursive application of the smaller unitary.

\subsection{Two-query state preparation from integer intervals}\label{sec:interval}

Both the column preparation and the erasure of the saved index require us to prepare a state from a list of amplitudes. Here we prove the two-query construction of Section~\ref{ov:sec:statepreparation} and bound the error on the complete output, including the work qubits. Earlier Boolean-oracle state-preparation results include those of Irani et al.~\cite{irani} and Rosenthal~\cite{rosenthal}. For our application we also need to construct the oracle efficiently for the particular vector specified by the query. We do this by computing cumulative probabilities and the data for two rotations per occupied interval.

Imagine choosing an integer uniformly from $0,\ldots,Q-1$ and partitioning that range into intervals. If $d_x$ integers have label $x$, the probability of observing $x$ is $d_x/Q$. The coherent calculation gives the desired amplitude $\sqrt{d_x/Q}$, but it also retains a superposition of positions within interval $x$. We show how to erase that extra information without querying the oracle again for each position.

We first specify the lookup interface. Let $Q=2^q$ and let the nonnegative integer interval lengths $d_0,\ldots,d_{D_0-1}$ sum to $Q$. They may depend on a control label $c$ that the circuit preserves. Recall the interval starting points from Eq.~\eqref{ov:eq:intervalstarts},
\begin{equation}
 \ell_x=\sum_{y<x}d_y,
 \qquad \text{interval for }x=[\ell_x,\ell_x+d_x).
 \label{eq:formalintervalstarts}
\end{equation}
Every integer $0\le t<Q$ belongs to exactly one nonempty interval, whose label we denote by $x(t)$. Assign a phase $e^{i\phi_x}$ to each occupied interval. As in the main text, the string $R_x$ contains $\ell_x,d_x$ and the data needed to apply this phase and to erase the offset $t-\ell_x$.

The two implementations we use differ in how they specify the rotations. For Theorem~\ref{thm:refined} we supply sine and cosine coefficients directly, as in Section~\ref{ov:sec:statepreparation}. Appendix~\ref{subsec:binary-gates} shows how this keeps the gate count linear in the precision. For the state-preparation lemma below we give the angles in binary, which is also the implementation used in Appendix~\ref{app:subcubic-random}. We give the error analysis of this version here. The interval construction and the two queries work the same way in both versions.

In the binary-angle version, $R_x$ contains $\ell_x,d_x$, an integer $k_x$ representing the phase angle $2\pi k_x/B_{\rm ph}$ modulo $2\pi$ for a power of two $B_{\rm ph}$, and two quantities used to erase the offset. These are $h_x=\lceil\log d_x\rceil$ and the encoded angle of a rotation on a flag qubit. For an empty interval we set both quantities to zero. Its phase integer $k_x$ may be any fixed integer below $B_{\rm ph}$ since no valid $t$ lies in that interval. We use $\lceil\log(q+1)\rceil$ bits for $h_x\in\{0,\ldots,q\}$ and $q+1$ bits each for the endpoint and length, allowing $d_x=Q$. Padding the two answers to the same length, we use the lookups
\begin{align}
 (c,t)&\longmapsto(x(t),R_{x(t)}),\\
 (c,x)&\longmapsto R_x .
\end{align}
Each lookup adds its answer to a target register by bitwise XOR as in Eq.~\eqref{eq:word}. The second lookup returns only the bit string $R_x$, so using it to uncompute leaves $x$ intact. 

\begin{lemma}[Two-query interval preparation]\label{lem:interval}
Let $Q=2^q$, $D_0\ge1$, and let nonnegative integers
$d_0,\ldots,d_{D_0-1}$ sum to $Q$. Assign to every nonempty
interval a phase $e^{i\phi_x}$. The integers and phases may depend
on a preserved control $c$. One circuit and one Boolean function serve all $c$: the two queries read $c$ in place and the other gates leave it untouched. Assume the two reversible lookups specified above. For a requested error $0<\eta\le1/2$, put $e=\lceil\log(1/\eta)\rceil$ and $B_{\rm ph}=2^{e+4}$. The phase integer must satisfy
\begin{equation}
 |e^{2\pi i k_x/B_{\rm ph}}-e^{i\phi_x}|\le2\pi/B_{\rm ph}.
 \label{eq:intervalphaseprecision}
\end{equation}
For an occupied interval of length $d$, the flag-angle encoding uses $b_{\rm flag}=e+6$ bits and is the nearest encoded angle to an estimate within $2^{-b_{\rm flag}}/8$ radians of
\begin{equation}
 \theta_d:=2\arcsin\sqrt{\frac{2^{\lceil\log d\rceil}}{4d}}.
 \label{eq:intervalflagangle}
\end{equation}
Then two queries to a single Boolean oracle implement the following isometry to operator-norm error at most $\eta$, including the work qubits
\begin{equation}
 \ket c\ket{0}\longmapsto
 \ket c\sum_x e^{i\phi_x}\sqrt{d_x/Q}\,\ket x\ket{0}_{\rm work}.
\end{equation}
The number of additional qubits is $\mathcal{O}(1+q+\log(D_0+1)+\log(1/\eta))$, and the
gates outside the oracle are polynomial in this quantity.
The amplitudes $\sqrt{d_x/Q}$ may have infinite binary expansions.
\end{lemma}
\begin{proof}
We separate the construction into two tasks. The first lookup converts a uniform integer into the desired label amplitudes while retaining an offset within its interval. We then erase that offset with a circuit whose amplification angle is independent of the interval length. This permits the second lookup to erase the stored preparation bits and finish the preparation.

Fix $c$ for the moment. The registers for the label and its preparation data start at zero. Prepare $t$
with $q$ Hadamards, apply the first lookup, then subtract $\ell_x$ in
the $q$-bit $t$ register modulo $Q$. On the populated interval
$t-\ell_x$ runs exactly from zero to $d_x-1$ (for $q=0$ the register
is trivial). Up to register order, the state is now
\begin{equation}
 \sum_{x:d_x>0}\sqrt{d_x/Q}\ket{x,R_x}\ket{u_{d_x}} .
\end{equation}
Here $\ket{u_d}$ is the uniform interval state from Eq.~\eqref{ov:eq:intervalstate}, with $d$ offsets,
\begin{equation}
 \ket{u_d}=d^{-1/2}\sum_{v=0}^{d-1}\ket v .
\end{equation}

\paragraph{Erasing the interval offset.}
It remains to erase the normalised offset state $\ket{u_{d_x}}$ on each branch. We construct a unitary $U_d$, using no oracle query, that prepares $\ket{u_d}$ from zero given the integer $d\ge1$ in its control register. Then $U_{d_x}^\dagger$ erases the offset. To obtain exactly the same amplification angle for every nonempty interval, we first arrange a success amplitude of $1/2$. For $h=\lceil\log d\rceil$, apply Hadamards to the low $h$ qubits, compare the resulting integer $v$ with $d$, and on $v<d$ rotate a flag to have amplitude for outcome one $\sqrt{2^h/(4d)}$. Uncompute the comparison. The initial uniform superposition supplies a factor $2^{-h/2}$ to each valid position. Multiplying by the flag amplitude gives $1/(2\sqrt d)$ on each of the $d$ valid positions, as desired.

Let $A_d$ be this preparation, $\ket\psi=A_d\ket0$, and $\Pi$ the projection onto flag one. Writing $\ket{g_d}=\ket{u_d}\ket1$, we have $\Pi\ket\psi=\ket{g_d}/2$. The reflections $S_0=I-2\ket0\bra0$ and $S_\Pi=I-2\Pi$ give one exact amplification round~\cite{aa},
\begin{equation}
 -A_d S_0 A_d^\dagger S_\Pi\ket\psi
 =-(I-2\ket\psi\bra\psi)(\ket\psi-\ket{g_d})=\ket{g_d}.
\end{equation}
Flipping the flag completes $U_d\ket0=\ket{u_d}\ket0$, including its phase. This covers $d=1$, and we may use $U_0=I$ on the unused branch. After applying the inverse to the offset register, apply the phase $e^{i\phi_x}$ and erase the stored preparation bits with the second lookup. Both lookups return identical bits for the same interval, including the same rounded rotation data.

\paragraph{Finite precision and coherent controls.}
For the finite gate model, store the flag angle $\theta_d$ of Eq.~\eqref{eq:intervalflagangle} as the nearest angle in the binary encoding to an estimate within $2^{-b_{\rm flag}}/8$ radians, using $b_{\rm flag}=e+6$ bits. A $b_{\rm flag}$-bit integer $\kappa\in\{0,\ldots,2^{b_{\rm flag}}-1\}$ represents the angle $2\pi\kappa/2^{b_{\rm flag}}$ radians. Appendix~\ref{sec:precision} gives a computation of that estimate. The stored angle $\widehat\theta_d$ lies within $(\pi+1/8)2^{-b_{\rm flag}}$ radians of $\theta_d$. The exact angle lies in $[\pi/3,\pi/2)$, so rounding cannot pass through the boundary where the angle encoding wraps from $2\pi$ to zero.

We implement the recorded flag and phase angles by elementary rotations controlled by their binary bits. The comparison,
subtraction, variable Hadamards and reflections about all-zero register states require at most
a number of temporary work qubits linear in their register lengths: for example, compute the AND of the complemented bits into workspace with Toffoli gates, change its phase with $\sigma_z$, and reverse the computation. For a phase $e^{i\phi_x}$
one may apply $R_z(-2\phi_x)$ to a zero auxiliary qubit, preserving
the relative phase of different labels. We use the convention
$R_\mu(\theta)=\exp(-i\theta\sigma_\mu/2)$ for $\mu\in\{y,z\}$,
so $R_z(-2\phi_x)\ket0=e^{i\phi_x}\ket0$.
Compile the rotations with the phase convention of Appendix~\ref{sec:assembly}.

We first bound the error caused by storing finite-precision angle encodings. The integer phase encoding contributes at most $2\pi/B_{\rm ph}$, uniformly over the disjoint labels. A flag rotation changes by at most half the angle error, since $\norm{R_y(\alpha)-R_y(\beta)}=2|\sin((\alpha-\beta)/4)|$.
The amplification circuit contains three appearances of the flag rotation, one in each occurrence of $A_d$ or $A_d^\dagger$. Including the integer phase encoding, their total rounding error is at most
\begin{equation}
 \frac{2\pi}{B_{\rm ph}}+\frac32(\pi+1/8)2^{-b_{\rm flag}}<\frac{\eta}{2}.
 \label{eq:intervalanglerounding}
\end{equation}
We reserve the remaining half of the tolerance for elementary-gate synthesis. If decomposing the controls gives $g_{\rm rot}$ fixed elementary rotations, synthesise each to operator error $\eta/(2\max\{1,g_{\rm rot}\})$. A factor-by-factor comparison of the complete circuit bounds the sum of these errors by $\eta/2$.

It remains to check that these approximations permit the second lookup to erase the stored preparation bits. In the controlled-rotation decomposition the control bits are
only read (the CNOT targets and approximated one-qubit rotations
are on the qubit being rotated). Thus the finite circuit preserves the
label and its preparation bits until those bits are erased exactly by the second
query. Telescoping gives the stated error on clean input in the remaining
registers, uniformly on every external control. For different preserved controls the outputs lie in orthogonal subspaces, so the operator error of the controlled preparation is the largest branch error.
\end{proof}

In particular, suppose $a_x=(r_x+is_x)/2^{b_{\rm coord}}$, where $r_x,s_x$ are integers and $b_{\rm coord}$ is the number of fractional bits. If $\sum_x|a_x|^2\le1$, take $Q=2^{2b_{\rm coord}}$,
$d_x=r_x^2+s_x^2$, and add one label of length $Q-\sum_xd_x$
with phase zero. For $d_x>0$ use the phase of $a_x$. This recovers
vectors with binary rational coordinates and norm at most one, including the nonnegative failure
amplitude $\sqrt{1-\sum_x|a_x|^2}$, with the same two lookups.

\begin{corollary}[A dense state with clean workspace]\label{cor:state}
A normalised vector of dimension $D_0$ supplied to sufficient precision
has, for every $0<\eta\le1$, a deterministic two-query preparation from zero with vector error at most $\eta$, including the work qubits, using
$\mathcal{O}(\log(D_0+1)+\log(1/\eta))$ qubits and polynomially many gates in
that qubit count. For a single dense vector, its oracle evaluator can be
constructed and run in $D_0\poly(\log(D_0+1)+\log(1/\eta))$ bit operations.
\end{corollary}
\begin{proof}
Let $e=\lceil\log(1/\eta)\rceil$ and $b_{\rm coord}=\lceil\log D_0\rceil+e+4$. Given each real and imaginary component of the normalised vector $v$ to absolute error at most $2^{-b_{\rm coord}-3}$, round the supplied values to the nearest multiple of $2^{-b_{\rm coord}}$ to obtain $y$.
Since $\sqrt2(1/2+1/8)<1$, we have $\norm{y-v}_2\le\sqrt{D_0}\,2^{-b_{\rm coord}}\le\eta/16$.
Thus $y\ne0$. Before assigning integer intervals, we normalise $y$ so that its probabilities sum exactly to one. This changes the target vector by at most $2\norm{y-v}_2$, because
\begin{equation}
 \begin{aligned}
 \mathopen{\pdfnorm{\left\|\vphantom{\frac{y}{\norm y_2}}\right.}}\frac{y}{\norm y_2}-v\mathclose{\pdfnorm{\left.\vphantom{\frac{y}{\norm y_2}}\right\|}}_2
 &\le \mathopen{\pdfnorm{\left\|\vphantom{\frac{y}{\norm y_2}}\right.}}\frac{y}{\norm y_2}-y\mathclose{\pdfnorm{\left.\vphantom{\frac{y}{\norm y_2}}\right\|}}_2+\norm{y-v}_2\\
 &=|1-\norm y_2|+\norm{y-v}_2
 \le2\norm{y-v}_2.
 \end{aligned}
 \label{eq:densevectornormalisation}
\end{equation}
The probabilities
$p_x=|y_x|^2/\norm y_2^2$ and their cumulative sums $c_x=\sum_{j<x}p_j$
are exact rationals, with $c_0=0$ and $c_{D_0}=1$.

We next replace these probabilities by integer interval lengths. Choose $q=\lceil\log D_0\rceil+2e+8$, so that $Q=2^q\ge256D_0\,4^{e}\ge2D_0(10/\eta)^2$,
and set $\ell_x=\lfloor Qc_x\rfloor$ for $0\le x\le D_0$.
In particular $\ell_{D_0}=Q$. Monotonicity makes
$d_x=\ell_{x+1}-\ell_x$ nonnegative with sum $Q$. Each probability error
is at most $2/Q$, so
\begin{equation}
 \sum_x(\sqrt{d_x/Q}-\sqrt{p_x})^2
 \le\sum_x|d_x/Q-p_x|\le 2D_0/Q\le(\eta/10)^2 .
\end{equation}
If $y_x=0$ then $d_x=0$, so its undefined phase is never used.
We now apply the circuit construction of Lemma~\ref{lem:interval} to these lengths and the phases of $y$, using $B_{\rm ph}=2^{e+4}$ and $b_{\rm flag}=e+6$. The errors already introduced by normalising $y$, rounding the interval endpoints and encoding the phases contribute, respectively, at most
\begin{equation}
 2\norm{y-v}_2+\sqrt{2D_0/Q}+\frac{2\pi}{B_{\rm ph}}
 \le\frac{2\eta}{10}+\frac{\eta}{10}+\frac{\eta}{2}
 =\frac{4\eta}{5}.
 \label{eq:densestateinputerrors}
\end{equation}
This leaves $\eta/5$ for the flag rotations and their elementary-gate implementation. The flag-angle term in Eq.~\eqref{eq:intervalanglerounding} is less than $\eta/10$. Synthesising each of the $g_{\rm rot}$ rotations to operator error $\eta/(10\max\{1,g_{\rm rot}\})$ contributes at most another $\eta/10$, so the total error is at most $\eta$. This direct accounting also covers $\eta=1$, $e=0$; we use the lemma's construction without needing its more restrictive range for the stated error bound.

We finally bound the classical work needed to supply the two lookups. Computing the cumulative probabilities requires only sums of squared integer numerators and integer divisions of polynomial bit length. A
nonzero numerator pair defines a phase computable to the required
accuracy, without access to the phase of a vanishing exact target
entry. Building the table and scanning it for either lookup
therefore cost $D_0$ times a polynomial in the stated bit length. In particular, a Boolean circuit need not have one case per possible integer $t$. Store one bit string of preparation data per label. For the first lookup, compare the original integer $t$ with both endpoints of each half-open interval and select the unique match; for the second lookup, compare the label $x$ with the label codes. Boolean gates with a bounded number of input bits can combine the masked output bits and take their parity with the given mask. Generating these comparisons and the constants from the single table, with a fixed default output when there is no match, has the same bound.
\end{proof}

\section{Recursive synthesis and error analysis}\label{sec:assembly}

We now combine the encoders with the smaller unitary to prove the error and query bounds of Theorem~\ref{thm:refined}. The key point is that all choices of the feedback phases share one call to the smaller circuit. As a result, both the query count and the error grow additively over the levels of the recursion. We first establish this property for one reduction and give a direct construction for the last level, where the dimension is bounded by a constant. We then derive the error bounds for both versions of the circuit from the same estimate on the block of the circuit with zero workspace.

The corresponding classical calculation follows just the sequence of phases specified by the oracle input. In Appendix~\ref{sec:precision} we bound the precision needed to perform this calculation consistently for every such sequence. Appendix~\ref{app:refined} then counts the elementary gates, qubits and classical bit operations for the implementation used in Table~\ref{tab:general}.

\subsection{The recursive circuit}

At depth $j$, let $h$ denote the values of the earlier phase registers and $U_{j,h}$ the exact unitary to be implemented at this stage. At the first stage $h$ is empty and $U_{0,h}=U$. For fixed $h$, let $\Pi_{j,h}$ be the chosen row permutation, so $V=\Pi_{j,h}U_{j,h}$. The next exact target, indexed by $(h,z)$, is $F(Z(z))$ for the blocks of this $V$. The actual circuit uses the amplified input encoder $E_{j,h}$, one smaller circuit $W_{j+1}$ controlled by $(h,z)$, and the inverse of the amplified output encoder $R_{j,h}$. Finally it undoes the permutation. Thus its operation, with the rightmost factor applied first, is
\begin{equation}
 W_{j,h}=\Pi_{j,h}^{-1}\,R_{j,h}^\dagger\,W_{j+1}\,E_{j,h}.
 \label{eq:recursivecircuit}
\end{equation}
The symbols $E_{j,h}$ and $R_{j,h}$ here denote physical unitary circuits on data and work registers. On inputs with all work qubits initialised to zero, their actions approximate the ideal maps $\Ein_L$ and $\Rout_L$ of Appendix~\ref{sec:feedback}; the smaller matrices $E_t(z)$ and $R_t(z)$ used to define those maps are not circuit operators. Here the controlled circuit $W_{j+1}$ acts as $W_{j+1,(h,z)}$ when the phase registers hold $(h,z)$, and at the last depth $W_{J,h}$ denotes the amplified terminal circuit constructed below. Every earlier phase register is preserved. The gate sequence at a given depth is the same on all these branches. Only the data supplied by the oracle depend on $h$.

To analyse Eq.~\eqref{eq:recursivecircuit}, we specify precisely which parts of a physical circuit represent its logical operation. Let $\mathcal J_D$ embed a valid index $i<d$ into the stage input with work zero. Let $\mathcal J_G$ embed a phase $z$ and a valid smaller index $a<k$ into the selected encoder output, with the specified flags and workspace zero. Their images contain only the valid logical indices, so the corresponding membership tests include the binary comparisons with $d$ and $k$. For instance, at dimension five, checking that all work qubits are zero would still admit the three unused labels of a three-qubit index register. In the complete circuit, the extra high bits needed to hold the labels in Appendix~\ref{sec:encoder} are work qubits.

Write $A_{j,h}$ for the block of $W_{j,h}$ obtained by starting and ending on valid indices with all its work zero. In terms of the input and output embedding just defined,
\begin{equation}
 A_{j,h}:=\mathcal J_D^\dagger W_{j,h}\mathcal J_D.
 \label{eq:stageblock}
\end{equation}
We need to relate this block to the corresponding blocks of the smaller circuit. The smaller circuit gets its own fresh temporary work qubits. The outer encoders leave them untouched, except that the reflections used in their amplification may also test that this workspace is zero. Such a reflection is block diagonal with respect to the computational basis of this workspace and therefore commutes with the projection of the workspace onto zero. In either case we may project the workspace onto zero immediately on either side of the smaller circuit when computing $A_{j,h}$. Denote this selected block of the smaller operation by $C_{\rm rec}$, tensored with the identity on the temporary work qubits used only by the outer circuit. Then
\begin{equation}
 \mathcal J_G^\dagger C_{\rm rec}\mathcal J_G=\bigoplus_{z\in G} A_{j+1,(h,z)} .
 \label{eq:recursiveblock}
\end{equation}
Indeed, $W_{j+1}$ preserves $z$, so matrix elements between distinct phase values vanish. At fixed $z$, the remaining conditions are exactly the zero-work and valid-index conditions defining $A_{j+1,(h,z)}$. This is why we can use a bound on the smaller circuit on clean valid inputs without having to specify its action on the other basis states. The norm of the direct sum is the largest branch norm, regardless of how many phase values occur in superposition.

The valid-index conditions also determine the reflections used in amplification. We implement those reflections without consulting the target matrix. For either embedding $\mathcal J$, let $c_{\mathcal J}(x)$ be one when the basis label $x$ satisfies the full test. Computing $c_{\mathcal J}(x)$ into a clean flag, applying $\sigma_z$ to the flag and uncomputing gives the phase $(-1)^{c_{\mathcal J}(x)}$. It is $-1$ precisely on the embedded logical subspace $\{\mathcal Jx:x\text{ is a logical vector}\}$, as required for the reflection $I-2\mathcal J\mathcal J^\dagger$. 

\subsection{Synthesis in constant dimension}

Once the dimension $d$ satisfies $1\le d<256$, we can finish the synthesis with a constant number of queries. The column preparation and index erasure used earlier still apply, but we no longer need the Fourier information that made erasure inexpensive in a large dimension. We may erase the saved input index against the uniform state on all $d$ valid indices: its overlap $1/\sqrt d$ is now bounded below by an absolute constant.

Fix the earlier phases $h$ and denote the terminal target by $U_{J,h}$. For input index $i$, prepare a flagged state with successful component $U_{J,h}\ket i/2$, retaining $i$ in its own register. Applying the inverse preparation of $d^{-1/2}\sum_{i<d}\ket i$ to the saved index, and selecting its zero output, gives the block $U_{J,h}/(2\sqrt d)$. We prepare the uniform erasure state with the query-free circuit $U_d$ from Lemma~\ref{lem:interval}, since $d$ is known independently of the target. We next amplify this block, choosing its amplitude so that an integer number of rounds suffices for every allowed terminal dimension.

Put $q=26$ and $\theta=\pi/(4q+2)$. We attenuate the selected branch by $2\sqrt d\sin\theta$ using a flag rotation. This is an allowed attenuation because
\begin{equation}
 0<2\sqrt d\sin\theta\le\frac{2\pi\sqrt d}{4q+2}\le1,
 \label{eq:terminalattenuation}
\end{equation}
where $q\ge\pi\sqrt d/2$ for $d<256$. After attenuation we swap the prepared output index into the original data register, padding with leading zeros as needed. The input and output then use the same embedding in Eq.~\eqref{eq:stageblock}, and the ideal selected block is
\begin{equation}
 K_{\rm term,*}:=(\sin\theta)U_{J,h}.
 \label{eq:terminaltarget}
\end{equation}
After $q$ amplification rounds its amplitude is $\sin((2q+1)\theta)=1$. The actual preparations and attenuation give a block $K_{\rm term}$ with $\norm{K_{\rm term}-K_{\rm term,*}}\le\nu$ for any requested tolerance $\nu>0$. As for the encoders, the column preparation is controlled on retained labels, and the erasure estimate is used through its adjoint functional. We therefore need only their clean-input preparation guarantees to obtain this block estimate. Increasing their accuracy does not increase the query count.

We must still justify that the block estimate controls the result of amplification. The amplification circuit uses the preparation and its inverse on more than the original clean input space, so we cannot simply assume that the entire preparation unitary is close to a chosen ideal extension. Instead, we show that its amplified selected block depends only on $K_{\rm term}$. This gives a perturbation bound directly in the quantity we have estimated.

\begin{lemma}[Stability of a fixed number of amplification rounds]\label{lem:terminalstability}
Let $\Psi:\mathcal H_{\rm in}\to\mathcal H_{\rm phys}$ and $\Upsilon:\mathcal H_{\rm out}\to\mathcal H_{\rm phys}$ be isometries, and put $K_{\rm term}=\Upsilon^\dagger\Psi$. For an integer $q\ge0$, write
\begin{equation}
 p_q(x):=\sin((2q+1)\arcsin x)=\sum_{m=0}^{q}a_mx^{2m+1},
 \qquad -1\le x\le1.
 \label{eq:terminalscalarpoly}
\end{equation}
The selected block after $q$ signed amplification rounds is
\begin{equation}
 \Upsilon^\dagger\bigl[-(I-2\Psi\Psi^\dagger)(I-2\Upsilon\Upsilon^\dagger)\bigr]^q\Psi
 =\sum_{m=0}^{q}a_mK_{\rm term}(K_{\rm term}^\dagger K_{\rm term})^m.
 \label{eq:terminalmatrixpoly}
\end{equation}
For two contractions $K_{\rm term},K_{\rm term,*}$ of the same dimensions, the two matrix polynomials on the right differ in operator norm by at most $L_q\norm{K_{\rm term}-K_{\rm term,*}}$, where
\begin{equation}
 L_q:=\sum_{m=0}^{q}(2m+1)|a_m|.
 \label{eq:terminalstabilityfactor}
\end{equation}
\end{lemma}
\begin{proof}
We first determine the selected block without choosing singular vectors. Let $\mathcal A:=-(I-2\Psi\Psi^\dagger)(I-2\Upsilon\Upsilon^\dagger)$ be one amplification round. Expanding the two reflections and using $\Psi^\dagger\Psi=I$, $\Upsilon^\dagger\Upsilon=I$, and $\Upsilon^\dagger\Psi=K_{\rm term}$ gives
\begin{align}
 \mathcal A\Psi&=\Psi(I-4K_{\rm term}^\dagger K_{\rm term})+2\Upsilon K_{\rm term},\label{eq:terminalroundpsi}\\
 \mathcal A\Upsilon&=\Upsilon-2\Psi K_{\rm term}^\dagger.\label{eq:terminalroundupsilon}
\end{align}
These identities show that another round cannot introduce any new dependence on the unspecified parts of the preparation circuit. Starting from $\Psi$, the iterate remains a sum of a term through $\Psi$ and a term through $\Upsilon K_{\rm term}$, with coefficients that are polynomials in $K_{\rm term}^\dagger K_{\rm term}$. More precisely,
\begin{equation}
 \mathcal A^\ell\Psi
 =\Psi\,u_\ell(K_{\rm term}^\dagger K_{\rm term})+\Upsilon K_{\rm term}\,v_\ell(K_{\rm term}^\dagger K_{\rm term}),
 \label{eq:terminaliterate}
\end{equation}
where $u_0(t)=1$ and $v_0(t)=0$. Substituting Eqs.~\eqref{eq:terminalroundpsi}--\eqref{eq:terminalroundupsilon} into the next iterate yields
\begin{align}
 u_{\ell+1}(t)&=(1-4t)u_\ell(t)-2t\,v_\ell(t),\label{eq:terminalrecurrenceu}\\
 v_{\ell+1}(t)&=2u_\ell(t)+v_\ell(t).\label{eq:terminalrecurrencev}
\end{align}
Applying $\Upsilon^\dagger$ to Eq.~\eqref{eq:terminaliterate} therefore gives $K_{\rm term}c_\ell(K_{\rm term}^\dagger K_{\rm term})$, where $c_\ell=u_\ell+v_\ell$. We now identify this polynomial with the usual amplification formula. The matrix of the two-component recurrence is
\begin{equation}
 \begin{pmatrix}1-4t&-2t\\2&1\end{pmatrix},
 \label{eq:terminalrecurrencematrix}
\end{equation}
with trace $2(1-2t)$ and determinant one. Its characteristic identity implies
\begin{subequations}\label{eq:terminalrecurrencec}
\begin{align}
 c_{\ell+1}(t)&=2(1-2t)c_\ell(t)-c_{\ell-1}(t),\\
 c_0(t)&=1,\\
 c_1(t)&=3-4t.
\end{align}
\end{subequations}
The elementary identity for the sine of successive odd multiples gives the same recurrence for $p_\ell(x)$, with $p_0(x)=x$ and $p_1(x)=3x-4x^3$. Hence $xc_\ell(x^2)=p_\ell(x)$, proving Eq.~\eqref{eq:terminalmatrixpoly}. In particular, this also proves that $p_q$ is an odd polynomial of degree at most $2q+1$.

It remains to control perturbations of that polynomial. Each product $K_{\rm term}(K_{\rm term}^\dagger K_{\rm term})^m$ contains $2m+1$ factors, alternating between $K_{\rm term}$ and $K_{\rm term}^\dagger$. Replace these factors one at a time by $K_{\rm term,*}$ and $K_{\rm term,*}^\dagger$. Every unchanged factor has norm at most one, and the changed factor has error $\norm{K_{\rm term}-K_{\rm term,*}}$, so
\begin{equation}
 \mathopen{\pdfnorm{\bigl\|}}K_{\rm term}(K_{\rm term}^\dagger K_{\rm term})^m-K_{\rm term,*}(K_{\rm term,*}^\dagger K_{\rm term,*})^m\mathclose{\pdfnorm{\bigr\|}}
 \le(2m+1)\norm{K_{\rm term}-K_{\rm term,*}}.
 \label{eq:terminalmonomialerror}
\end{equation}
Multiplying by $|a_m|$ and summing proves the stated bound. Thus the amplified selected block is stable even when the original preparation is specified only on its clean input.
\end{proof}

For the terminal circuit, $\Psi$ is the actual unamplified circuit restricted to clean valid inputs, and $\Upsilon$ embeds the selected outputs. Both $K_{\rm term}$ and $K_{\rm term,*}$ are contractions. Equation~\eqref{eq:terminalmatrixpoly} gives exactly $U_{J,h}$ when applied to $K_{\rm term,*}$ because $(2q+1)\theta=\pi/2$. We therefore obtain terminal block error at most $\eta$ by choosing
\begin{equation}
 \nu\le\frac{\eta}{\max\{1,L_q\}}.
 \label{eq:terminalprecision}
\end{equation}
The $2q+1$ appearances of the unamplified preparation or its inverse, and the extra precision bits needed for $L_q$, are absolute constants. The estimate holds uniformly over all earlier phase values, which is the form needed for the recursive error bound below. For a different fixed terminal cutoff $d_*$ we may use $q=\lceil\pi\sqrt{d_*}/2\rceil$.

\subsection{Error analysis of the recursion}

We now have a terminal circuit and the full-output encoder estimates needed to compare successive stages. Let
\begin{equation}
 \alpha_j:=\max_h\norm{A_{j,h}-U_{j,h}}
 \label{eq:stageerror}
\end{equation}
be the largest selected-block error at depth $j$, over all inherited phase values. We compare one physical stage with the ideal product $\Rout_L^\dagger\widetilde F\Ein_L$ before undoing its row permutation. The comparison has three parts, corresponding to the two encoders, the one smaller circuit, and the truncation of the feedback expansion.

First replace the two amplified encoder circuits by their ideal maps. On a clean input, each encoder differs from the corresponding ideal map, including its work qubits, by at most $2(r^{2L}+4\eta)$. On the output side we use the adjoint of this same estimate. All intervening physical circuits have norm one and all selected blocks are contractions, so the two replacements together cost at most $4(r^{2L}+4\eta)$.

Between the ideal encoders, Eq.~\eqref{eq:recursiveblock} identifies the smaller selected block with the direct sum of the blocks $A_{j+1,(h,z)}$. Replacing that direct sum by $\widetilde F$ costs at most $\alpha_{j+1}$. There is no sum over phase values: the direct-sum norm is the largest branch norm. Finally, Eq.~\eqref{eq:sandwich} compares the ideal recovered block with $V$. Its coefficient is at most nine for $r=1/2$ and $L\ge1$. The inverse row permutation is exact and does not change any of these norms. Combining the three contributions gives
\begin{equation}
 \alpha_j\le\alpha_{j+1}+4(r^{2L}+4\eta)+9r^{2L}
 =\alpha_{j+1}+13r^{2L}+16\eta.
 \label{eq:stageerrorcontributions}
\end{equation}
In particular,
\begin{align}
 \alpha_j&\le\alpha_{j+1}+16(r^{2L}+\eta),\label{eq:recerror}\\
 \alpha_0&\le\alpha_J+16J(r^{2L}+\eta).\label{eq:recsum}
\end{align}
Thus each reduction adds a local error to the error of one smaller call. The same one-call structure will make the query count additive. As in the encoder analysis, the projections in this comparison identify matrix blocks, while the physical circuit itself remains coherent throughout.

\paragraph{From a selected block to the output guarantee.}
The selected-block bound controls the component with zero output workspace. To bound the error after discarding the workspace, we must also account for the component whose workspace is nonzero. Denote the selected block of the complete circuit by $A_0$ and suppose $\norm{A_0-U}\le\alpha$. The physical circuit, restricted to zero input workspace, is an isometry. Its two components have the form $x\mapsto A_0x\otimes\ket0$ and $x\mapsto\Lambda x$, where $\Lambda x$ lies in the orthogonal subspace with nonzero workspace. Consequently,
\begin{equation}
 \Lambda^\dagger\Lambda=I-A_0^\dagger A_0.
 \label{eq:rootleakage}
\end{equation}
After we discard the workspace, the resulting operation on the data register is
\begin{equation}
 \rho\longmapsto A_0\rho A_0^\dagger
       +\Tr_{\rm work}(\Lambda\rho\Lambda^\dagger).
 \label{eq:rootchanneldecomposition}
\end{equation}
The cross terms vanish under the partial trace because the two components have orthogonal workspace states. The displayed terms are therefore separate completely positive maps. Replacing the left factor and then the right factor of $A_0\rho A_0^\dagger$ by $U$ and $U^\dagger$ bounds the diamond distance of this first map from the target channel by $2\alpha$, since $A_0$ and $U$ are contractions.

The remaining map is $X\mapsto\Tr_{\rm work}(\Lambda X\Lambda^\dagger)$. Its diamond norm equals $\norm{\Lambda^\dagger\Lambda}$. To see the upper bound directly, include any reference system and let $\Lambda$ act as the identity on it. Partial trace does not increase the trace norm, and
\begin{equation}
 \norm{\Lambda X\Lambda^\dagger}_1\le\norm{\Lambda}^2\norm X_1.
 \label{eq:leakagechannelupper}
\end{equation}
For the reverse inequality, take a unit vector $v$ that maximises $\bra v\Lambda^\dagger\Lambda\ket v$ and use the input $\ket v\bra v$, with a trivial reference. The output is positive, so its trace norm is its trace, namely that maximum probability of nonzero workspace. Hence the upper bound is attained.

We can now express this leakage bound in the same error $\alpha$ as the selected block. Since $U$ is unitary,
\begin{equation}
 I-A_0^\dagger A_0
 =U^\dagger(U-A_0)+(U-A_0)^\dagger A_0,
 \label{eq:rootdefect}
\end{equation}
whose norm is at most $2\alpha$. The diamond-norm error after discarding the workspace is therefore at most $2\alpha+2\alpha=4\alpha$. The first contribution measures the error within the selected space, while the second accounts for all other workspace outcomes.

When the output workspace is to be returned as well, a small probability of nonzero work would only give a square-root bound on its amplitude. We improve this by multiplying the completed circuit's selected amplitude by $1/2$ (two fresh Hadamard qubits selected on zero suffice) and amplifying once. Equation~\eqref{eq:amplify}, applied to the selected block $A_0$, bounds the leakage amplitude by $\norm{I-A_0^\dagger A_0}\le2\alpha$. In the selected space the amplified block is $A_0+A_0(I-A_0^\dagger A_0)/2$, within $2\alpha$ of $U$. The two output errors occupy orthogonal subspaces, so the joint isometry error is at most $2\sqrt2\,\alpha$. Only this optional final amplification repeats the complete circuit. The two new qubits are never used to select an oracle value: if they are included in the oracle input format, its function is $f_{\rm clean}(a,c_1,c_2)=f(a)$ for all four suffixes.

\paragraph{Choice of degree and local tolerances.}
To obtain the stated accuracy, we allocate an error of order $2^{-p}/(J+1)$ to each reduction and choose the visit cutoff so that the omitted tail fits the same allowance:
\begin{align}
 \eta&:=\frac{2^{-p}}{128(J+1)},\label{eq:localtolerancechoice}\\
 L&:=\max\{1,\lceil\log(1/\eta)/2\rceil\}.\label{eq:visitcutoffchoice}
\end{align}
These choices give $r^{2L}=4^{-L}\le\eta$. Even allowing $\alpha_J\le16\eta$ at the terminal dimension, Eq.~\eqref{eq:recsum} gives
\begin{equation}
 \alpha_0\le16\eta+32J\eta\le32(J+1)\eta=2^{-p}/4 .
\end{equation}
This suffices for the guarantee after discarding the workspace and, with final amplification, for the isometry returning zero workspace, including the case $J=0$. If diamond error $\eps$ is required on the joint output, use the final amplification and replace $128$ by $256$. Then $\alpha_0\le2^{-p}/8$. Expanding the difference of two isometric channels, with a reference included, bounds their diamond distance by twice the distance between the isometries, here at most $4\sqrt2\,\alpha_0\le\eps$. Both choices remain valid with $128$ or $256$ replaced by any larger absolute constant and $L$ chosen from $\eta$ by the same rule. This changes only the constants in the resource bounds.

Alternatively, with a constant of at least $512$, one use of the complete circuit with $2p$ in place of $p$ throughout, including the input precision and the oracle, also gives the clean-isometry and joint-output guarantees at $\eps=2^{-p}$ without the final amplification: then $\alpha_0\le2^{-2p}/16$, the leakage amplitude is at most $\sqrt{2\alpha_0}$, and the isometry error is at most $\sqrt{\alpha_0^2+2\alpha_0}\le2^{-p}/2$.

\subsection{Oracle inputs and query count}\label{sec:query-count}

The recursive circuit contains one smaller synthesis call, surrounded by the two locally amplified encoders and the inverse permutation. If $Q_j$ denotes the number of queries from depth $j$ onwards, the counts justified below give
\begin{align}
 Q_j&\le Q_{j+1}+26,\label{eq:querydepth}\\
 Q_J&\le106,\label{eq:queryterminal}\\
 Q_0&\le26J+106.\label{eq:querytotal}
\end{align}
The controlled phase branches share this one invocation of the smaller circuit. Amplifying either outer encoder does not repeat it. This is why summing over the $J$ depths gives a linear query count, despite the many histories on which the circuit acts coherently.

All these queries use a single Boolean function. The first few input bits specify the type of lookup, distinguishing the input and output encoders whenever their records differ. The remaining bits specify the depth, the earlier phase values, the local indices and the parity mask of Eq.~\eqref{ov:eq:parity}. We use the same layout for every call. Although a particular lookup may ignore some bits, the function must have a value on every input string.

For an unknown lookup type the evaluator returns zero. In the second interval lookup, a bit string that does not encode a preparation label decodes to a fixed default label. The permutation and its inverse fix the $L$ allocated dummy labels $d,\ldots,d+L-1$. For a binary index $x\ge d+L$, both permutation lookups return a string of zeros. These total definitions ensure that the oracle is a Boolean function on its entire input register, as required even when our accuracy analysis concerns only valid logical inputs.

Each lookup uses one parity query and the Hadamards described in Section~\ref{ov:sec:oracleaccess}. For example, we can copy the controls and the Hadamard-transformed mask into a zero register by CNOTs, apply the phase query, undo the copies and apply the final Hadamards to the mask. This adds the requested string by XOR and clears the extra register. For an oracle input of length $b_{\rm query}$ this takes $b_{\rm query}$ extra qubits and up to $2b_{\rm query}$ bit copies or fixed bit flips per query. In the circuit of Theorem~\ref{thm:refined} we save gates by using the earlier phase registers themselves as part of the oracle input, as explained in Appendix~\ref{subsec:binary-gates}. Either way, a permutation requires two queries, one to compute the new index and one to erase the old index after the swap.

The query count now follows directly from the operations at one reduction. An unamplified encoder uses two lookups for its column preparation and two for its erasure-state preparation. One amplification round uses this circuit or its adjoint three times, so an amplified encoder needs at most twelve lookups. The input encoder, output decoder and permutation therefore add at most $12+12+2=26$ queries to the one smaller synthesis call.

At the terminal dimension, only the column preparation depends on the inherited phases. The uniform saved-index state on $[0,d)$ and the attenuation depend on the known terminal dimension and are prepared without queries by the interval rotation. Thus $q=26$ amplification rounds cost at most $2(2q+1)=106$ queries. The optional final amplification calls the completed circuit or its adjoint three times, giving at most $3(26J+106)$ queries. These are upper bounds for this particular gate arrangement.

\subsection{Uniform implementation of the elementary gates}\label{sec:elementaryimplementation}

The circuit generator must specify every gate outside the oracle from $n,p$ alone. The register sizes and the sequence of additions, comparisons, swaps and reflections are fixed by these two integers. For example, a ripple-carry adder supplies a comparator by computing and uncomputing its final carry~\cite{cuccaro}. The choice of phase registers and of rotation data determines how we generate the remaining gates.

In Appendix~\ref{subsec:binary-gates} we implement the rotations in Theorem~\ref{thm:refined} directly from their coefficients and supply Fourier phases by phase kickback. Here we describe the elementary gates for the binary angles in Lemma~\ref{lem:interval} and the equal-length phase registers in Appendix~\ref{sec:phasegrid}. This gives the polynomial gate count needed in Appendix~\ref{app:subcubic-random}. We will also use the exact controlled Hadamard derived below in the coefficient implementation.

To see the cost for binary angles, recall that each level retains a phase register of $K=(L+1)\log M$ qubits. The endpoints, angles, flags, indices and temporary arithmetic registers at one level require only $\mathcal{O}(b_{\rm work})$ further qubits, where we may take
\begin{equation}
 b_{\rm work}:=n+p+\lceil\log(J+L+2)\rceil.
 \label{eq:workbitlength}
\end{equation}
This includes space for the enlarged index of Appendix~\ref{sec:encoder}. All $J$ earlier phase registers and one reusable copy of the oracle input fit within $\mathcal{O}((J+1)(K+b_{\rm work}))$ qubits. With our choice of $L$,
\begin{equation}
 K+b_{\rm work}=\mathcal{O}\bigl(L[n+\log(L+1)]\bigr).
 \label{eq:combinedbitlength}
\end{equation}
A binary Fourier transform on $n_{\rm F}$ qubits uses $\mathcal{O}(n_{\rm F}^2)$ Hadamards, swaps and controlled phases. Including copies of the oracle input and the rotation synthesis below, a conservative bound on the total elementary gate count for this implementation is
\begin{equation}
 \mathcal{O}\!\left((J+1)\bigl[(J+1)(K+b_{\rm work})+(K+b_{\rm work})^2\bigr](1+b_{\rm work})^4\right).
 \label{eq:elementarygatebound}
\end{equation}
We give the phase convention explicitly because a preparation may be controlled on the oracle input register. An uncontrolled rotation specified only up to a scalar phase cannot be substituted directly into such a controlled operation: its scalar could become a relative phase depending on the oracle input. The following constructions cancel that phase before the rotation is used coherently.

For $\mu\in\{y,z\}$, let $V_{\rm rot}$ be a Clifford+$T$ sequence approximating a half-angle rotation to accuracy $\xi/2$ up to a scalar,
\begin{equation}
 \min_\gamma\norm{V_{\rm rot}-e^{i\gamma}R_\mu(\vartheta/2)}\le\xi/2.
 \label{eq:halfrotationaccuracy}
\end{equation}
The identity $\sigma_xR_\mu(\varphi)\sigma_x=R_\mu(-\varphi)$ shows that
\begin{equation}
 V_{\rm rot}\sigma_xV_{\rm rot}^\dagger\sigma_x
 \simeq R_\mu(\vartheta),
 \label{eq:rotationphasecancellation}
\end{equation}
with operator error at most $\xi$. Indeed, the scalar phases in $V_{\rm rot}$ and its adjoint cancel exactly, and replacing the two approximate factors contributes at most $\xi/2+\xi/2$. We can therefore implement a controlled $R_\mu(\vartheta)$ by alternating two CNOTs with target rotations through opposite half-angles. On control zero the target rotations cancel, while on control one they add. With the control as the first tensor factor and the rightmost operation applied first, the implemented identity is
\begin{equation}
 \begin{aligned}
 &(I\otimes V_{\rm rot})\,\mathrm{CNOT}\,
     (I\otimes V_{\rm rot}^\dagger)\,\mathrm{CNOT}\\
 &\quad=\ket0\bra0\otimes I
       +\ket1\bra1\otimes
          V_{\rm rot}\sigma_xV_{\rm rot}^\dagger\sigma_x.
 \end{aligned}
 \label{eq:controlledrotationidentity}
\end{equation}
Thus the scalar cancels on both control branches, and Eq.~\eqref{eq:rotationphasecancellation} supplies the desired controlled rotation to error at most $\xi$. The control qubit is only read, and no approximate one-qubit gate is applied to it.

The controlled phase in a Fourier transform can be realised with the same convention. For $\operatorname{diag}(1,1,1,e^{i\vartheta})$, apply $R_z(\vartheta)$ to the second qubit and $R_z(-\vartheta)$ to a clean auxiliary qubit, each controlled on the first qubit as above. On the controlled branch the exact auxiliary qubit remains in $\ket0$ and contributes the scalar $e^{i\vartheta/2}$, which cancels the phase $e^{-i\vartheta/2}$ of the second qubit's value $0$ and completes that of its value $1$ to $e^{i\vartheta}$. The exact inverse also preserves this auxiliary qubit in $\ket0$. We charge the errors of the synthesised rotations over the fully expanded circuit as described below. Variable Hadamards can be controlled exactly. Put $S=T^2$ and $\mathcal H=(SH)T(SH)^\dagger$. To see why this sequence is useful, conjugation by $SH$ gives
\begin{equation}
 (SH)\sigma_z(SH)^\dagger=\sigma_y.
 \label{eq:hadamardrotationaxis}
\end{equation}
Since $T$ is $R_z(\pi/4)$ up to a scalar phase, $\mathcal H$ is $R_y(\pi/4)$ up to that phase. Conjugation by this rotation sends $\sigma_z$ halfway towards $\sigma_x$, giving
\begin{equation}
 \mathcal H\sigma_z\mathcal H^\dagger
 =\frac{\sigma_z+\sigma_x}{\sqrt2}=H.
 \label{eq:controlledhadamard}
\end{equation}
The scalar phase cancels between $\mathcal H$ and its adjoint.
Conjugating controlled-$\sigma_z$ by $\mathcal H$ on its target therefore gives controlled-$H$. We also use $\sigma_x=HT^4H$ and an exact Clifford+$T$ Toffoli decomposition~\cite{selinger}.

It remains to generate the approximating one-qubit sequences with the required cost. Solovay--Kitaev synthesis on the inverse-closed alphabet $H,T,T^\dagger$, which is projectively universal for one qubit~\cite{boykin,sk}, provides $V_{\rm rot}$. Projective universality here means that sequences from this alphabet can approximate any one-qubit unitary arbitrarily accurately up to an overall scalar phase. The finite-precision algorithm of van Melkebeek and Watson~\cite[Theorems 4.3 and 4.5, Algorithm 1]{vmw} runs in time polynomial in $1+\log(1/\xi)$ from that many precision bits for the target and for the three gate matrices, whose entries are algebraic. The sine and cosine of each specified constant angle can be computed to this precision. Its recursion emits five shorter sequences per level and has error recurrence $\epsilon_{\ell+1}=\mathcal{O}(\epsilon_\ell^{3/2})$~\cite[Sec.~4.2.1]{vmw}; this is the recursion of Dawson and Nielsen, whose length bound~\cite[Sec.~3]{sk} we use.

To apply this $SU(2)$ synthesis result, we use the determinant-one representatives $\{\pm iH,\,e^{-i\pi/8}T,\,e^{i\pi/8}T^\dagger\}$. This set is closed under inverses. Replacing each original gate by its representative changes a gate sequence only by an overall phase. We must therefore check that projective approximation by the original alphabet gives ordinary operator-norm approximation in $SU(2)$. For two elements of $SU(2)$, taking determinants restricts the phase in a projective approximation of error $\delta\le1/4$ to within $2\delta$ of $+1$ or $-1$. Choosing that sign then gives operator error at most $3\delta$. Finally, $(iH)^2=-I$ lets us implement either sign with at most two additional gates. Thus the inverse-closed set of representatives generates a dense subgroup of $SU(2)$, as required for the synthesis result. The resulting length is
\begin{equation}
 \mathcal{O}\!\left((1+\log(1/\xi))^{\log 5/\log(3/2)}\right)
 =\mathcal{O}\!\left((1+\log(1/\xi))^4\right).
 \label{eq:synthesislength}
\end{equation}
The phase cancellation above doubles this length up to an additive constant.

Finally, let $N_{\rm rot}$ be the number of rotation occurrences in the fully expanded circuit. We choose the error per occurrence at most the reserved synthesis tolerance divided by $\max\{1,N_{\rm rot}\}$. Replacing gates one at a time then bounds the total operator error by that reserved tolerance, uniformly for every oracle. For example, run the ideal construction with target error $2^{-p}/2$ and allow total gate-replacement error $2^{-p}/4$. The replacement adds at most $2^{-p}/2$ to either channel error and at most $2^{-p}/4$ to the clean-isometry error. Alternatively, divide the same allowance among the local preparations. The circuit schedule uses the target-independent bound on the phase modulus, so its generator need not find a prime. It writes all qubit indices, elementary gate lists and query instructions in time polynomial in $n+p$.

\subsection{Finite-precision oracle evaluation}\label{sec:precision}

It remains to construct the Boolean circuit promised in Theorem~\ref{thm:refined}. A single input to $f$ specifies the type of lookup, one sequence of phase values, and the local indices for the requested data. Starting from binary rational approximations to the entries of $U$, our evaluator follows only that sequence. We use the same rounding rule, row order and scan order on every call. In particular, two query inputs with the same earlier phases reconstruct identical matrices and row choices up to that depth.

The evaluator follows the same finite procedure for every request:
\begin{enumerate}
\item Read the lookup type, requested depth, inherited phase values and local indices from the oracle input. These determine which binary data are required for preparation, index erasure or a permutation.
\item Starting from the supplied approximation to $U$, reconstruct the matrices along that one phase history. At each reduction choose the rows in the fixed order, form the feedback matrix at the next supplied phase value, and round by the fixed rule.
\item At the requested depth, compute the requested binary data string. A column-preparation request uses the amplitudes at its specified phase label. For an erasure request, decode the specified Fourier frequency to determine the possible saved indices and check the decoded number of visits against the stored count. The two interval lookup types use the same integer endpoints and rotation data.
\item Return the parity of the requested bit string with the mask in the oracle input, as in Eq.~\eqref{ov:eq:parity}. Unused or malformed inputs receive the fixed default outputs.
\end{enumerate}
These steps describe one evaluation of the Boolean function. The quantum circuit can query that function coherently, but the classical evaluator never expands a table of all phase histories. Our remaining task is to make the matrix calculations accurate enough and to bound the work needed for this procedure.

A small perturbation of the matrix can change a row decision, even when both choices give a contracting block. To compare the numerical and exact recursions, we therefore start from the exact $U$ and apply the \emph{same discrete permutations} as the finite-precision evaluator. Lemma~\ref{lem:stream-rows} guarantees a contraction for those rows of the exact matrix whenever the numerical matrix is within $1/16$ of it. We must show that the error stays this small after every feedback update.

To organise the precision analysis, let $e_j$ be an upper bound on the matrix error at depth $j$, uniformly over the specified histories, and let $\tau_{j+1}$ be the allowance for new rounding error in the next update. These are errors in the classical matrix calculation, distinct from the quantum selected-block errors $\alpha_j$. Below we will prove
\begin{equation}
 e_{j+1}\le16e_j+\tau_{j+1}.
 \label{eq:classicalerrorrecurrence}
\end{equation}
We then choose the input and update precisions so that every $e_j$ remains below both the row-selection margin and the encoder's matrix-data tolerance. This one choice controls all histories because every bound below is uniform in the phase values.

\subsubsection{Numerical feedback updates}

At a given depth let the numerical matrix differ from the exact unitary by at most $e\le1/16$ in operator norm. Restricting to the last $s$ columns can only decrease this error. We can therefore apply Lemma~\ref{lem:stream-rows} to these columns and move the selected rows to the last $s$ positions in both matrices. Denote the permuted matrices by $V'$ and $V$, respectively. Since a common row permutation preserves the operator norm of their difference, we have
\begin{equation}
 \norm{V'-V}\le e,\qquad \norm D<1/2,\qquad \norm{D'}\le 1/2+e\le9/16.
 \label{eq:same-permutation}
\end{equation}
Here $A',B',C',D'$ are the blocks of the full-precision numerical matrix $V'$ in the same order as the blocks of $V$ in Appendix~\ref{sec:feedback}. We first compare the two feedback matrices at the exact diagonal phase matrix $Z$. With
\begin{subequations}\label{eq:feedbackresolvents}
\begin{align}
 R&:=(I-DZ)^{-1},\\
 R'&:=(I-D'Z)^{-1},
\end{align}
\end{subequations}
we have $\norm R\le2$ and $\norm{R'}<3$ by Eq.~\eqref{eq:same-permutation}. The resolvent identity then gives
\begin{subequations}\label{eq:feedbackresolventerror}
\begin{align}
 R'-R&=R'(D'-D)ZR,\\
 \norm{R'-R}&\le6e.
\end{align}
\end{subequations}
This identity is what keeps the matrix inverse from amplifying a small perturbation without bound.

To propagate the error through the complete feedback update, replace its factors one at a time. The difference between the numerical and exact transfer matrices is
\begin{equation}
 A'-A+(B'-B)ZR'C'+BZ(R'-R)C'+BZR(C'-C).
 \label{eq:feedbackdifference}
\end{equation}
The exact outer blocks have norm at most one, and their primed counterparts have norm at most $17/16$. Together with Eq.~\eqref{eq:feedbackresolventerror}, these bounds make the norm of Eq.~\eqref{eq:feedbackdifference} at most $16e$. If phase evaluation, matrix arithmetic and output rounding add a further error at most $\tau$, the next matrix error is at most $16e+\tau$. This proves the propagation factor in Eq.~\eqref{eq:classicalerrorrecurrence}.

To realise this update, we first round each diagonal phase to absolute error at most $\min\{1/16,\tau/100\}$. The resulting matrix $\widetilde Z$ satisfies $\norm{D'\widetilde Z}<5/8$. Applying the resolvent identity once more bounds the change in the feedback matrix due to phase rounding by $20\norm{\widetilde Z-Z}$, which uses at most a fifth of the allowance $\tau$.

The remaining calculation is a linear solve followed by a matrix product,
\begin{equation}
 (I-D'\widetilde Z)\Omega=C',\qquad
 \widetilde F_{\rm num}:=A'+B'\widetilde Z\Omega .
 \label{eq:rounded-feedback-system}
\end{equation}
Since $\norm{D'\widetilde Z}<5/8$, the singular values of the coefficient matrix lie between $3/8$ and $13/8$. We can therefore use one well-conditioned factorisation for all the columns of $C'$. Appendix~\ref{subsec:cubic-bits} shows that the factorisation, solves and final rounding fit the remaining error allowance with only cubic work in $d$ at a given arithmetic precision. It also gives the computation of the phases.

\subsubsection{Precision across the recursion}\label{sec:inputprecision}

We now choose one input precision that works for every valid phase history. The matrix error at each depth must be small enough for two different reasons. The row-selection argument requires it to be at most $1/16$. The encoder preparation also needs accurate column amplitudes, and the weighting by visit count determines how its tolerance depends on $L$. We quantify that sensitivity before choosing the matrix-error allowance.

Suppose the exact and numerical matrices for a specified choice of feedback phases differ by at most $e$, with $Le<1$. In each degree-$m$ vector of Eqs.~\eqref{eq:incol} and~\eqref{eq:outcol}, there are $m$ factors containing matrix data. Their exact norms are at most one, while their numerical norms are at most $1+e$. Replacing the factors one at a time changes that vector by at most $me(1+e)^{m-1}$. The state preparation multiplies it by $\sqrt m/2$, and vectors of different degree occupy orthogonal visit-count-register states. Hence the error in the full weighted success vector obeys
\begin{equation}
 \left(\frac14\sum_{m=1}^L m\,[me(1+e)^{m-1}]^2\right)^{1/2}
 \le2(L+1)^2e.
 \label{eq:encoderdataerror}
\end{equation}
Here we used $Le<1$ and $\sum_{m\le L}m^3\le(L+1)^4$. This estimate explains the precision cost of preparing all visit counts together: it is polynomial in $L$, even though the phase space itself can be very large.

Let $\eta\le1$ be the local block-error allowance already used in the quantum error analysis. The row margin, Eq.~\eqref{eq:encoderdataerror}, and the terminal factor $L_q$ are all respected by the choice
\begin{align}
 e_{\rm mat}&:=\min\{1/16,\eta/[2^{12}(L+1)^2\max\{1,L_q\}]\},\label{eq:matrixallowance}\\
 \tau&:=16^{-(J+1)}e_{\rm mat} .\label{eq:uniformroundoff}
\end{align}
In particular $Le_{\rm mat}<1$, as assumed in the sensitivity estimate. The small numerical constant leaves room to divide the local allowance among matrix approximation, state preparation, phase evaluation and attenuation. At the terminal we use the same internal allocations with $\eta/\max\{1,L_q\}$ in place of $\eta$, including its input columns and attenuation. A terminal column has norm $1/2$ before the failure amplitude is appended, so completing it to a normalised state is stable in its neighbourhood. Lemma~\ref{lem:terminalstability} then provides the terminal accuracy used in Eq.~\eqref{eq:recsum}.

The factor $16^{-(J+1)}$ in Eq.~\eqref{eq:uniformroundoff} allows earlier roundoff to be amplified by every later feedback update. Request a fixed-point input matrix with operator error at most $\tau$, and allow a further error at most $\tau$ at each update. Errors at most $\tau/(2N)$ in each real and imaginary input coordinate suffice for the operator bound. Iterating the feedback recurrence gives
\begin{equation}
 e_j\le16^je_0+\sum_{a=1}^j16^{j-a}\tau_a,
 \label{eq:classicalerrorsum}
\end{equation}
where $\tau_a$ is the rounding allowance at update $a$. For the uniform allocation $e_0\le\tau$ and $\tau_a\le\tau$, this becomes
\begin{equation}
 e_j\le\left(\sum_{a=0}^{j}16^a\right)\tau<e_{\rm mat}\qquad(0\le j\le J).
 \label{eq:uniformhistoryerror}
\end{equation}
This closes the row-choice induction on every history: the numerical matrix is always close enough to an exact unitary for the next row test to have the required margin.

Although the error allowance decreases exponentially in the number of reductions, the number of bits grows only linearly with that number:
\begin{equation}
 \log(1/\tau)=\mathcal{O}\bigl(J+\log(1/\eta)+\log(L+1)\bigr).
 \label{eq:precisionbits}
\end{equation}
Since $J=\mathcal{O}(n+1)$ and $\log(1/\eta)=\mathcal{O}(p+\log(J+1))$, the right-hand side is $\mathcal{O}(n+p)$. Allowing a further $n+1$ bits for the factor $2N$ in the coordinate error bound still gives $\mathcal{O}(n+p)$ fractional bits per real and imaginary component. Theorem~\ref{thm:refined} assumes the supplied entries meet this error bound.

The same precision bound also permits nonuniform update allowances. Any $e_0,\tau_1,\ldots,\tau_J$ that keep the right side of Eq.~\eqref{eq:classicalerrorsum} at most $e_{\rm mat}$ are sufficient. For example, choosing $e_0\le17^{-J}e_{\rm mat}$ and $\tau_{j+1}\le17^{j-J}e_{\rm mat}$ gives $e_j\le17^{j-J}e_{\rm mat}\le e_{\rm mat}$ by induction. The corresponding $\log(17^J/e_{\rm mat})$ obeys the same asymptotic precision bound.

\subsubsection{Consistency of binary preparation data}

We have controlled the numerical matrices along each history. We next use those matrices to construct the finite bit strings read by the state-preparation circuits. For a requested column and phase label, compute Eqs.~\eqref{eq:incol} and~\eqref{eq:outcol} by successive matrix--vector multiplications. Equation~\eqref{eq:encoderdataerror} accounts for the error already present in the matrices. The rounding of these multiplications can be bounded in the same way: there are at most $L$ successive factors, each of norm at most $1+\mathcal{O}(e_{\rm mat})$, and $Le_{\rm mat}<1$. The matrix--vector updates, phase evaluations, factors $\sqrt m$ and final array may therefore share a further allowance of $\eta/256$ in Euclidean norm. For example, round each matrix--vector update to Euclidean error $\mathcal{O}(\eta/(L+1)^3)$, using $\mathcal{O}(\log N)$ extra fractional bits per entry to control the vector error.

The final fixed-point success amplitudes use $\mathcal{O}(n+\log(1/\eta)+\log(L+1))$ bits per coordinate. They still have room for a failure amplitude: Eq.~\eqref{eq:normalisation} gives $\norm{b_j}\le2/3$, and the completion
\begin{equation}
 b\longmapsto\bigl(b,\sqrt{1-\norm b^2}\bigr)
 \label{eq:failurecompletion}
\end{equation}
attached to the failure flag is uniformly Lipschitz, for example on $\norm b\le3/4$: changing the success vector by a small Euclidean error therefore changes the completed vector by at most a fixed constant times that error. The terminal column scaled by $1/2$ has at least this much room below unit norm. Moreover, only the success amplitudes enter the selected encoder and terminal blocks, because the failure flag lies outside those blocks. For their selected-block estimates it is therefore enough to bound the success-amplitude error and use the margin below unit norm to ensure that the completed vector exists. Tighter absolute allocations for the physical encoder or terminal routine are obtained by reducing these internal tolerances by a fixed factor.

The two lookups used in interval preparation must agree exactly, even when a true amplitude lies close to a rounding threshold. We ensure this by computing the integer interval lengths and cumulative masses \emph{exactly from the chosen binary approximations}, or by the exact rational endpoint rule of Corollary~\ref{cor:state}. Both lookups use the same integer endpoints. A small change in the unknown exact amplitude may change which interval would have been chosen at infinite precision, but it does not create any disagreement between the binary data actually used to prepare and erase the work registers.

For a nonzero fixed-point amplitude, we also use the phase of the represented value in both lookups. Its modulus is at least one grid unit, so the coordinate precision controls how many bits we need to compute that phase. At zero we use a fixed default. In Theorem~\ref{thm:refined} we obtain the two phase coefficients by dividing the real and imaginary parts by the modulus. The flag coefficients follow from the interval length by square roots. Appendix~\ref{subsec:cubic-bits} counts these operations.

For the binary angles of Lemma~\ref{lem:interval}, we need one further step. Exact integer comparisons reduce the phase calculation to one octant. Half-angle reduction followed by the convergent arctangent series then evaluates the angle to the required precision in polynomial time. We can use the same procedure for the flag angle. For an occupied interval of length $d_x$, compute $h_x=\lceil\log d_x\rceil$ as the bit length of $d_x-1$. The required angle $\theta_{d_x}$ is the argument of
\begin{equation}
 (2d_x-2^{h_x})+i\sqrt{2^{h_x}(4d_x-2^{h_x})}.
 \label{eq:flagangleargument}
\end{equation}
This complex number has modulus $2d_x$, and its real part gives $\cos\theta_{d_x}=1-2^{h_x}/(2d_x)$. An integer square root after rescaling by a power of two encloses the imaginary part. If $b_{\rm flag}$ is the flag-angle bit length, rounding that part to $2b_{\rm flag}+10$ fractional bits contributes angular error at most $2^{-2b_{\rm flag}-10}/d_x$. This follows by integrating the derivative of the argument along a segment of modulus at least $d_x$. Computing the argument with a further error at most $2^{-b_{\rm flag}}/16$ gives the $2^{-b_{\rm flag}}/8$ estimate used to choose the stored flag angle. Both lookups use this same binary angle encoding.

\subsubsection{From one evaluation to a Boolean circuit}

We have described how to compute the answer to any one query. To obtain a single Boolean circuit for all queries, we must also specify which operations to perform when the intermediate data, such as the selected rows, vary with the query.

Consider first the row permutation. After the scan of Appendix~\ref{sec:rows}, assign each selected row its rank among the selected rows and each remaining row its rank among the unselected rows. These ranks determine the destination of every row. For each destination we can scan the original matrix and copy the entries of the unique row with that destination. This costs $\mathcal{O}(d^3)$ operations on fixed-point entries for all destinations and columns. All subsequent matrix products then use fixed row and column positions.

The same principle applies to the whole evaluation. The loop bounds depend only on $n,p$ and the stage dimension. At every depth we use the phase bits supplied in the input for the next update and save the requested string when we reach the specified depth. Comparisons select the default outputs for invalid indices. Finally we compute the parity of the saved string with the supplied mask, as in Eq.~\eqref{ov:eq:parity}.

The compiler includes the supplied matrix numerators as binary constants and replaces each loop by a fixed sequence of Boolean gates of bounded fan-in. A stored bit can supply several later gates. For example, addition and subtraction use a carry scan, schoolbook multiplication uses shifted additions, and long division uses comparisons and conditional subtractions. We specify a fixed default for division by zero. The resulting circuit thus evaluates one function on every input, with no need to enumerate the possible phase histories.

To complete the proof of Theorem~\ref{thm:refined}, it remains to count the gates and qubits for the choice of phase registers and rotations in Section~\ref{ov:sec:assemblyoverview}, and to bound the cost of supplying the corresponding Boolean oracle. We do this in Appendix~\ref{app:refined}. The next two appendices study separate applications of the preparation and feedback techniques.

\section{Preparing columns of a fixed feedback family}\label{sec:columns}

We return to the distinction between preparing a labelled column and applying the unitary to its input. Suppose we have the fixed blocks $A,B,C,D$ of a unitary, with $k$ retained coordinates and $s$ eliminated coordinates. Thus $A$ is $k\times k$, $D$ is $s\times s$, and the retained feedback unitary is $F(Z)=A+BZ(I-DZ)^{-1}C$. We consider a family of diagonal phases $Z_\lambda$ indexed by a $b_\lambda$-bit string $\lambda$. Now we ask how many non-Clifford gates it takes to prepare a specified column of $F(Z_\lambda)$, including the gates that retrieve the required data. We want the isometry
\begin{equation}
 \ket{\lambda,j}\ket0\longmapsto\ket{\lambda,j}\otimes F(Z_\lambda)\ket j.
 \label{eq:columnisometry}
\end{equation}
The output includes both $\lambda$ and $j$. Consequently errors for different columns occupy orthogonal subspaces, even when those labels are supplied in superposition. Appendix~\ref{sec:encoder} needed an additional erasure precisely because there the goal was to apply a unitary to an unknown input. Here we can use the retained labels to compute some of the data once and reuse them throughout the preparation.

Write $d=k+s$ for the full dimension. Assume $\norm D\le r<1$, with $r$ fixed, and that each phase is computable with a reversible circuit of size polynomial in $b_\lambda,\log d$ and the number of precision bits. When $D=XY^\dagger$ has rank at most $h$, with $h\le s$, take the $s\times h$ factors to be supplied in balanced form, with $\norm X,\norm Y\le\sqrt r$. A singular-value decomposition gives such factors by splitting each singular value equally between the two matrices. The cost of obtaining these factors or verifying their stated norm bounds is separate. In particular the only inverse required for the internal coordinates can be reduced to dimension $h$, since
\begin{align}
 (I-DZ)^{-1}C_j&=C_j+X(I-Y^\dagger ZX)^{-1}Y^\dagger ZC_j,\label{eq:wood}\\
 \norm{(I-Y^\dagger ZX)^{-1}}&\le(1-r)^{-1}.
\end{align}
Here $C_j=Ce_j$. Multiplication by $I-XY^\dagger Z$ proves the identity. For the circuit, we only need the action of the inverse on one $C_j$. We can avoid forming even this $h\times h$ matrix. Iterating $v\leftarrow C_j+X(Y^\dagger Z v)$ from zero computes $v=(I-DZ)^{-1}C_j$ to error $r^{m_{\rm inv}}/(1-r)$ in $m_{\rm inv}$ steps. Each step uses $\mathcal{O}(sh+s)$ scalar operations. This also applies to a full-rank $D$ supplied with comparably cheap matrix--vector multiplication.

This gives the internal vector $v$. Forming the output $A_{:,j}+BZv$ explicitly would still require $k$ separate inner products of length $s$. Instead, we put the output index into a uniform superposition and compute just one of these inner products on each branch. To turn the resulting number into a quantum amplitude at reasonable cost, we need every entry to be fairly small. A single random change of output basis achieves this for all columns in our fixed family with high probability. We undo the change of basis after the column has been prepared. 

\subsection{Resource model and guarantee}

We count the gates that retrieve the matrix data as well as the gates that process them. For the finite-circuit resource bounds, our gate set consists of $H$, $S$, $\sigma_x$, CNOT (Clifford) and $T$, $T^\dagger$, Toffoli. Clifford gates are free in the non-Clifford count, which counts occurrences of $T$, $T^\dagger$ and Toffoli. A Toffoli gate has an exact Clifford$+T$ circuit with seven $T$ or $T^\dagger$ gates~\cite{selinger}, so the $T$-count is at most seven times this count.

The preprocessing chooses a common output basis in which all the columns to be prepared have small entries. Let $k'=2^{\lceil\log k\rceil}$ be the padded output dimension, and append zero rows to $A$ and $B$. We likewise zero-pad the output of $F(Z_\lambda)$ whenever using it in the padded output register; its original action on $\mathbb C^k$ remains unitary. The normalised Walsh matrix $H_{k'}$ has entries $(H_{k'})_{ab}=(-1)^{a\cdot b}/\sqrt{k'}$ for binary row and column labels. For signs $\sigma\in\{-1,1\}^{k'}$, let $S_\sigma$ be the diagonal matrix of those signs and set $W=H_{k'}S_\sigma$. We store the transformed arrays $\bar A=WA$ and $\bar B=WB$. The fast Walsh transform computes their unnormalised versions $\sqrt{k'}\,WA$ and $\sqrt{k'}\,WB$ using additions and subtractions. Our classical preprocessing count below counts those operations exactly on input entries and intermediate values, with sign changes free. It excludes the common normalisation by $\sqrt{k'}$ and the numerical precision required for those operations.

To specify the quantum cost, let $P$ denote the working number of fractional bits per component. For every fixed $i$, assume the reversible phase evaluator writes $(Z_\lambda)_{ii}$ to complex absolute error at most $2^{-P}$, preserves $\lambda$, and returns its temporary work qubits to zero. Let $C_Z$ be a common upper bound on its non-Clifford gate count at this precision. The evaluator has the polynomial size assumed above. We count all label, column, output and work registers, including the success flag, in the quantum workspace. Classical storage means the stored bits of $\bar A,\bar B,C,X,Y^\dagger$ at working precision and the Walsh signs. It excludes the circuit description. These conventions distinguish the cost of holding the data from the cost of using them coherently.

\begin{theorem}[Labelled columns with explicit gate costs]\label{thm:columns}
For a fixed family satisfying the preceding assumptions, let $0<\delta<1/2$ and define
\begin{equation}
 B_\lambda:=1+b_\lambda+\log(k+1)+\log(1/\delta).
\end{equation}
The following guarantees hold with the preceding resource conventions.
\begin{enumerate}
\item A randomised classical preprocessing algorithm uses $\mathcal{O}(k)$ random signs and $\mathcal{O}(k(k+s)\log(k+1))$ additions and subtractions, apart from common normalisation and numerical precision. With probability at least $1-\delta$, the chosen signs work simultaneously for the entire family and every requested accuracy.
\item On this event, for every $0<\eps\le1$, the isometry in Eq.~\eqref{eq:columnisometry} has an implementation with operator-norm error at most $\eps$ on clean inputs, including all returned work qubits. With the supplied low-rank factors, its non-Clifford gate count is
\begin{equation}
 \widetilde{\mathcal{O}}\big(sh+s C_Z+(k+s)\sqrt{B_\lambda}\big).\label{eq:physical}
\end{equation}
The suppressed factors are polynomial in $\log(d+1)$, $\log(B_\lambda+1)$ and $\log(1/\eps)$ for fixed $r$.
\item Fix a constant $c$. If $h,b_\lambda,\log(1/\delta)$ are at most $c(\log(d+1)+1)^c$, and phase evaluation at the chosen precision uses at most $c(\log(d+1)+\log(1/\eps)+1)^c$ non-Clifford gates, then the non-Clifford count and total quantum workspace are $\widetilde{\mathcal{O}}(d)$, and the classical storage is $\widetilde{\mathcal{O}}(d^2)$. The implied constants depend on $c$ and on the polynomial size bound for the phase circuits. Logarithmic precision factors are included in this notation.
\end{enumerate}
The stored numerical precision and the circuit may depend on $\eps$. In the finite circuit the success flag is a returned work qubit, so any deviation of that flag from zero is included in the stated error.
\end{theorem}
\begin{proof}
We first prove that one common output basis works for the whole family. We then construct the preparation on that event and derive the gate and precision bounds. Draw the signs in $S_\sigma$ independently and uniformly, and form $W$, $\bar A$ and $\bar B$ as above. For any fixed unit vector $x$ and any row $a$, $\sqrt{k'}(Wx)_a$ is a sum of signed complex numbers whose squared magnitudes sum to one. The exponential bound for a real sign sum, applied to real and imaginary parts, gives
\begin{equation}
 \Pr\{\sqrt{k'}|(Wx)_a|>\beta_{\rm tail}\}\le4e^{-\beta_{\rm tail}^2/4}\qquad(\beta_{\rm tail}\ge0).
\end{equation}
This bound for spreading a vector over the coordinates of a signed Walsh transform~\cite{tropp,ailon} follows directly from $\cosh u\le e^{u^2/2}$. There are at most $2^{b_\lambda}k k'$ choices of $(\lambda,j,a)$. We choose the common amplitude threshold
\begin{equation}
 M_0:=4\sqrt{B_\lambda}
 \ge2\sqrt{\ln(4\cdot 2^{b_\lambda}kk'/\delta)}.
 \label{eq:walshthreshold}
\end{equation}
Let $E$ be the event that $\sqrt{k'}\,|(WF(Z_\lambda))_{aj}|\le M_0$ for every $(\lambda,j,a)$. Summing the preceding tail bound over those choices gives
\begin{equation}
 \Pr(E^c)\le4\cdot2^{b_\lambda}kk'\exp(-M_0^2/4)\le\delta.
 \label{eq:walshfamilyevent}
\end{equation} Here the family is fixed before drawing the signs. The event depends only on that family and the signs, not on $\eps$ or the arithmetic precision. We henceforth fix one choice of signs in $E$; the same signs work for every requested accuracy, although the stored rounded entries and the circuit may change. No test enumerating the labels is required.

\paragraph{Preparing the transformed column.}
Compute $w=Z_\lambda(I-DZ_\lambda)^{-1}C_j$ once, controlled on $(\lambda,j)$, by the matrix--vector iteration above followed by multiplication by $Z_\lambda$. The individual transformed entry needed by the quantum circuit is
\begin{equation}
 y_a:=\bar A_{aj}+\bar B_{a,:}\,w.\label{eq:leaf}
\end{equation}
The gain from changing basis can now be seen in the flag rotation. Choose $q=\mathcal{O}(M_0)$ large enough that $\gamma:=\sin(\pi/(4q+2))\le1/(2M_0)$. Prepare the output index uniformly on the $k'$ labels. At each $a$, compute $y_a$ and rotate a flag with successful complex amplitude $\gamma\sqrt{k'}y_a$. On the preprocessing event $E$ all ideal amplitudes already have magnitude at most $1/2$. In the ideal construction, after erasing the per-entry arithmetic, the successful component is
\begin{equation}
 \frac{1}{\sqrt{k'}}\sum_a\gamma\sqrt{k'}\,y_a\ket a
   =\gamma W F(Z_\lambda)\ket j .
\end{equation}
Its norm is exactly $\gamma$ for every $(\lambda,j)$ because $W$ and $F(Z_\lambda)$ preserve norm. We therefore know the same amplification angle on every branch, which is what permits a single coherent amplification procedure.

Write $\mathcal P$ for the preparation just described, $\Pi$ for the projection onto flag one, $S_0=I-2\ket0\bra0$ for the reflection about the zero input and $S_\Pi=I-2\Pi$. Each round applies $-\mathcal P S_0\mathcal P^\dagger S_\Pi$, the signed round used in Appendix~\ref{sec:interval}. Since the successful amplitude is $\sin(\pi/(4q+2))$ on every branch, $q$ such rounds after the preparation give exactly the successful component divided by $\gamma$, with no sign $(-1)^q$. On the successful component the flag is one. We flip it back to zero, so the ideal construction returns that flag exactly to zero.

In the finite circuit the zero-input reflection tests only the output index $a$ and the flag. On states whose local work qubits are zero it agrees with the reflection about the zero input that also tests them; the error analysis uses this reflection identity only on such states, and the part of the state that the approximate rotation moves out of them is included in the telescoped error. 

The reflections $S_0$ and $S_\Pi$ leave $(\lambda,j)$ and the stored values $w,\bar A_{:,j}$ untouched, so we do not repeat the inverse calculation for $w$ inside the amplification loop. Finally apply $W^\dagger$ and uncompute the stored values. This implements quantum rejection sampling~\cite{rejection} with a known success amplitude.

The distinction between stored data and per-entry arithmetic is responsible for the gate bound. The register use can be read in the following order:
\begin{center}
\small
\begin{tabular}{@{}>{\raggedright\arraybackslash}p{0.20\textwidth}>{\raggedright\arraybackslash}p{0.70\textwidth}@{}}
\toprule
Stage & Computation and retained registers\\
\midrule
Before amplification & Compute and store the bits approximating $w$ and $\bar A_{:,j}$, controlled by the preserved labels $(\lambda,j)$.\\
During amplification & Read those stored bits to compute $y_a$, rotate the flag, and uncompute the per-entry arithmetic. The stored bits and $(\lambda,j)$ remain unchanged in every round.\\
After amplification & Apply $W^\dagger$ to the output and reverse the computations of the stored bit strings using the same preserved labels.\\
\bottomrule
\end{tabular}
\end{center}
The numerical approximations affect the output amplitudes, but the final reversal erases the stored strings exactly because their controls have not changed. We account for the amplitude errors below.

\paragraph{Loading data and counting non-Clifford gates.}
The distinction between Clifford and non-Clifford gates matters when we load an entire row or column. Load the original column $C_j$ and the transformed column $\bar A_{:,j}$ once by scanning the $k$ possible indices. For each possible index, compute a flag testing equality with $j$. For every stored bit equal to one, apply a CNOT from the equality flag to that bit's destination in the output register. A stored zero requires no gate. Then uncompute the flag. This takes $\mathcal{O}(k\log(k+1))$ Toffolis independently of the number of output bits, with an output register large enough to store the binary approximations to all entries of the column. Likewise a transformed row $\bar B_{a,:}$ can be loaded and cleared in $\mathcal{O}(k\log(k+1))$ Toffolis per use. This is the quantum read-only memory lookup with an output register holding all the requested entry bits~\cite{lowqrom,babbush}. Selecting the $a$th entry of the loaded column takes $\mathcal{O}(k)$ controlled operations on precision registers. The row dot product costs $\mathcal{O}(s)$ operations on precision registers. Undoing the change of basis has the same order of cost. The Hadamards are Clifford, and a scan of the $k'$ output labels applies the fixed sign phase at $\mathcal{O}(k'\log(k'+1))$ Toffolis.

The recurrence for $w$ and the $s$ phase evaluations occur outside the amplification loop. They contribute $\widetilde{\mathcal{O}}(sh+sC_Z+s)$ non-Clifford gates, including reversible uncomputation. Each preparation inside the loop loads a row and performs one row inner product, at cost $\widetilde{\mathcal{O}}(k+s)$. Since $q=\mathcal{O}(M_0)=\mathcal{O}(\sqrt{B_\lambda})$, the two contributions give
\begin{equation}
 \widetilde{\mathcal{O}}(sh+sC_Z+s)+\widetilde{\mathcal{O}}\big((q+1)(k+s)\big)
 =\widetilde{\mathcal{O}}\big(sh+sC_Z+(k+s)\sqrt{B_\lambda}\big).
 \label{eq:columncostsplit}
\end{equation}
The same registers can hold the loaded arrays and the fixed-point arithmetic throughout the procedure. With reversible uncomputation, this uses near-linear workspace in the stated structural regime.

For the products we use an exact full-product reversible multiplier: schoolbook shift-and-add, with $b_{\rm mult}$ controlled additions into a $2b_{\rm mult}$-bit register for $b_{\rm mult}$-bit operands, hence $\mathcal{O}(b_{\rm mult}^2)$ Toffolis; a complex product takes four real products and two sums, is rounded once into the accumulator and is then uncomputed. For the controlled additions, we use the linear Toffoli count given in Ref.~\cite{hrs} for the adder of Takahashi, Tani and Kunihiro~\cite{ttk}. Reference~\cite{hrs} mentions the full product but gives gate counts only for its cheaper pre-truncated multiplier, which has a different error bound. The full-product construction above supplies the cost used here. Finally, recall that the transformed arrays are classical constants: scanning their bits can require many more Clifford gates than Toffolis. The bound in Eq.~\eqref{eq:columncostsplit} counts the latter cost together with the other non-Clifford gates.

\paragraph{Arithmetic precision.}
We now justify the precision factors suppressed in Eq.~\eqref{eq:columncostsplit}. We must compute each transformed entry accurately enough that the resulting flag rotation remains accurate after $q$ amplification rounds. This requires both a bound on the truncated inverse calculation and a bound on its accumulated roundoff.

Put $\mu:=2^{-P}$ and write $\mathcal G(v)=C_j+XY^\dagger Z_\lambda v$ for one exact inverse iteration. For $\norm v\le2/(1-r)$, rounding every stored entry and complex product to error $\mathcal{O}(\mu)$ gives a one-step defect
\begin{equation}
 \norm{\widehat{\mathcal G}(v)-\mathcal G(v)}\le C_r(d+1)^3\mu,
 \label{eq:columnstepdefect}
\end{equation}
for a constant $C_r$ depending only on the fixed contraction bound. To obtain this deliberately loose estimate, first bound each factor perturbation by $\mathcal{O}(d\mu)$ in operator norm using its Frobenius norm. An inner product of at most $d$ rounded products accumulates $\mathcal{O}(d\mu)$ absolute error, or $\mathcal{O}(d^{3/2}\mu)$ over its output vector. Applying these bounds successively to $Z_\lambda$, $Y^\dagger$ and $X$ gives Eq.~\eqref{eq:columnstepdefect} when $d\mu\le1$. Additions on the common grid are exact. Summing absolute products bounds each partial sum by $\mathcal{O}_r((d+1)^2)$, so $\mathcal{O}_r(1+\log(d+1))$ extra integer bits prevent overflow before the final amplitude encoding.

The exact map $\mathcal G$ contracts differences by at most $r$. Let $v_\ell$ and $\widehat v_\ell$ be the exact and rounded iterates, both starting at zero. Their errors therefore satisfy
\begin{align}
 \norm{\widehat v_{\ell+1}-v_{\ell+1}}
 &\le r\norm{\widehat v_\ell-v_\ell}+C_r(d+1)^3 2^{-P},\\
 \norm{\widehat v_{m_{\rm inv}}-v_{m_{\rm inv}}}
 &\le \frac{C_r(d+1)^3 2^{-P}}{1-r}.
 \label{eq:columnroundoff}
\end{align}
Keeping the error introduced in one iteration at most one also keeps every rounded iterate in the assumed ball: $\mathcal G(v)$ has norm at most $1+r\norm v$, and the extra unit of error leaves the ball of radius $2/(1-r)$ invariant. The exact iteration has truncation error at most $r^{m_{\rm inv}}/(1-r)$. The final multiplication by $Z_\lambda$ and the row inner product obey the same perturbation estimates, after increasing $C_r$. If $\widehat y_a$ is the computed version of Eq.~\eqref{eq:leaf}, we consequently obtain, uniformly over the labels,
\begin{equation}
 |\widehat y_a-y_a|
 \le \frac{r^{m_{\rm inv}}+C_r(d+1)^3 2^{-P}}{1-r}.
 \label{eq:columnentryerror}
\end{equation}

We choose the two contributions in this bound to make the entry error at most $\eps/[C_*(q+1)\sqrt{k'}]$, where $C_*$ is a sufficiently large absolute constant. The factor $\sqrt{k'}$ comes from converting an entry into the flag amplitude $\gamma\sqrt{k'}y_a$, and the factor $q+1$ allows for all appearances of the preparation in amplification. For fixed $0<r<1$, sufficient choices have the orders
\begin{align}
 m_{\rm inv}&=\mathcal{O}_r\!\left(1+\log\frac{(q+1)\sqrt{k'}}{\eps}\right),\\
 P&=\mathcal{O}_r\!\left(1+\log(d+1)+\log(q+1)+\log(1/\eps)\right).
 \label{eq:columnprecision}
\end{align}
When $r=0$, the exact iteration reaches its solution in one step, and the same precision bound controls roundoff. These choices also ensure the auxiliary conditions on $d\mu$ and the one-step defect. Substituting $q=\mathcal{O}(\sqrt{B_\lambda})$ shows why arithmetic contributes only the factors suppressed in the theorem.

\paragraph{Finite-precision rotations.}
For labels or numerical values outside the promised range, clip the requested amplitude to the disk of radius $3/4$. In the finite circuit the rotation reads each component of the computed amplitude as a signed fixed-point value in $[-2,2)$, that is modulo $4$, and clips that value; on the preprocessing event $E$, at the chosen precision, every component of the encoded value lies in this range, so this interpretation of the bit string is exact. 

It remains to turn the computed entry into a flag amplitude with controlled operator error, including when that entry is zero. For an amplitude $a_0$ in the disk $|a_0|\le3/4$, use the unitary
\begin{equation}
 U_{\rm flag}(a_0):=
 \begin{pmatrix}
 \sqrt{1-|a_0|^2}&-\overline{a_0}\\
 a_0&\sqrt{1-|a_0|^2}
 \end{pmatrix}.
 \label{eq:columnflagunitary}
\end{equation}
Its first column has successful amplitude $a_0$. The matrix depends smoothly on the real and imaginary parts of $a_0$, with bounded derivatives on a neighbourhood of this disk. All ideal amplitudes $\gamma\sqrt{k'}y_a$ have modulus at most $1/2$. The entry accuracy just chosen therefore leaves a fixed margin below $3/4$, and bounds the resulting perturbation of $U_{\rm flag}$ by $\mathcal{O}(\eps/(C_*(q+1)))$.

For completeness, we give a finite coherent implementation of the rotation. Let $a_{\rm re}+i a_{\rm im}$ be the value read from the two fixed-point component registers. Using the fixed-point interpretation specified above, the circuit clips this amplitude radially to modulus $3/4$. This gives a specified unitary even when the chosen signs do not satisfy $E$. With $R_\alpha(\beta)=\exp(-i\beta\sigma_\alpha/2)$ for $\alpha=y,z$, the clipped rotation is
\begin{align}
 U_{\rm flag}&=R_z(\phi)R_y(2\theta)R_z(-\phi),\\
 \theta&:=\arcsin\min\{|a_{\rm re}+i a_{\rm im}|,3/4\},\\
 \phi&:=\arg(a_{\rm re}+i a_{\rm im}).
\end{align}
At the origin we set both angles to zero. Although the argument is discontinuous there, the matrix in Eq.~\eqref{eq:columnflagunitary} is smooth, so the error analysis does not require estimating the phase of an arbitrarily small exact amplitude.

Let $0<\xi\le1$ be the requested operator-error tolerance for this rotation, and let $m$ be the number of fractional bits chosen for its angle approximation. For a nonzero encoded value, rescale both components by the same power of two so that their largest absolute value lies in $[1/2,1]$. We compute the acute angle
\begin{equation}
 \arcsin\!\left(
 \frac{\min\{|a_{\rm re}|,|a_{\rm im}|\}}
 {|a_{\rm re}+i a_{\rm im}|}\right)
\end{equation}
using these rescaled components, then restore the octant from their signs and relative magnitudes. We evaluate this acute angle and $\theta$ with the same procedure: compute the argument of a point in the closed first quadrant using integer arithmetic. For the acute angle, the point has real part $\max\{|a_{\rm re}|,|a_{\rm im}|\}$ and imaginary part $\min\{|a_{\rm re}|,|a_{\rm im}|\}$, using the rescaled components. Their ratio fixes the angle, and the rescaling keeps the point away from zero.

For $\theta$, we instead construct a point close to the unit circle. Put $Q_{\rm ang}=P+m+8$, round $\min\{|a_{\rm re}+ia_{\rm im}|,3/4\}$ down to $Q_{\rm ang}$ fractional bits to obtain $s_{\rm ang}$, and round $\sqrt{1-s_{\rm ang}^2}$ down to the same precision to obtain $c_{\rm ang}$. Both quantities are computed by integer square roots. The point $c_{\rm ang}+is_{\rm ang}$ has argument close to $\theta$: since $\arcsin$ is $5/3$-Lipschitz on $[0,4/5]$, the angular error is at most $3\cdot2^{-Q_{\rm ang}}$. We can therefore use the following angle procedure on either point.

To find the argument, we determine its binary digits in units of a full turn. At step $j$ we test whether we can subtract the next angle $2\pi/2^j$ from the angle still remaining. Multiplying the point by $e^{-2\pi i/2^j}$ performs that subtraction. For the relevant trial angles in the first quadrant, the imaginary part is nonnegative precisely when the subtraction leaves a nonnegative angle. We then keep the bit and the rotated point; otherwise we leave the point unchanged and try the next smaller angle. In exact arithmetic, the remaining angle is less than the last tested increment.

For the finite calculation, start the trial increments at $j=2$ and continue through $j=m+7$. Approximate each real and imaginary component of the rotation factors to $(2m+24)$ fractional bits and accumulate their products exactly as dyadic numbers. Each approximate factor changes the trial angle by at most $4\cdot2^{-(2m+24)}$. A sign decision can therefore differ from the exact decision only when the remaining angle is within the accumulated angular error of that trial boundary. Keeping or rejecting such a borderline bit leaves the final angle within the last increment plus that error. If $\vartheta_{\rm point}$ is the argument of the point being processed and $\vartheta_{\rm bits}$ is the angle specified by the chosen turn bits, this gives
\begin{equation}
 |\vartheta_{\rm bits}-\vartheta_{\rm point}|
 \le2\pi\,2^{-(m+7)}+4(m+7)2^{-(2m+24)}.
 \label{eq:columnanglebiterror}
\end{equation}
Thus a comparison close to zero does not require additional precision or a special branch.

Convert the turn bits to radians by multiplying by $2\pi$ to $m+4$ fractional bits, then round to the nearest multiple of $2^{-m}$. Including Eq.~\eqref{eq:columnanglebiterror} and the earlier error $3\cdot2^{-Q_{\rm ang}}$ in the point for $\theta$ leaves the total angular error below $2^{-m}$. Both angles are below one radian: the acute angle is at most $\pi/4$ and $\theta\le\arcsin(3/4)$. Capping the rounded numerator at $2^m-1$ preserves this bound and gives an $m$-bit encoding. Hence $m=\mathcal{O}(1+\log(1/\xi))$ suffices. Finally restore the octant to obtain the full phase $\phi$.

The calculation uses only $\mathcal{O}(P+m^2)$-bit integers and thus costs $\poly(P+1+\log(1/\xi))$ bit operations. For alternative square-root and arcsine circuits, Ref.~\cite{hrs} gives gate counts and numerical error plots but no error bound. We therefore compute the rounded angles reversibly by the method above.

Each of the $m_{\rm ang}=\mathcal{O}(1+\log(1/\xi))$ bits of a stored angle controls a fixed rotation $R_\alpha(\beta)$ of the flag qubit. As in Appendix~\ref{sec:elementaryimplementation}, the sequence $V_{\rm rot}$ need only approximate $R_\alpha(\beta/2)$ up to a scalar phase, which cancels against that of $V_{\rm rot}^\dagger$. The flag is unchanged if the bit is zero, whereas if it is one we apply
\begin{equation}
 \sigma_x V_{\rm rot}^\dagger\sigma_x V_{\rm rot}
 \simeq R_\alpha(\beta),\qquad \alpha\in\{y,z\}.
\end{equation}
For each input, the errors over the angle bits sum to at most $\mathcal{O}(\xi)$ if we synthesise each half-angle rotation to accuracy $\mathcal{O}(\xi/m_{\rm ang})$~\cite{sk,rs}. Since we preserve the input labels and uncompute the angles, the error in superposition is bounded by the largest error for any one label. Reducing the individual tolerances by a constant factor gives error at most $\xi$ with gate count and workspace polynomial in $P+1+\log(1/\xi)$.

\paragraph{Accumulated preparation error.}
Choose $\xi$ to be a sufficiently small constant times $\eps/(q+1)$, and use Eq.~\eqref{eq:columnprecision} with $C_*$ large enough to give the arithmetic the same allowance. There are $\mathcal{O}(q+1)$ appearances of the preparation and its inverse, so replacing these operations one at a time bounds the full output error by $\eps$. Any finite implementation error in a reflection can share this allowance. The comparison is with the ideal amplified preparation, which returns all work qubits, including its flag, to zero. Thus the error bound includes possible residual amplitude in those registers. The values of $w$ and the other stored data are deterministic bit strings computed from the preserved labels, so reversing their computations erases those strings exactly. This completes both the clean-isometry guarantee and the precision justification for the gate and workspace bounds.
\end{proof}

\subsection{Estimates for output intervals}

We now analyse a supplementary method that estimates conditional probabilities and prepares the output index one bit at a time~\cite{gr}. The signed Walsh preparation above is independent of these estimates. Accordingly, the analysis below establishes the probability and precision requirements for this alternative method, while the non-Clifford gate bound of Theorem~\ref{thm:columns} applies to the signed Walsh construction.

We read the output index from its most significant bit to its least significant bit. After choosing its first $\ell$ bits, the possible indices form one contiguous interval. Write $b$ for those leading bits and $I_b$ for their interval. Choosing the next bit divides $I_b$ into the two subintervals $I_{b0}$ and $I_{b1}$. To choose that bit with the desired conditional probability, we need the total output probability in each subinterval. We will estimate these interval masses using the same internal vector $w$ as in Eq.~\eqref{eq:leaf}, then control the accumulated error over the successive bit choices.

Let $P_I$ restrict a padded output vector to $I$. For each interval in the tree choose a matrix $G_I$ with $t$ rows of independent uniform $\pm1$ signs. Store $G_IP_I A$ and $G_IP_I B$. Since the desired interval vector is $P_I(A_{:,j}+Bw)$, the estimate obtained from these two arrays satisfies
\begin{equation}
 t^{-1}\norm{(G_IP_I A)_{:,j}+(G_IP_I B)w}^2
 =(1\pm\zeta)\norm{P_I F(Z_\lambda)e_j}^2 .\label{eq:prefix}
\end{equation}
Here $1\pm\zeta$ means relative error at most $\zeta$, with $0<\zeta\le1$. To establish Eq.~\eqref{eq:prefix}, we use the random-sign Johnson--Lindenstrauss estimate~\cite[Lemma~5.1]{jl}. For a fixed real unit vector $x$ and a matrix $G$ with $t\ge1$ rows of independent uniform signs, it implies that
\begin{equation}
 \Pr\!\left\{\mathopen{\pdfabs{\left|\vphantom{\norm{Gx}^2}\right.}}\norm{Gx}^2/t-1\mathclose{\pdfabs{\left.\vphantom{\norm{Gx}^2}\right|}}>\zeta\right\}
 \le2e^{-\zeta^2t/12}.
 \label{eq:intervalprojectiontail}
\end{equation}
We apply this estimate to the real and imaginary parts of each interval vector, after normalising each nonzero part. The zero parts need no estimate. There are fewer than $2^{b_\lambda+1}(k')^2$ complex interval vectors, each contributing at most two real tail events.
Choose $t=\lceil c\,\zeta^{-2}B_\lambda\rceil$ for a sufficiently large
absolute constant $c$. A union bound then shows that all the estimates
hold simultaneously with probability at least $1-\delta$.
The intervals at each depth partition the output indices, so the classical calculation takes $\mathcal{O}(tk(k+s)\log(k+1))$ additions and stores $\mathcal{O}(tk(k+s))$ numbers.

To use these estimates for preparation, let $f_i=(F(Z_\lambda))_{ij}$ and $p_i=|f_i|^2$. We seek proposal probabilities $q_i>0$ with $q_i\ge p_i/4$. This condition makes $f_i/(2\sqrt{q_i})$ a valid acceptance amplitude, and multiplying it by the proposal amplitude gives
\begin{equation}
 \sqrt{q_i}\,\frac{f_i}{2\sqrt{q_i}}=\frac{f_i}{2}.
 \label{eq:intervalacceptance}
\end{equation}
Thus all entries have the same successful normalisation, which permits one amplification round. We will establish a stronger lower bound that also keeps every $q_i$ away from zero at a controlled rate.

Add $|I|/(16k')$ to the estimated mass of each interval, and at each split choose a subinterval in proportion to its augmented estimate. With exact masses this would give probability $(16/17)p_i+1/(17k')$ to output index $i$ of true probability $p_i$. The added mass is consistent down the tree and keeps each denominator away from zero.

Let $h_0=\log k'$ be the depth. We must control the product of the conditional probabilities along all $h_0$ bit choices. At each split the numerator and denominator are both within a factor $1\pm\zeta$ of their exact augmented values. Thus the ratio of a computed branch probability to its exact augmented value lies between $(1-\zeta)/(1+\zeta)$ and its reciprocal. Choosing $\zeta\le1/[16\max(1,h_0)]$ keeps the accumulated relative change bounded, since
\begin{equation}
 \left(\frac{1-\zeta}{1+\zeta}\right)^{h_0}
 \ge(1-2\zeta)^{h_0}\ge1-2h_0\zeta\ge\frac78.
 \label{eq:intervalpathmassbound}
\end{equation}
The upper product is at most $8/7$. This is why the interval estimates need relative accuracy inversely proportional to the number of output bits.

We can also round the branch probabilities to binary fractions. Before rounding, either augmented subinterval has estimated mass at least $1/(16k')$, and the sum for the two is less than two. Round one probability to absolute error at most $1/[1024k'\max(1,h_0)]$ and use its complement for the other. The relative loss is at most $1/[32\max(1,h_0)]$ per split, giving a factor of at least $31/32$ along the path. When $h_0=0$ there is no split. In particular, the resulting proposal probability $q_i$ is at least half the ideal augmented probability,
\begin{equation}
 q_i\ge (8/17)p_i+1/(34k').
\end{equation}
In the ideal circuit the exact product of the stored binary branch probabilities defines $q_i$. To see the preparation explicitly, let $\rho_b$ be the stored conditional probability of choosing the next bit to be zero after the leading bits $b$. Controlled on those bits, we apply
\begin{equation}
 \ket b\ket0\longmapsto\ket b
 \left(\sqrt{\rho_b}\ket0+\sqrt{1-\rho_b}\ket1\right).
 \label{eq:intervalsplitrotation}
\end{equation}
The earlier bits are preserved. Repeating this operation for each output bit gives a preparation unitary $Q$ satisfying
\begin{equation}
 Q\ket0=\sum_i\sqrt{q_i}\ket i.
 \label{eq:intervalproposalstate}
\end{equation}
Indeed, each output amplitude is the product of the square roots of the stored conditional probabilities along its sequence of bit choices. We make no gate-count claim for this proposal preparation. We still need to combine it with a flagged acceptance rotation before applying amplification. To define the rotation for every draw of the signs, use $\max\{q_i,1/(34k')\}$ in the denominator of Eq.~\eqref{eq:intervalacceptance} in place of $q_i$ and clip the resulting amplitude radially to the disk of radius $3/4$. On the simultaneous success event neither change acts, since $q_i\ge1/(34k')$ and $|f_i|^2/(4q_i)\le17/32<9/16$. Thus the successful amplitude is $f_i/2$ on this event. Let $\mathcal A_{\rm int}$ denote the complete preparation: apply $Q$, compute the acceptance amplitude, rotate the flag and uncompute that arithmetic. For each preserved pair $(\lambda,j)$, its ideal action is
\begin{equation}
 \mathcal A_{\rm int}\ket0
 =\frac12\sum_i f_i\ket i\ket1\ket0_{\rm work}+v_{\rm fail}.
 \label{eq:intervalfullpreparation}
\end{equation}
Here $v_{\rm fail}$ has flag zero, and the other displayed work registers are the erased arithmetic registers. The column with entries $f_i$ has norm one, so the successful component has norm $1/2$. We apply the signed amplification round to $\mathcal A_{\rm int}$ and its inverse, with the success projection testing flag one. As in Appendix~\ref{sec:interval}, one round followed by the flag flip prepares the ideal column exactly with zero workspace. 

We now choose the arithmetic precision so that the preceding bounds on $q_i$ remain valid. The uniform mass $|I|/(16k')$ added to each nonempty interval is at least $1/(16k')$, which lets us convert an absolute arithmetic error into a relative error. We reserve half the relative-error allowance by using tolerance $\zeta/2$ in the random-projection estimate. We then store the projected arrays $G_IP_I A$ and $G_IP_I B$ and evaluate the squared norms in Eq.~\eqref{eq:prefix} accurately enough that each computed mass has additional absolute error at most $\zeta/(32k')$. Relative to the exact augmented mass, this arithmetic error is at most
\begin{equation}
 \frac{\zeta/(32k')}{1/(16k')}=\frac{\zeta}{2}.
 \label{eq:intervalarithmeticrelative}
\end{equation}
The two errors therefore give combined relative error at most $\zeta$. If roundoff produces a negative mass estimate, we replace it by zero before adding the uniform mass. Since the exact projected squared norm is nonnegative, this replacement cannot increase the arithmetic error and preserves the lower bound $1/(16k')$. Thus the earlier probability and rounding bounds continue to apply.

With these bounds in place, we fix the stored binary branch probabilities and analyse the ideal circuit defined by them. Their products specify exact numbers $q_i$, even though the interval estimates used to choose them were approximate. On the success event we use the same $q_i$ in the proposal amplitude $\sqrt{q_i}$ and the acceptance amplitude $f_i/(2\sqrt{q_i})$, so Eq.~\eqref{eq:intervalacceptance} still gives the successful amplitude $f_i/2$. Thus errors in the interval estimates change the proposal distribution, but the acceptance step corrects that change. It remains to bound the error in implementing the rotations of this ideal circuit.

There are $h_0=\log k'$ rotations that prepare successive output bits and one acceptance rotation. We implement each bit rotation with operator error at most $\eps/[C_{\rm int}\max\{1,h_0\}]$ and the acceptance rotation with error at most $\eps/C_{\rm int}$, including the error in computing its amplitude. One amplification round uses the preparation or its inverse three times. A factor-by-factor comparison therefore bounds the final error by
\begin{equation}
 3\left(h_0\frac{\eps}{C_{\rm int}\max\{1,h_0\}}+\frac{\eps}{C_{\rm int}}\right)
 \le\frac{6\eps}{C_{\rm int}},
 \label{eq:intervalrotationbudget}
\end{equation}
which is at most $\eps$ for a sufficiently large absolute constant $C_{\rm int}$. In the circuit we round the running product to $P$ fractional bits. Since each factor is in $[0,1]$, the error in $q_i$ is at most $h_0 2^{-P}$. With the lower cutoff $1/(34k')$, the mean value theorem and $|f_i|\le1$ bound the resulting amplitude error by $(34k')^{3/2}h_0 2^{-P}/4$. Radial clipping cannot increase this error. Together with the earlier lower bounds on the branch probabilities, these bounds ensure that arithmetic tolerances polynomial in $\eps$ and inverse polynomial in $k'$ suffice. Hence only logarithmically many additional precision bits are needed. The smooth flag unitary in Eq.~\eqref{eq:columnflagunitary} implements the acceptance rotation, including its phase. Finally, reversing the computations of the stored data erases their registers, since the labels controlling those computations are preserved. This establishes the precision requirement for the supplementary construction; its gate count remains outside the claim of Theorem~\ref{thm:columns}.

\subsection{Limitations of the structural assumptions}
We now return to the assumptions on the fixed feedback family. First, any approximation in the supplied factors must be included in the error analysis. Suppose they represent $D_0$ with $\norm{D_0}\le r_0<1$ and $\norm{D-D_0}\le\Delta$. For the same outer blocks and unitary $Z$, the resolvent identity gives
\begin{equation}
 \norm{BZ\bigl[(I-DZ)^{-1}-(I-D_0Z)^{-1}\bigr]C}
 \le\frac{\norm B\norm C\,\Delta}{(1-r)(1-r_0)}.
 \label{eq:fixedfamilyfactorbias}
\end{equation}
This transfer error must be included in the entry or final-state error allowance, both for the gate-bound construction and for the interval method. If the approximation also changes the success amplitude used for amplification, that change needs a perturbation bound as well.

The low-rank and fixed-family assumptions are separate restrictions. Contractivity alone does not imply low rank: if $D=rV_0$ with $V_0$ unitary, all singular values equal $r$, so an operator-norm approximation with error below $r$ must still have full rank. Furthermore, a small $D$ does not suppress the dependence on the phases. Swapping the eliminated coordinates with equally many retained coordinates gives $D=0$ but $F(Z)=I_{k-s}\oplus Z$, which transmits those phases without attenuation. These examples explain why the fixed-family gate bound does not by itself supply a gate bound for the general recursion.

Finally, the recursion cannot simply be replaced by one feedback step that eliminates almost all coordinates. If the eliminated dimension $e$ exceeds the retained dimension $k$, unitarity gives $D^\dagger D=I_e-B^\dagger B$. Since $B$ has only $k$ rows, its kernel has dimension at least $e-k$; on that kernel $D^\dagger D$ acts as the identity. Thus $D$ has norm one, and the contraction needed for the inverse and visit-tail estimates is unavailable.

\section{Householder synthesis and scalar feedback}\label{app:scalar}
\subsection{Householder synthesis with reusable workspace}

The recursive construction retains a phase register at each reduction. We now give a different tradeoff: we use $\mathcal{O}(N)$ queries, but return to the same work register after every operation, so the total qubit count is only $\mathcal{O}(n+p)$. The starting point is Householder QR, which factors an $N\times N$ unitary into $\mathcal{O}(N)$ reflections about known vectors and a diagonal unitary~\cite{higham,house}. The two-query preparation of Corollary~\ref{cor:state} lets us implement those reflections from their classically computed vectors.

\begin{proposition}[Synthesis with reusable workspace]\label{prop:householder}
Let $U$ be an $N\times N$ unitary, $N=2^n$, in the numerical input model of Appendix~\ref{app:model}, and let $0<\eps\le1/2$, $p=\lceil\log(1/\eps)\rceil$. For a sufficiently small absolute constant $c>0$, an entrywise input-error bound of at most $c\eps/N^2$ suffices for a deterministic compiler to construct one Boolean oracle and a target-independent quantum oracle circuit satisfying
\begin{subequations}\label{eq:houseguarantee}
\begin{align}
 \norm{\widetilde{\mathcal U}\mathcal J-\mathcal J U}&\le\eps,\\
 \mathcal Jx&:=x\otimes\ket0_{\rm work}.
\end{align}
\end{subequations}
Here $\widetilde{\mathcal U}$ denotes the full unitary implemented by the quantum circuit on its data and work registers.
The circuit uses $\mathcal{O}(N)$ Boolean queries and $\mathcal{O}(n+p)$ qubits, including the work and oracle registers. Classical compilation and evaluation cost at most $N^3\poly(n+p)$. The stored fixed-point QR values and the precision used for root bisection require $\mathcal{O}(n+p)$ bits. This bound concerns the stored values; an implementation that carries exact rational products during bisection can use wider intermediate bit strings.
\end{proposition}

The factorisation we seek has the form
\begin{equation}
 U\approx H_1H_2\cdots H_N V_0,
 \label{eq:housefactorpreview}
\end{equation}
where each $H_i$ is the exact reflection about a classically stored vector and $V_0$ is a diagonal unitary. Identity factors may be used when fewer than $N$ reflections are needed. On the quantum computer we apply the diagonal unitary first, then implement the reflection product using state preparation and its inverse. The analysis below bounds both the error in this classical factorisation and the error in its quantum implementation.

Two issues must be resolved to use QR in this way. First, an approximate reflection can leave a small amplitude in nonzero work states, so we must justify reusing those qubits. Second, finite-precision QR gives a triangular factor that is only approximately unitary. We will compare the numerical calculation with exact reflections about the vectors it actually stores, then show that its triangular remainder is close to a diagonal unitary.

\begin{proof}
We begin with the reflection used at one elimination step. For a nonzero normal vector $w$, the Householder reflection is
\begin{equation}
 I-\frac{2ww^\dagger}{\norm w^2}.
 \label{eq:housereflection}
\end{equation}
It reverses the component parallel to $w$ and fixes the orthogonal complement. This Hermitian reflection also works for complex columns if we choose the phase of the target appropriately. Let $x$ be the active part of the current pivot column, consisting of its pivot entry and all entries below it. We choose
\begin{equation}
 y:=-e^{i\arg x_1}\norm x\,e_1,
 \label{eq:housetarget}
\end{equation}
taking the phase to be one when $x_1=0$. Then $x^\dagger y$ is real and nonpositive, and the reflection with normal $x-y$ maps $x$ to $y$. Moreover,
\begin{equation}
 \norm{x-y}^2=2\norm x^2+2|x_1|\norm x\ge2\norm x^2.
 \label{eq:housecancellation}
\end{equation}
The sign choice therefore prevents cancellation in the normal vector. The reflection acts trivially on earlier rows, and the pivot phase remains in the triangular factor. A zero active column requires no reflection.

\paragraph{Reflection error on the reused workspace.}
For a normalised reflection vector $\ket v$, let $P_v$ prepare it with clean-workspace error at most $e_v$. Thus the normalised physical state $\ket{p_v}:=P_v\ket{0,0}$ is within $e_v$ of $\ket{v,0}$. We compute the joint zero test using separate clean ancillas, apply the phase and uncompute. This restores the ancillas exactly for every state of the data and preparation registers. Suppressing these ancillas, we implement the reflection by conjugating the reflection about the joint zero state:
\begin{equation}
 P_v(I-2\ket{0,0}\bra{0,0})P_v^\dagger
   =I-2\ket{p_v}\bra{p_v}.
 \label{eq:housephysicalreflection}
\end{equation}
The comparison is with the exact reflection about $\ket{v,0}$ on the full space of data and preparation registers. Subtracting the two projectors by changing first the ket and then the bra gives
\begin{equation}
 \mathopen{\pdfnorm{\big\|}}(I-2\ket{p_v}\bra{p_v})-(I-2\ket{v,0}\bra{v,0})\mathclose{\pdfnorm{\big\|}}
 \le4e_v.
 \label{eq:houseerror}
\end{equation}
This is an operator-norm bound on all inputs, including inputs with nonzero work. We may therefore replace the reflections one at a time in their product even when earlier approximation errors have populated such states. The ideal reflections preserve the zero-workspace subspace, and the total implementation error is at most $4\sum_v e_v$. With at most $N$ reflections, choosing $e_v\le\eps/(16N)$ assigns at most $\eps/4$ to this part of the construction.

\paragraph{The fixed-point QR update.}
We next specify the classical computation of the reflection vectors. Round real and imaginary parts to a grid of spacing $u=2^{-t}$. Accumulate dot products of stored fixed-point vectors exactly before each stated rounding. Write $M_{\rm QR}$ for the current computed matrix.

At a step with active column $x$, approximate $\norm x$ by rounding each $|x_i|^2$ nonnegatively to the grid, summing, and taking a square root to grid accuracy. Denote the result by $\nu$. For a nonzero pivot $z_{\rm piv}$, compute its phase components as
\begin{equation}
 \operatorname{sgn}(\omega)
       \sqrt{\frac{\omega^2}{|z_{\rm piv}|^2}},
 \qquad
 \omega\in\{\operatorname{Re}z_{\rm piv},\operatorname{Im}z_{\rm piv}\},
 \label{eq:housepivotphase}
\end{equation}
using the exact rational inside the square root and rounding only the root. Use phase one at a zero pivot. The resulting complex phase error is at most $\sqrt2u$, even when the pivot has magnitude of only one grid unit. Multiply this phase by $\nu$ and round to obtain $s_0$. Store
\begin{equation}
 v_*:=x+s_0e_1,
 \label{eq:housestoredvector}
\end{equation}
and set the active pivot column to $-s_0e_1$. For each later active column $b$, use the update
\begin{align}
 \widehat\beta&:=\operatorname{round}\!\left(\frac{2}{v_*^\dagger v_*}\right),\\
 c_b&:=\operatorname{round}(\widehat\beta\,v_*^\dagger b),\\
 b&\longleftarrow b-\operatorname{round}(c_bv_*).
 \label{eq:housecolumnupdate}
\end{align}
The coefficient $\widehat\beta$ is shared by all later columns. To define the algorithm on every input, a zero stored vector gives the identity and skips the division. We now show that this case does not occur in the accuracy regime used for the proposition.

\paragraph{Comparison with exact reflections about the stored vectors.}
Suppose $M_{\rm QR}$ is within $1/2$ in operator norm of a unitary. It is block upper triangular across the columns already eliminated. Its trailing diagonal block $D'$ is therefore invertible, and $(D')^{-1}$ is the corresponding diagonal block of $M_{\rm QR}^{-1}$. Consequently,
\begin{subequations}\label{eq:houseactivebounds}
\begin{align}
 \norm{(D')^{-1}}&\le2,\\
 \frac12\le\norm x&\le\frac32.
\end{align}
\end{subequations}
Every column of $M_{\rm QR}$ also has norm at most $3/2$. These bounds ensure that the active normal vector can be computed without a small-denominator instability.

The squared norm used to compute $\nu$ differs from $\norm x^2$ by at most $Nu$. Since $\norm x\ge1/2$, the identity
\begin{equation}
 |\sqrt a-\sqrt b|=\frac{|a-b|}{\sqrt a+\sqrt b},
 \qquad a,b\ge0,\quad a+b>0,
 \label{eq:housesqrt}
\end{equation}
gives $|\nu-\norm x|=\mathcal{O}(Nu)$, including the final root rounding. Hence $v_*$ differs from the cancellation-free vector $x-y$ by $\mathcal{O}(Nu)$. Equation~\eqref{eq:housecancellation} then gives
\begin{equation}
 \frac14\le\norm{v_*}\le4
 \label{eq:housenormalbounds}
\end{equation}
when $Nu$ is sufficiently small. Their normalised directions, and therefore their reflections, differ by $\mathcal{O}(Nu)$.

For the accumulated error we use the exact reflection about $v_*$ as the comparison operation. The pivot column stored as $-s_0e_1$ is within $\mathcal{O}(Nu)$ of this reflection applied to $x$. In a later column, $|v_*^\dagger b|\le6$, so rounding $\widehat\beta$ and $c_b$ changes its update coefficient by $\mathcal{O}(u)$. Each coordinate of the resulting update is within $\mathcal{O}(u)$ of the exact reflection. Earlier columns have zero active entries and remain unchanged. Taking the Frobenius norm of these residuals bounds the operator error of a whole elimination step by $\mathcal{O}(Nu)$.

Let $H_1,\ldots,H_N$ be the exact reflections about the stored vectors, in the order in which the steps apply them, padding by the identity if necessary. The inverse of the elimination product is
\begin{equation}
 Q_{\rm H}:=H_1\cdots H_N.
 \label{eq:housecomparisonproduct}
\end{equation}
Because every comparison factor is unitary, telescoping the first $k$ step residuals costs at most $c_{\rm QR}kNu$ for an absolute constant $c_{\rm QR}$. If the initial grid matrix is within $1/4$ of $U$ and $c_{\rm QR}N^2u\le1/4$, each successive $M_{\rm QR}$ stays within $1/2$ of a unitary. This proves, by induction, the hypothesis used for the local bounds above. At termination the stored upper-triangular matrix $R$ satisfies
\begin{subequations}\label{eq:houseQRerror}
\begin{align}
 Q_{\rm H}R&=U+\Delta U,\\
 \norm{\Delta U}&\le
   \text{initial operator error}+c_{\rm QR}N^2u.
\end{align}
\end{subequations}

This calculation uses $\mathcal{O}(N^3)$ scalar arithmetic operations. Matrix entries and rounded reflection coefficients remain bounded by constants. Before rounding, exact products, sums and rational ratios have $\mathcal{O}(t+\log N)$ bits: each inner product has a common power-of-two denominator, and even the ratios for a smallest nonzero pivot have numerators and denominators of this size. Thus each operation takes $\poly(t+\log N)$ bit operations.

\paragraph{The triangular remainder.}
For an exact unitary, an upper-triangular remainder would already be diagonal. We need a quantitative version for the computed $R$. Equation~\eqref{eq:houseQRerror} gives
\begin{subequations}\label{eq:housenearunitarity}
\begin{align}
 R^\dagger R&=I+E_{\rm QR},\\
 e_{\rm QR}:=\norm{E_{\rm QR}}&\le2\norm{\Delta U}+\norm{\Delta U}^2.
\end{align}
\end{subequations}
When $e_{\rm QR}\le1/2$, the least singular value of $R$ is at least $1/\sqrt2$. Multiplying $R^\dagger R-I=E_{\rm QR}$ by $R^{-\dagger}:=(R^\dagger)^{-1}$ gives
\begin{equation}
 \norm{R-R^{-\dagger}}=\norm{R^{-\dagger}E_{\rm QR}}
       \le\sqrt2e_{\rm QR}.
 \label{eq:housetri}
\end{equation}
Now $R^{-\dagger}$ is lower triangular. Each strictly upper entry of $R$ is therefore an entry of the difference in Eq.~\eqref{eq:housetri}, and has magnitude at most $\sqrt2e_{\rm QR}$. On the diagonal, let $\lambda_i:=|R_{ii}|>0$. The same estimate bounds $|\lambda_i-1/\lambda_i|$, and hence $|\lambda_i-1|$, by $\sqrt2e_{\rm QR}$.

Define the diagonal unitary $V_0$ to have entries $R_{ii}/\lambda_i$. Every entry of $R-V_0$ has magnitude at most $\sqrt2e_{\rm QR}$, so its Frobenius norm is at most $\sqrt2N e_{\rm QR}$. We obtain
\begin{equation}
 \norm{Q_{\rm H}V_0-U}
 \le\sqrt2N e_{\rm QR}+\norm{\Delta U}.
 \label{eq:housediagonalerror}
\end{equation}
This extra factor of $N$ explains the required QR precision. Taking the initial entrywise error at most $c\eps/N^2$ and the rounding grid $u\le c\eps/N^3$, with a sufficiently small absolute $c$, makes Eq.~\eqref{eq:housediagonalerror} at most $\eps/4$ and also enforces the preceding induction assumptions. Initial rounding is included in this allocation. Both the input precision and $t$ are $\mathcal{O}(n+p)$.

\paragraph{Implementation and total error.}
We apply $V_0$ by loading the bits of its phase angle with one Boolean query, rotating by that angle and erasing the bits with a second query. The implementation preserves the data index, and we allocate clean-input error $\eps/4$ to this diagonal operation, including angle rounding and gate synthesis. It is applied first, followed by the reflections implementing $Q_{\rm H}$. Each reflection uses one two-query preparation and its inverse. Their full-space estimates in Eq.~\eqref{eq:houseerror} allow the same work registers to be reused throughout.

Let $e_{\rm diag}$ denote the diagonal operation's clean-input error. Comparing the complete physical circuit with $Q_{\rm H}V_0$ on the embedded input gives
\begin{equation}
 \norm{\widetilde{\mathcal U}\mathcal J-\mathcal J U}
 \le4\sum_v e_v+\norm{Q_{\rm H}V_0-U}+e_{\rm diag}
 \le\frac{3\eps}{4}\le\eps.
 \label{eq:housetotalerror}
\end{equation}
The first term remains valid on residual nonzero-work components because it compares the reflections on the whole physical space. This is the reason no fresh workspace is needed after each reflection.

Include the reflection-step index in both lookup types used by the reflection's preparation and inverse preparation and reserve a distinct type for the diagonal phase. All lookups then use one Boolean oracle. Store the interval endpoints and binary phase encodings for the normalised stored directions once. Their construction and total size cost $\mathcal{O}(N^2\poly(n+p))$ in addition to QR. The stored-vector norms and diagonal moduli are bounded away from zero, so computing their directions and phases does not increase the asymptotic precision. Scanning these tables on a supplied input fits within the stated classical bound. The $\mathcal{O}(N)$ preparations and inverse preparations use $\mathcal{O}(N)$ queries in total. Their reused work and oracle input registers require $\mathcal{O}(n+p)$ qubits, while QR and table construction take $N^3\poly(n+p)$ bit operations. This proves the proposition.
\end{proof}

\subsection{Exact reduction by one coordinate}\label{sec:scalarfactor}

When only one coordinate is eliminated, feedback gives an exact local factorisation. We derive it to identify the two-dimensional operation that restores the eliminated coordinate. The cubic classical bound of Proposition~\ref{prop:householder} uses stable QR and does not depend on the stability of iterating this scalar factorisation.

Write $V=\begin{pmatrix}A&B\\C&D\end{pmatrix}$, with scalar lower-right block $D$. A retained input $u_{\rm keep}$ and eliminated output $v_{\rm elim}$ obey
\begin{align}
 V\binom{u_{\rm keep}}{zv_{\rm elim}}
 &=\binom{Au_{\rm keep}+Bzv_{\rm elim}}{v_{\rm elim}},
 \label{eq:scalarpreview}\\
 v_{\rm elim}&=Cu_{\rm keep}+Dzv_{\rm elim}.
\end{align}
For $|D|<1$ and $|z|=1$, solving the second equation gives the retained unitary
\begin{equation}
 F(z)=A+Bz(1-Dz)^{-1}C=A+BzC+BzDzC+\cdots.
 \label{eq:scalarseries}
\end{equation}
The scalar phase counts visits to the single eliminated coordinate, as the diagonal phases did in Appendix~\ref{sec:feedback}. We will use one choice of $z$ and determine what remains of $V$ after undoing $F(z)$ on the retained outputs.

At dimension $d\ge2$, let $\Pi$ permute an entry of smallest magnitude in the last column to the bottom, and call this entry $d_1$. For the rest of this subsection $V$ denotes the permuted matrix $\Pi V_{\rm orig}$, and $A,B,C,D$ denote its blocks. Since that column has norm one, $|d_1|\le1/\sqrt d$. Choose $z\in\{-1,1\}$ with $\operatorname{Re}(zd_1)\le0$, giving $|1-zd_1|\ge1$. Thus the feedback denominator is bounded away from zero. With $D=d_1$, define the coupling magnitude $\tau$ and its unit direction $\xi$ by
\begin{align}
 \tau&:=\sqrt{1-|d_1|^2},\\
 \xi&:=C^\dagger/\tau.
\end{align}
Unitarity gives $CC^\dagger=\tau^2$, so $\xi$ is a unit vector in the retained space.

Put $F:=F(z)$ and examine the residual unitary
\begin{equation}
 G_\xi:=(F^\dagger\oplus1)V.
 \label{eq:scalarresidual}
\end{equation}
If a retained vector $\psi_\perp$ is orthogonal to $\xi$, then $C\psi_\perp=0$. The feedback correction vanishes on it, so $F\psi_\perp=A\psi_\perp$. Consequently
\begin{equation}
 G_\xi(\psi_\perp\oplus0)
   =F^\dagger A\psi_\perp\oplus C\psi_\perp
   =\psi_\perp\oplus0.
 \label{eq:scalarfixedspace}
\end{equation}
We have therefore identified the only space on which a nontrivial operation remains: the span of $\xi$ and the last coordinate. This determines the form of the factor we seek.

To compute its two-dimensional matrix, first use $A^\dagger B=-C^\dagger d_1$ and $B^\dagger B=\tau^2$ to obtain
\begin{subequations}\label{eq:scalarcouplingphase}
\begin{align}
 F^\dagger B
 &=C^\dagger\left(-d_1+\frac{\overline z\,\tau^2}
                              {1-\overline z\,\overline{d_1}}\right)
 =\zeta C^\dagger,\\
 \zeta&:=\frac{1-zd_1}{z-\overline{d_1}}.
\end{align}
\end{subequations}
The numerator and denominator defining $\zeta$ have equal magnitude, so $|\zeta|=1$. Since $F^\dagger F=I$, we also have
\begin{equation}
 F^\dagger A=I-\frac{\zeta z}{1-zd_1}C^\dagger C.
 \label{eq:scalarretainedblock}
\end{equation}
On $\xi$, the matrix $C^\dagger C$ has eigenvalue $\tau^2$, and substitution gives eigenvalue $-\zeta\overline{d_1}$ for $F^\dagger A$. The lower row of $G_\xi$ is $(C,d_1)$, with $C\xi=\tau$. In the ordered basis $(\xi,e_{\rm last})$ its remaining block is therefore
\begin{equation}
 \begin{pmatrix}
  -\zeta\overline{d_1}&\zeta\tau\\
  \tau&d_1
 \end{pmatrix}.
 \label{eq:scalar2dblock}
\end{equation}
Together with Eq.~\eqref{eq:scalarfixedspace}, this derives the exact factorisation
\begin{equation}
 V=(F\oplus1)G_\xi.
 \label{eq:scalarfactorisation}
\end{equation}

The circuit follows from the same two-dimensional decomposition. Embed retained coordinates with flag zero and the last coordinate as $\ket1\ket0$. Let $P_\xi$ be a unitary preparation with $P_\xi\ket0=\ket{\xi}$ on the padded retained-index register, where $\ket{\xi}$ is the normalised state representing $\xi$. For an arbitrary vector $\psi_\perp+a\xi+b e_{\rm last}$ with $\psi_\perp\perp\xi$, the encoded input is
\begin{equation}
 \ket0\otimes\psi_\perp
   +a\ket0\ket{\xi}+b\ket1\ket0.
 \label{eq:scalarencodedinput}
\end{equation}
Apply $P_\xi^\dagger$ on flag zero. The last two terms now share data index zero, while $P_\xi^\dagger\psi_\perp$ has no component there. Apply Eq.~\eqref{eq:scalar2dblock} to the flag only at zero data index, then restore $P_\xi$ on flag zero. The resulting map is
\begin{equation}
 \psi_\perp+a\xi+b e_{\rm last}
 \longmapsto
 \psi_\perp+(-\zeta\overline{d_1}a+\zeta\tau b)\xi
              +(\tau a+d_1b)e_{\rm last}.
 \label{eq:scalarcircuitaction}
\end{equation}
This is exactly $G_\xi$. Applying $F\oplus1$ and then $\Pi^{-1}$ recovers $V_{\rm orig}$. On the orthogonal retained component, unpreparation and preparation cancel because the intermediate two-dimensional gate never acts on it. The unitary extension of $P_\xi$ handles unused binary labels, so the prescription also works when $d-1$ is not a power of two.

\section{Resource bounds for deterministic synthesis}\label{app:refined}

We now complete the proof of Theorem~\ref{thm:refined}. Appendix~\ref{sec:assembly} established the error bound and the linear query count. The remaining quantum cost depends on two implementation choices. We distribute the visit information among short phase registers so that their Fourier transforms are cheap. We also supply the coefficients of each rotation directly, which lets us implement it with a gate count linear in the precision.

Having counted the quantum resources, we turn to the cost of constructing the oracle. The one-pass scan of Appendix~\ref{sec:rows} and a single matrix factorisation at each depth give cubic dependence on the dimension. We account separately for the Boolean gates and the work needed to generate and read their explicit list.

\subsection{A phase grid with shorter Fourier transforms}\label{subsec:binary-grid}

The power-sum construction in Appendix~\ref{sec:phasegrid} uses $L+1$ registers of equal length. The classical decoder there is simple, but the quantum circuit must Fourier transform every register. We now use many one-qubit registers and progressively fewer long ones. We retain the same two properties required for synthesis: a separate common phase distinguishes the visit counts through $2L$, and the other coordinates identify the multiset of visits whenever the count is at most $L$. The construction is particularly useful for elementary gate counts, because a one-qubit Fourier transform is a Hadamard.

Let $m=\max(1,n)$ and assign distinct nonzero elements $\alpha_i$ of the finite field $\mathbb F_{2^m}$ to the $s$ eliminated coordinates. We represent a field element by the $m$ binary coefficients of a polynomial of degree below $m$, with multiplication reduced modulo a fixed irreducible polynomial of degree $m$. In this representation, field addition is bitwise XOR. The irreducible polynomial has no nonconstant factors of smaller degree, which ensures that every nonzero represented element has an inverse. Appendix~\ref{subsec:cubic-bits} constructs this polynomial as part of the classical setup. For instance, use the binary expansion of $i\in\{1,\ldots,s\}$ for $\alpha_i$; these labels are distinct and nonzero because $s<2^m$. Write $[a]_h\in\{0,1\}$ for bit $h$ of a field element. For $1\le u\le L$, let
\begin{subequations}\label{eq:visitbinarywidths}
\begin{align}
 e_u&:=1+\lfloor\log(L/u)\rfloor,\\
 e_*&:=\lceil\log(2L+1)\rceil.
\end{align}
\end{subequations}
Use one cyclic register of modulus $2^{e_*}$ to count visits and $m$ cyclic registers of modulus $2^{e_u}$ for each $u$. In the signed degree test of Appendix~\ref{sec:encoder} we therefore reduce $-w_0$ or $w_0$ modulo $2^{e_*}$ in place of $M$. The frequency $\nu_i$ has first coordinate one; its coordinate $(u,h)$ is the integer $[\alpha_i^{2u-1}]_h$, viewed modulo $2^{e_u}$. In the corresponding character we sum the phase fractions for the individual registers:
\begin{equation}
 \chi_{\nu_i}(z)=\exp\!\left(2\pi i\left[\frac{z_0}{2^{e_*}}+
    \sum_{u=1}^L\sum_{h=1}^m
    \frac{[\alpha_i^{2u-1}]_h\,z_{u,h}}{2^{e_u}}\right]\right).
 \label{eq:visitbinarychar}
\end{equation}
In particular the quantum circuit needs only the register lengths. The field polynomial and the field arithmetic are used by the classical evaluator, not by the quantum Fourier circuit.

To see why we choose these lengths, let $c_i$ be the number of visits to $i$, with $\sum_i c_i\le L$. The least significant bit of $c_i$ tells us whether $i$ was visited an odd number of times. At most $L$ labels have that bit set. After we know those bits, at most $\lfloor L/2\rfloor$ labels can have their next bit set; at the following bit the bound is $\lfloor L/4\rfloor$. We use fewer field powers at each step, but retain one more bit of each integer sum that we still need. As an example, two visits to a single coordinate give zero in all parity checks for the low bit. They do not disappear from the register: its next bit contains the checks identifying the coordinate that was visited twice.

More precisely, first negate the frequency in each cyclic coordinate if the phases are conjugated. At step $j$, suppose the decoder knows $d_i=c_i\bmod 2^j$; initially all $d_i=0$. Put $t=\min(s,\lfloor L/2^j\rfloor)$ and write $\mathcal I_j$ for the set of labels whose multiplicities have bit $j$ set. For each $u\le t$ we have $e_u\ge j+1$. In coordinate $(u,h)$ subtract $\sum_i d_i[\alpha_i^{2u-1}]_h$ from the observed sum and reduce modulo $2^{j+1}$. At a valid frequency this is zero or $2^j$. Dividing by $2^j$ leaves the parity contributed by the labels in $\mathcal I_j$. The $m$ parities therefore give the following field sums:
\begin{align}
 S_{2u-1}&=\sum_{i\in \mathcal I_j}\alpha_i^{2u-1}, &&1\le u\le t,\label{eq:visitbinaryodds}\\
 S_{2u}&=S_u^2, &&1\le u\le t .\label{eq:visitbinaryevens}
\end{align}
The second identity uses characteristic two, so $(a+b)^2=a^2+b^2$ in this field. It supplies all missing even powers in increasing order.

We recover the labels in $\mathcal I_j$ by constructing a polynomial whose roots are exactly those labels. First we need its degree, $\varrho=|\mathcal I_j|\le t$. Form the $t$-by-$t$ matrix with entries $S_{a+b+1}$ for $0\le a,b<t$. It factors as $V\,\diag(\alpha_i:i\in\mathcal I_j)\,V^{\mathsf T}$, where $V_{a,i}=\alpha_i^a$, so its rank is at most $\varrho$. The first $\varrho$ rows of $V$ form an invertible Vandermonde matrix because the labels are distinct. Since they are also nonzero, the leading $\varrho$-by-$\varrho$ submatrix of the product is invertible. Computing the rank therefore determines $\varrho$.

For $\varrho>0$, the coefficients of the required monic polynomial are obtained by solving the leading system
\begin{equation}
 \sum_{b=0}^{\varrho-1} S_{a+b+1} f_b=-S_{a+\varrho+1},\qquad 0\le a<\varrho .
 \label{eq:visitbinarylocator}
\end{equation}
The monic polynomial $X^\varrho+\sum_{b<\varrho}f_bX^b$ is exactly $\prod_{i\in \mathcal I_j}(X-\alpha_i)$: the coefficients of this product solve Eq.~\eqref{eq:visitbinarylocator}, and the solution is unique. For $\varrho=0$ take the polynomial to be one. Testing the known labels for roots recovers $\mathcal I_j$. Add $2^j$ to $d_i$ for each recovered label and proceed to the next bit. Finally check the total degree $\sum_i d_i$ against the stored visit count and recompute every frequency coordinate. When the retained label $a$ and stored visit count are both in range, failed validation gives the retained basis vector $\ket a$ as in Appendix~\ref{sec:encoder}. This includes the case of a singular leading system at the computed rank. If either the retained label or the stored visit count is out of range, both erasure lookups return a string of zeros. Every valid multiset passes at its own frequency and visit count, and two valid multisets with the same frequency must coincide by the bitwise reconstruction. The decoder supplies the distinct labels and dummy positions used for the erasing state in Appendix~\ref{sec:encoder}; it does not erase a repeated visit twice.

The common phase has order $2^{e_*}>2L$. Equation~\eqref{eq:degreeorthogonality} still holds because it compares degrees of the same sign through $2L$; the larger modulus chosen for the equal-length grid is not needed here. No multiset decoding is required above $L$. The other facts used in the encoder and its error proof are multiplication and orthogonality of the characters. They hold for this direct product of cyclic groups just as they do for Eq.~\eqref{eq:appendixphaseset}.

Counting how many of the $e_u$ exceed $j$ gives
\begin{align}
 \sum_{u=1}^L e_u&=\sum_{j\ge0}\lfloor L/2^j\rfloor<2L,\label{eq:visitbinarylinear}\\
 \sum_{u=1}^L e_u^2&=\sum_{j\ge0}(2j+1)\lfloor L/2^j\rfloor<6L.\label{eq:visitbinaryquadratic}
\end{align}
There are $m$ copies of each length and one degree register. Thus the number $K'=e_*+m\sum_u e_u$ of phase qubits and the sum $e_*^2+m\sum_u e_u^2$ of the squared register lengths are both $\mathcal{O}((n+1)L)$. The second bound is the one that saves gates.

\subsection{Elementary gates for the shorter-register construction}\label{subsec:binary-gates}

We use two elementary operations: a coherent rotation specified by two signed classical coefficients, and a Fourier phase supplied by modular addition into a shared reference register. We describe the rotation first because we also use it to prepare the reference register.

\paragraph{A rotation specified by two coefficients.}
Write the desired rotation as $U_{\rm rot}=c_{\rm rot}I-is_{\rm rot}P$, where $P=\sigma_y$ or $\sigma_z$ and $c_{\rm rot},s_{\rm rot}$ are its real cosine and sine coefficients. For $R_\mu(\theta)$ these are $\cos(\theta/2)$ and $\sin(\theta/2)$, respectively. We can also apply a scalar phase $c_{\rm rot}+is_{\rm rot}$ by taking $P=I$ and reversing the sign of $s_{\rm rot}$. When the coefficient registers are in superposition, the circuit must apply the corresponding rotation on each branch with the correct relative phase. Instead of an angle, store signed dyadics $\widehat c_{\rm rot},\widehat s_{\rm rot}$ with $b_{\rm rot}$ fractional bits, errors at most $2^{-b_{\rm rot}}$ and magnitudes at most one. The integer magnitudes $2^{b_{\rm rot}}|\widehat c_{\rm rot}|,2^{b_{\rm rot}}|\widehat s_{\rm rot}|$ include the endpoint $2^{b_{\rm rot}}$. For the interval flag, the coefficients are obtained directly from Eq.~\eqref{eq:intervalflagangle} by square roots; for the phase of a nonzero dyadic amplitude they are its real and imaginary parts divided by its modulus. Both lookups for an interval use the same bit string.

Prepare a uniform superposition of a branch bit and a $b_{\rm rot}$-bit integer. In branch zero apply the sign of $\widehat c_{\rm rot}$; in branch one apply $-iP$ times the sign of $\widehat s_{\rm rot}$. Compare the integer with $2^{b_{\rm rot}}|\widehat c_{\rm rot}|$ in branch zero and with $2^{b_{\rm rot}}|\widehat s_{\rm rot}|$ in branch one, and flip a failure bit when it is greater than or equal to that threshold. We take the sign of a zero coefficient to be $+1$, since the comparison always marks that branch as a failure. Undo the Hadamards that prepared the uniform superposition. If $V$ denotes this unitary and $J_0$ appends zero workspace, its zero-to-zero block is the average of the two signed contributions:
\begin{equation}
 B_{\rm rot}=J_0^\dagger VJ_0=(\widehat c_{\rm rot} I-i\widehat s_{\rm rot} P)/2 .
 \label{eq:visitbinaryrotationblock}
\end{equation}
Set $P_0=J_0J_0^\dagger$. One amplification round $W_{\rm rot}=-V(I-2P_0)V^\dagger(I-2P_0)V$ obeys
\begin{equation}
 W_{\rm rot}J_0=VJ_0(I-4B_{\rm rot}^\dagger B_{\rm rot})+2J_0B_{\rm rot} .
 \label{eq:visitbinaryrotationamp}
\end{equation}
If $\delta=\norm{B_{\rm rot}-U_{\rm rot}/2}$, then $\norm{I-4B_{\rm rot}^\dagger B_{\rm rot}}\le4(\norm{B_{\rm rot}}+1/2)\delta\le6\delta$. Hence $\norm{W_{\rm rot}J_0-J_0U_{\rm rot}}\le8\delta\le8\times 2^{-b_{\rm rot}}$. This bounds even the amplitude left in the failure and other work qubits. Unitarity gives the same clean-input bound for $W_{\rm rot}^\dagger$ compared with $U_{\rm rot}^\dagger$. The largest branch error bounds the error on any coherent superposition of the preserved coefficient registers.

Comparison and reflection about zero on $b_{\rm rot}+\mathcal{O}(1)$ bits use $\mathcal{O}(b_{\rm rot})$ elementary gates and qubits. The signs, selected Pauli and branch phase are exactly implementable in the stated finite gate set. To condition the operation on an additional bit, control the entire sequence, including its overall minus sign; on the inactive branch the operation must be the identity. Controlled Hadamards can be implemented by Eq.~\eqref{eq:controlledhadamard}, and a controlled $T$ is implemented by applying $T$ to a computed AND and erasing that AND. These controls change the count by only a constant factor.

\paragraph{Fourier phase from a reusable register.}
Let $E=e_*$ and prepare the state
\begin{equation}
 \ket{g_E}=2^{-E/2}\sum_{x=0}^{2^E-1}e^{-2\pi i x/2^E}\ket{x}.
 \label{eq:visitbinarygradient}
\end{equation}
Adding $a$ modulo $2^E$ to the reference register leaves $\ket{g_E}$
unchanged and gives the branch on which the addition is performed a phase
$e^{2\pi i a/2^E}$ by phase kickback~\cite{cleveQuantumAlgorithmsRevisited}.
Nam, Su and Maslov~\cite{nsmqft} use such a shared reference state in
their approximate quantum Fourier transform. Here we implement the
controlled additions with reversible ripple-carry adders~\cite{cuccaro}
without measurements.
In an $e$-qubit binary Fourier transform, consider the controlled phases attached to one Hadamard. Their angles add to $2\pi$ times a binary fraction determined by the other bits, conditional on the Hadamard's output bit. Apply that phase with one controlled modular addition of the fraction's $e$-bit numerator into the most significant $e$ bits of $\ket{g_E}$. This shifts the full register by a multiple of $2^{E-e}$ and requires no gates on its other bits. It takes $\mathcal{O}(e)$ gates, with the input addend preserved and carries uncomputed. Repeating this for each Hadamard, and reversing the bit order, costs $\mathcal{O}(e^2)$ gates; reversing the circuit gives the inverse transform. The one-qubit transforms are just Hadamards. Equation~\eqref{eq:visitbinaryquadratic} now gives $\mathcal{O}((n+1)L)$ elementary gates for the entire product transform on an ideal reference state.

The reference state factors into $E$ single-qubit states, each a Hadamard followed by a known phase on its $\ket1$ component. We use the preceding rotation circuit for these phases and undo the preparation after the final use. If preparation has clean-input error $\gamma$, replacing its output by $\ket{g_E}$ with zero preparation workspace costs at most $\gamma$ in vector norm. The ideal reference is an eigenstate of every addition and its inverse. Hence the forward and inverse transforms preserve the subspace with reference $\ket{g_E}$ even for superposed inputs. The local reflections in Eq.~\eqref{eq:encoderamplificationcircuit} leave the reference and its preparation workspace untouched. Undoing its preparation costs at most a further $\gamma$. Thus its preparation error is paid twice in one use of the complete circuit, independently of how many transforms are made. In the final-amplification variant, which calls the complete circuit or its inverse three times, the reference contributes at most $2\gamma$ if the final reflections also leave the live reference and its preparation workspace untouched, or $6\gamma$ if each call prepares and unprepares its own reference.

We also reuse the work qubits of the coefficient rotations \emph{within each interval preparation}. To bound the resulting error, fix an occupied interval and first consider the ideal rotations. Each leaves these qubits at zero, so including them in the reflection about zero has the same effect as testing only the other work qubits. Now replace the ideal rotations by their finite implementations, starting with the last rotation in this preparation. Each replacement acts on an input with the rotation workspace still zero. The subsequent gates are unitary and hence preserve the norm of the error just introduced.

The offset circuit in Appendix~\ref{sec:interval} uses the flag rotation or its inverse three times, and the interval phase requires one more rotation. By Eq.~\eqref{eq:visitbinaryrotationamp} and the bound following it, the contribution of these four replacements to the preparation error is at most
\begin{equation}
 (3+1)\times 8\times 2^{-b_{\rm rot}}=32\times 2^{-b_{\rm rot}} .
 \label{eq:interval-coefficient-error}
\end{equation}
The interval labels are preserved, so the same bound holds in superposition. We include the rotation qubits in the separate work registers for column preparation and index erasure. For erasure we then take the adjoint of the preparation estimate, exactly as in Eq.~\eqref{eq:rowfunctionalaccuracy}. This bounds the selected block used in the amplification argument even when the saved index is entangled with the other registers.

\paragraph{Oracle input registers and total resources.}
An oracle lookup depends on the earlier phase values at its recursion depth. Copying every earlier phase to an oracle input buffer at every call would add a second factor proportional to the number of levels. Instead, we use the retained phase qubits directly as the history part of the oracle input register. The bits specifying the depth and lookup type tell the evaluator which earlier phase registers to read. It ignores the phase registers for later levels at every call, including when the synthesis circuit is reversed and those later registers need not be zero. Since the XOR oracle leaves all oracle input bits unchanged, this implements the required controlled action on the entire Hilbert space. The local mask, label and any local phase copy cost at most $\mathcal{O}(K'+b)$ gates per call, with $b=n+p+1$. The local amplification reflections test their own valid-index and zero-work conditions, leaving the workspace of later recursion depths alone as permitted by Eq.~\eqref{eq:recursiveblock}. The optional final reflections test the remaining workspace only a constant number of times, excluding any reference and preparation workspace retained across the three calls.

There are $\mathcal{O}(J+1)$ uses of the interval and terminal rotations, including inverses and the optional final three-call amplification. Choose
\begin{equation}
 b_{\rm rot}=p+\lceil\log(C(J+E+2))\rceil+C
 \label{eq:visitbinaryprecision}
\end{equation}
with a sufficiently large absolute constant $C$. With this choice, Eq.~\eqref{eq:interval-coefficient-error} fits within the local preparation tolerances of Appendices~\ref{sec:encoder} and~\ref{sec:assembly}. The terminal circuit uses only a constant number of rotations and amplification rounds, so its error can be accommodated by the same choice of $C$. We also reserve a fixed fraction of $2^{-p}$ for preparing and unpreparing the shared reference. The reference contributes two such errors when retained across all calls, or six when prepared and unprepared separately for each of the three calls to the complete circuit or its inverse. Applying the synthesis recursion with the remaining error allowance gives the same guarantees for the channel on the data register or the joint output with work registers returned close to zero: an isometry error $\xi$ adds at most $2\xi$ to the channel error, also on input entangled with a reference. This counts the reference register and rotation work qubits in the returned workspace. Since $b_{\rm rot}=\mathcal{O}(b)$, the separate rotation registers require only $\mathcal{O}(b)$ qubits per level. No oracle call is required to prepare the reference, and the binary coefficient data require exactly the same number of parity queries as the binary angle encodings.

The remaining local operations have linear cost in their register lengths: besides additions and comparisons they are swaps, masks and zero tests. In particular, for an interval length $d_x>0$, Hadamard number $h$ (numbering from zero) is enabled when $d_x>2^h$. Computing, for each position, the OR of that bit of $d_x-1$ and all more significant bits, then uncomputing these tests, costs linear work; use a separate test to disable the operation for $d_x=0$. Thus the total elementary gate count $G_{\rm elem}$ outside the oracle and the total number $W_{\rm tot}$ of qubits, including the oracle registers, satisfy
\begin{align}
 G_{\rm elem}&=\mathcal{O}\!\left((J+1)((n+1)L+b+b_{\rm rot})+b_{\rm rot}\log(L+1)\right),\label{eq:visitbinarygates}\\
 W_{\rm tot}&=\mathcal{O}\!\left((J+1)((n+1)L+b)+b_{\rm rot}\right).\label{eq:visitbinaryqubits}
\end{align}
All loop bounds, qubit assignments, phases of the shared reference state and target-independent attenuation constants are computable in polynomial time in $n+p$; only the contents of the oracle depend on $U$. To express Eqs.~\eqref{eq:visitbinarygates} and~\eqref{eq:visitbinaryqubits} in the variables of Table~\ref{tab:general}, define
\begin{equation}
 \lambda:=1+p+\lceil\log(n+2)\rceil.
 \label{eq:accuracy-parameter}
\end{equation}
Then $J=\mathcal{O}(n)$, $L,b_{\rm rot}=\mathcal{O}(\lambda)$, and $b=\mathcal{O}(n\lambda)$, where $b=n+p+1$ as in Eq.~\eqref{eq:refined-count-parameters}. The total qubit count is therefore $\mathcal{O}(n^2\lambda)$. The gate count has the additional term $\mathcal{O}(\lambda\log(\lambda+1))$ for preparing and unpreparing the shared phase reference. Since $\lambda=\Theta(\log(n/\eps))$, these give the arbitrary-accuracy bounds in the table. At fixed accuracy both reduce to $\mathcal{O}(n^2\log(n+1))$, and Eqs.~\eqref{eq:querydepth}--\eqref{eq:querytotal} give $\mathcal{O}(n)$ Boolean queries for every accuracy. 

The same coefficient-controlled rotation also applies to the Householder construction of Proposition~\ref{prop:householder}, which needs no phase grid. Both lookups return signed sine and cosine coefficients instead of binary angles, giving interval register lengths and coefficient precision $\mathcal{O}(n+p+1)$ at error $\mathcal{O}(\eps/N)$ per reflection; the comparators, coefficient-driven rotations and zero reflection therefore use $\mathcal{O}(n+p+1)$ gates per reflection. For the diagonal $V_0$, two lookups load and erase the real and imaginary parts of the relevant diagonal entry. Between them we apply the scalar phase rotation above with $P=I$, again using $\mathcal{O}(n+p+1)$ gates. For this coefficient-based variant the totals are $\mathcal{O}(N(n+p+1))$ elementary gates, $\mathcal{O}(n+p+1)$ qubits and $\mathcal{O}(N)$ queries. The binary-angle circuit of Proposition~\ref{prop:householder} instead incurs an additional factor from the length of the single-qubit rotation sequences.

\subsection{Bit cost of the deterministic cubic compiler}\label{subsec:cubic-bits}

We now count the classical cost of supplying one and the same Boolean function on all the oracle inputs used by the quantum circuit. Let $b=1+n+p$ and let $L$ be the truncation degree used in the recursion. We count bounded-fan-in Boolean gates, allowing a computed bit to supply several later gates. The supplied matrix is a table of fixed-point numbers with the input-error promise of Appendix~\ref{sec:inputprecision}. For the construction with the binary phase registers, the bound we shall obtain, including the work to compute the constants determined by $n,p$, is
\begin{equation}
 S=\mathcal{O}\!\left(N^3b^2+N^2 L b^2+N(n+1)^4+b^3\right).
 \label{eq:stream-booleansize}
\end{equation}
The first term covers the dense matrix arithmetic, including the row scan. The second covers all retained degrees and the decoding of the visited indices. The last two terms account for constructing the binary field and computing the rotations at the terminal dimension. Schoolbook arithmetic suffices for this bound. In particular, the cubic dependence on $N$ requires no fast matrix multiplication.

\paragraph{Solving for the feedback matrix.}
After the fixed row scan, we reorder the full-precision rows once. We follow the specified phase history, comparing at each stage with the exact recursion using precisely those selected rows. The contraction $\norm D<1/2$ and the bound $\norm{D^\prime}\le9/16$ give the perturbation estimate in Eq.~\eqref{eq:feedbackdifference}. For the tolerance $\tau$ chosen in Eq.~\eqref{eq:uniformroundoff}, the precision estimate in Eq.~\eqref{eq:precisionbits} gives $\log(1/\tau)=\mathcal{O}(b)$. The extra precision needed to sum a row of length $d$ is at most $\mathcal{O}(\log d)$. We use the rounded columns only to choose the permutation and retain the full-precision coefficients for the feedback calculation.

To solve Eq.~\eqref{eq:rounded-feedback-system} at the rounded phases, write $M_{\rm fb}=I-D'\widetilde Z$. By Appendix~\ref{sec:precision}, $\norm{D'\widetilde Z}<5/8$, so the singular values of $M_{\rm fb}$ lie between $3/8$ and $13/8$. We form $M_{\rm fb}^\dagger M_{\rm fb}$ and $M_{\rm fb}^\dagger C'$, and use Cholesky decomposition to factor the first matrix as a lower-triangular matrix times its adjoint. Two triangular solves, applied to every column of $M_{\rm fb}^\dagger C'$, then give the approximation to $\Omega=M_{\rm fb}^{-1}C'$ needed in $A'+B'\widetilde Z\Omega$. The positive diagonal entries of the triangular factor are the pivots used in the error analysis below. Normal equations square the condition number, so that of $M_{\rm fb}^\dagger M_{\rm fb}$ is at most $(13/3)^2<19$.

To specify the calculation being rounded, let $\mathsf L$ be the lower-triangular Cholesky factor, with positive diagonal, satisfying
\begin{equation}
 \mathsf L\mathsf L^\dagger=M_{\rm fb}^\dagger M_{\rm fb}.
 \label{eq:choleskyfactor}
\end{equation}
The exact formulas for column $j$ are
\begin{align}
 \mathsf L_{jj}
 &=\sqrt{(M_{\rm fb}^\dagger M_{\rm fb})_{jj}
         -\sum_{a<j}|\mathsf L_{ja}|^2},\label{eq:choleskypivot}\\
 \mathsf L_{ij}
 &=\frac{(M_{\rm fb}^\dagger M_{\rm fb})_{ij}
         -\sum_{a<j}\mathsf L_{ia}\overline{\mathsf L_{ja}}}{\mathsf L_{jj}},
 \qquad i>j.\label{eq:choleskycolumn}
\end{align}
The fixed-point implementation uses the already stored entries in these sums, accumulating each dot product before rounding the square root or quotient to a mesh of spacing $h_{\rm chol}$. We need to show that rounding leaves every pivot bounded away from zero; otherwise a later division could amplify the error. We do this by interpreting the computed partial factor as an exact factor of a nearby positive matrix.

Consider a Cholesky column as it is completed. In an off-diagonal factor equation, multiplying the rounded quotient by its pivot leaves a residual equal to the pivot times the quotient error. On the diagonal, squaring the rounded square root leaves a residual at most twice the unrounded pivot times the root error, plus $h_{\rm chol}^2$. Extend these residuals on the completed rows and columns by zero on the remaining square block. If the earlier pivots are bounded above by a constant, this Hermitian perturbation has norm $\mathcal{O}(d h_{\rm chol})$. Thus the computed partial factor satisfies the factorisation equations exactly for a matrix within this distance of $M_{\rm fb}^\dagger M_{\rm fb}$.

For sufficiently small $d h_{\rm chol}$, that nearby matrix is still positive definite with its smallest eigenvalue bounded below by a positive constant. The next Cholesky step acts on its Schur complement, the matrix remaining after the completed coordinates have been eliminated. To see why the spectral bounds survive, write a positive matrix in blocks as
\begin{align}
 \mathsf M&=\begin{pmatrix}M_{11}&M_{12}\\M_{12}^\dagger&M_{22}\end{pmatrix},
 \label{eq:choleskyblockmatrix}\\
 \mathsf S&:=M_{22}-M_{12}^\dagger M_{11}^{-1}M_{12}.
 \label{eq:choleskyschurdefinition}
\end{align}
Here the first block contains the eliminated coordinates, and $\mathsf S$ is their Schur complement. Completing the square gives
\begin{equation}
 x^\dagger\mathsf Sx
 =\min_y\binom{y}{x}^{\!\dagger}\mathsf M\binom{y}{x}.
 \label{eq:choleskyschurminimum}
\end{equation}
If $\kappa_-I\preceq\mathsf M\preceq\kappa_+I$, the minimum is at least $\kappa_-\norm x^2$; choosing $y=0$ bounds it above by $\kappa_+\norm x^2$. Thus the remaining matrix has the same spectral bounds. The next Cholesky pivot is the positive square root of a diagonal entry of this matrix, so it is bounded above and bounded away from zero. This closes the induction, including any initial rounding of $M_{\rm fb}^\dagger M_{\rm fb}$ in the residual.

The same quotient argument bounds the entrywise residual in each triangular solve by a constant times $h_{\rm chol}$. Since the factors have bounded inverse norms, propagating these residuals through the solves and final matrix products gives operator error at most a fixed polynomial in $d$ times $h_{\rm chol}$. Choosing $h_{\rm chol}\le\tau/\poly(d)$ with a sufficiently large fixed polynomial therefore meets the update tolerance. As $\log(1/\tau)=\mathcal{O}(b)$ and $\log d=\mathcal{O}(b)$, all required values still use $\mathcal{O}(b)$ bits. Accumulated products, sums, long division and digit-by-digit integer square root then cost $\mathcal{O}(b^2)$ Boolean operations per scalar operation.

The matrices decrease geometrically down any history. The fixed row scan costs $\mathcal{O}(d s^2(1+\log d)^2)$ Boolean gates per stage. Even implementing the full row permutation by scanning the original rows for each destination and each column takes only $\mathcal{O}(d^3 b)$ Boolean gates. Dense factorisation, substitution and the final product together cost $\mathcal{O}(d^3 b^2)$. Summing over stages gives the first term of Eq.~\eqref{eq:stream-booleansize}. The $L$ matrix--vector steps generating one requested encoder column use $\mathcal{O}(d^2 L b^2)$ gates at an active stage; summing even if we build them at every stage gives the second term.

\paragraph{Decoding at the requested depth.}
The quantum circuit does not perform the finite-field computation. Its classical evaluator receives a Fourier frequency and reconstructs the visited indices. For clarity, let $m=\max(1,n)$ be the number of bits in a field element, let $j$ index the multiplicity bit currently being decoded, and put $t=\min(s,\lfloor L/2^j\rfloor)$. After subtracting the lower multiplicity bits, the decoder of Appendix~\ref{subsec:binary-grid} finds the support by taking the rank of the $t$-by-$t$ matrix of power sums defined in Appendix~\ref{subsec:binary-grid}, solving the leading system of Eq.~\eqref{eq:visitbinarylocator}, and testing the monic polynomial at each allowed label. Gaussian elimination can be unrolled with fixed pivot scans and masked row interchanges; this takes $\mathcal{O}(t^3)$ field operations, with at most $\mathcal{O}(t)$ field inversions. Evaluating the polynomial at every label costs $\mathcal{O}(s t)$ field operations. These estimates also hold for malformed frequencies when failed inversions return a default.

Using a polynomial basis and schoolbook reduction, a field product costs $\mathcal{O}(m^2)$ Boolean gates and a field inverse costs $\mathcal{O}(m^3)$ by square-and-multiply using $a^{-1}=a^{2^m-2}$ for $a\ne0$. To sum over multiplicity bits, write $t_j=\min(s,\lfloor L/2^j\rfloor)$ for the system size at bit $j$. Since $t_j\le s$,
\begin{equation}
 \sum_j t_j^3\le s^2\sum_j t_j<2s^2L.
 \label{eq:binarydecoderworksum}
\end{equation}
The number of inversions is $\mathcal{O}(\sum_jt_j)=\mathcal{O}(L)$. Thus the repeated systems have total cost proportional to $L$, despite their changing dimensions.

To keep circuit sizes independent of the input, use one decoder with the largest label range allowed by the stage dimensions, then check that its output uses only labels allowed at the requested depth. Equivalently, the smaller individual decoders may be costed at the geometrically decreasing $s$. For the single decoder the cost is $\mathcal{O}(N^2 L m^2+L m^3)$, within the second term of Eq.~\eqref{eq:stream-booleansize}.

It remains to count the subtractions and validation checks around those systems. Subtracting lower bit contributions and rechecking the frequency does not require a search: the digit of each precomputed field power is 0 or 1. At bit $j$ only the first $\lfloor L/2^j\rfloor$ powers require subtraction modulo $2^{j+1}$. The sum of $(j+1)\lfloor L/2^j\rfloor$ is $\mathcal{O}(L)$. The final check can add a multiplicity to each selected binary coordinate $(u,h)$ modulo $2^{e_u}$; each such addition costs $\mathcal{O}(e_u)$ gates, and summing the register widths $e_u$ across all $m$ coordinates gives $\mathcal{O}(mL)$. Both operations fit the stated bound.

The field itself can be generated deterministically. Enumerate at most $2^m$ monic binary polynomials of degree $m$. For each candidate test irreducibility by iterated squaring of $X$ modulo that polynomial and taking gcds with $X^{2^i}-X$ for $i\le\lfloor m/2\rfloor$. Every reducible polynomial has an irreducible factor of degree at most $m/2$; that factor divides $X^{2^i}-X$ at its degree $i$. An irreducible polynomial passes all the tests. Each gcd uses at most $m+1$ divisions of polynomials of degree at most $m$, so $\mathcal{O}(2^m(m+1)^4)=\mathcal{O}(N(n+1)^4)$ bit operations suffice. This setup is independent of the target. The required odd powers of each label can then be generated by successive multiplication by its square, requiring $\mathcal{O}(NLm^2)$ bit operations in all.

\paragraph{Roots of unity and state preparation data.}
All the characters of the binary register group take values among the roots of unity of a common power-of-two order $M_*=2^{\lceil\log(2L+1)\rceil}=\mathcal{O}(L)$. We need not compute a trigonometric series separately for each root. Starting with angle $\pi/2$, the pair $(c_{\rm root},s_{\rm root})=(\cos\theta,\sin\theta)$ successively gives the cosine and sine of a half-angle by
\begin{subequations}\label{eq:stream-halving}
\begin{align}
 c_{1/2}&=\sqrt{(1+c_{\rm root})/2},\\
 s_{1/2}&=s_{\rm root}/(2c_{1/2}).
\end{align}
\end{subequations}
Only $\mathcal{O}(\log M_*)$ stages are needed to obtain the primitive root; $c_{1/2}\ge1/\sqrt2$ throughout. Each stage has bounded error amplification, so $\mathcal{O}(\log M_*)$ extra guard bits absorb their product. Fill the table by successive complex multiplication by the primitive root. 
If the primitive root and each complex multiplication have absolute error
at most $u$, then the error $e_k$ after $k$ multiplications satisfies
$e_{k+1}\le (1+u)e_k+2u$. Starting from $e_0=0$, this gives
$e_k=\mathcal{O}(ku)$ whenever $ku$ is bounded by a sufficiently small
constant.
A further $\mathcal{O}(\log M_*)$ guard bits therefore suffice for the whole table. Forming and writing it takes $\mathcal{O}(L b^2)$ bit operations. The constant terminal angle in Eq.~\eqref{eq:terminalattenuation} may instead be computed once by a bounded-range Taylor expansion with $\mathcal{O}(b)$ terms and schoolbook arithmetic, including an approximation to $\pi$ from Machin's formula, within $\mathcal{O}(b^3)$ work. The identity used here is
\begin{equation}
 \frac{\pi}{4}=4\arctan(1/5)-\arctan(1/239).
 \label{eq:machinidentity}
\end{equation}
Both arctangent series converge geometrically because their arguments have magnitude below one.

For each label the exponent of its character is a modular sum of the supplied phase coordinates, shifted to the common denominator $M_*$. The $\mathcal{O}(mL)$ summands have $\mathcal{O}(\log(L+1))$ bits. Even reading a complex $\mathcal{O}(b)$-bit root by scanning its $\mathcal{O}(L)$ precomputed entries costs $\mathcal{O}(Lb)$ Boolean gates. Summing these costs over the feedback labels needed on a single history fits Eq.~\eqref{eq:stream-booleansize}. In particular, supplying phases does not involve a lookup table with one entry per history.

It remains to account for the two interval lookups. Since the second must erase the bits supplied by the first, we use exactly the same cumulative integer masses and rounded rotation coefficients in both. For a nonzero dyadic amplitude, dividing its real and imaginary parts by its modulus gives the cosine and sine of its phase. The modulus is at least one grid unit, so even with guard bits for the division we need only $\mathcal{O}(b)$ bits.

For an interval of length $d_x>0$, Eq.~\eqref{eq:intervalflagangle} gives the sine and cosine of the half-angle for the flag rotation as $\sqrt{2^{h_x}/(4d_x)}$ and $\sqrt{1-2^{h_x}/(4d_x)}$, respectively, where $h_x=\lceil\log d_x\rceil$. We can thus supply both rotations without evaluating any inverse trigonometric functions. We use the default outputs of Appendices~\ref{sec:interval} and~\ref{sec:query-count}. In particular, for an empty interval both lookups encode the zero flag angle by sine zero and cosine one.

The second term of Eq.~\eqref{eq:stream-booleansize} thus covers the divisions, square roots and lookups for all $\mathcal{O}(d(L+1))$ amplitudes at each stage, including the cost of computing the fixed-point masses and cumulative sums.

\paragraph{Evaluation and generation.}
As explained in Appendix~\ref{sec:precision}, the Boolean circuit has a fixed sequence of gates for each $n,p$. The target determines the input constants, and the query determines the values computed by the gates. To count the bit operations needed to describe and evaluate this circuit, let $S$ denote the bound in Eq.~\eqref{eq:stream-booleansize}. We can number the input bits, gate outputs and memory cells with indices of length $v_{\rm id}=\mathcal{O}(n+\log(b+2))$ bits.

For evaluation we read the gates in order. Each gate specifies at most two earlier results or input bits to read, and we store one result. Since the indexed access cost is linear in the bit lengths of the index and value, the complete list takes $\mathcal{O}(S v_{\rm id})$ bits to store and $\mathcal{O}(S v_{\rm id})$ bit operations to evaluate on one input.

For generation we must also compute the indices of each gate's inputs. We reserve fixed space for each arithmetic circuit according to its operand widths and precompute the distance between successive rows of each array. This lets us locate an entry using a bounded number of additions and products of indices. Within each arithmetic circuit we can number the gates consecutively and pad the circuit to its allotted size. Allowing $\mathcal{O}(v_{\rm id}^2)$ bit operations per Boolean gate for index arithmetic and writing its description gives a total of $\mathcal{O}(S v_{\rm id}^2)$ bit operations.

To obtain Eq.~\eqref{eq:refined-table-size}, use $b=\Theta(\log(N/\eps))$ and $L=\mathcal{O}(\log n+p)$. Since $n\le N$, the first two terms in Eq.~\eqref{eq:stream-booleansize} sum to $\mathcal{O}(N^2(N+p)b^2)$. The field setup term $N(n+1)^4$ is absorbed by $N^3 b^2$, and $b^3$ is absorbed because $b=\mathcal{O}(N+p)$. For these gate-output and memory-cell identifiers, $v_{\rm id}=\mathcal{O}(v)$ with $v$ as in Eq.~\eqref{eq:refined-count-parameters}; also $p\ge1$ and $\log(n+p+1)$ differs from $\log p$ by at most $\mathcal{O}(n)$, so $v=\Theta(n+\log p)=\Theta\bigl(\log(N\log(1/\eps))\bigr)$. At fixed accuracy $b,v=\Theta(n)$; hence the Boolean gate count, the cost of one evaluation, and the cost of generating the list are $\mathcal{O}(N^3 n^2)$, $\mathcal{O}(N^3 n^3)$ and $\mathcal{O}(N^3 n^4)$, respectively. 

\begin{proof}[Completion of the proof of Theorem~\ref{thm:refined}]
By Lemma~\ref{lem:stream-rows} and Eq.~\eqref{eq:uniformhistoryerror}, the rows selected by the evaluator give $\norm D<1/2$ for the exact unitary at every depth. The phase registers of Appendix~\ref{subsec:binary-grid} distinguish degrees through $2L$ and identify the visited indices through degree $L$. Thus the recovery estimate of Lemma~\ref{lem:tail} and the encoder construction of Appendix~\ref{sec:encoder} apply at every reduction.

To obtain all three guarantees with the same oracle, we use the stricter tolerance $\eta$ required for the joint output channel. We therefore replace $128$ by $256$ in Eq.~\eqref{eq:localtolerancechoice}, increasing this constant further if needed to reserve a fixed fraction of the error allowance for elementary gates as in Appendix~\ref{subsec:binary-gates}.

Since the visit cutoff $L$ in Eq.~\eqref{eq:visitcutoffchoice} depends only logarithmically on $1/\eta$, this increases $L$ by at most an additive constant. The gate and qubit bounds in Eqs.~\eqref{eq:visitbinarygates} and~\eqref{eq:visitbinaryqubits} therefore retain the stated scaling. The query count is independent of $L$, so Eq.~\eqref{eq:querytotal} still gives at most $26J+106$ queries before final amplification and at most three times as many afterwards. Finally, with the input precision of Eq.~\eqref{eq:precisionbits}, the evaluator analysed above answers every query made by either version of the uniformly generated circuit. The same classical bounds therefore apply to both.
\end{proof}

\subsection{Compilation with fast integer arithmetic}\label{subsec:fast-bits}

We can further reduce the dependence of the compilation time on $n=\log N$ at fixed accuracy. There are two savings. Fast integer arithmetic reduces the number of Boolean gates per scalar operation. Reusing the same description of a scalar circuit also reduces the work needed to generate each gate's input indices.

For this estimate we count addition, comparison and increment of $t$-bit indices at their usual linear bit cost. We continue to charge for memory access and output according to the lengths of the indices and values. The indexed machine in the Lean development charges a quadratic cost even for index addition. The bound we derive here uses the linear cost and is separate from the schoolbook bound proved above.

At fixed accuracy $b,v_{\rm id}=\Theta(n)$. Let $\alpha>1/2$ be fixed and
write $M_\alpha(b)=b(\log(2+b))^\alpha$. OpenAI gives a fast multiplication
algorithm on multitape Turing machines~\cite{openaiIntegerMultiplication}.
Zhou gives a polynomial-time uniform bounded-fan-in Boolean circuit for
this algorithm using $\mathcal{O}_\alpha(M_\alpha(b))$ gates for the full
product of two $b$-bit integers~\cite[Proposition~3]{zhouUniformQFT}.
Division and square root have the same gate bound by the standard
reductions to multiplication~\cite{brentZimmermann}. Newton iteration doubles
the working precision at each step, so the multiplication costs sum to
$\mathcal{O}_\alpha(M_\alpha(b))$. A final product or square and comparison
give the correctly rounded integer result. For normalisation by an input-dependent
shift, a linear scan of the bits identifies the leading one and forms the
corresponding power of two. One multiplication by that power of two and a
fixed truncation implement the shift within the same bound.
The one-pass row scan and the dense matrix calculations use $\mathcal{O}(N^3)$
scalar operations on $\mathcal{O}(b)$-bit numbers. The other terms in
Eq.~\eqref{eq:stream-booleansize} cost at most $N^2\poly(n)$ gates at fixed
accuracy even with schoolbook arithmetic. The evaluator therefore uses
$S_{\rm fast}=\mathcal{O}_\alpha(N^3 n(\log n)^\alpha)$ Boolean gates.

To count the work of generating the list, we first generate one copy of each scalar circuit for each operand width, numbering the gates locally. There are only polynomially many such circuits in $n$, and polynomial-time uniformity makes this a one-time cost polynomial in $n$. For each use of a scalar circuit, we reserve consecutive global indices for its gates. We also store the indices of the bits of each operand consecutively in memory. Computing the starting positions of the input and output arrays requires only a bounded number of products of $\mathcal{O}(n)$-bit indices per scalar operation. Even with schoolbook arithmetic this takes $\mathcal{O}(n^2)$ bit operations. Reading or storing the $\mathcal{O}(n)$ indices for the operand bits fits the same bound.

Consider now a gate within this copy of the scalar circuit. If its input comes from another gate in the same copy, we add that gate's local number to the starting index of the copy. If the input is an operand bit, we read its index from the corresponding array. In either case computing and writing the index costs only $\mathcal{O}(n)$ bit operations. Summing over the scalar operations and their Boolean gates gives the generation time
\begin{equation}
 \mathcal{O}\!\left(N^3 n^2+nS_{\rm fast}+N^2\poly(n)\right)
 =\mathcal{O}_\alpha\!\left(N^3 n^2(\log n)^\alpha\right).
 \label{eq:fast-writer}
\end{equation}
With the $\mathcal{O}(b\log b)$ multiplication circuits of Harvey and
van der Hoeven~\cite{harveyVanDerHoeven}, the same argument gives
$\mathcal{O}(N^3 n^2\log n)$ bit operations. The earlier circuits of
Sch\"onhage and Strassen~\cite{schonhageStrassen} already suffice for the
$N^3 n^{2+o(1)}$ bound.

\subsection{Eliminating a larger fraction per stage}\label{subsec:fraction}

We now return to the choice of rows in Appendix~\ref{sec:rows}. There we used $s=\lfloor d/128\rfloor$ in the recursion. By doing more classical work at each level, we can eliminate $s=\lfloor d/16\rfloor$ coordinates while retaining the same contraction criterion. We now keep one extra $s\times s$ matrix. After scanning $j$ rows it bounds the Gram sum of all the rows still to come. This lets the decision at the current row account for how much of the input remains unexamined.

Let $Y$ and $Y'$ again denote the exact and numerical last $s$ columns, respectively. In this variant we require $\norm{Y'-Y}\le1/1024$, as already ensured by Eq.~\eqref{eq:matrixallowance}. Make $\norm{Y_0-Y'}\le1/1024$ by retaining $\lceil\log d\rceil+11$ fractional bits per real component, and use rows $x_i^\dagger$ of $(255/256)Y_0$. The resulting matrix is again a contraction. Set
\begin{equation}
 b_0=15/128,\quad \alpha=1/8,\quad \beta=1/64,\quad c=1/1024,
 \qquad a=\alpha(1-\beta),\quad \omega=\alpha(1-\alpha) .
\end{equation}
It suffices to inspect the first $m_0=16s\le d$ rows. Start with $R=b_0^{-1}I$ and $G_0=I$. Before deciding whether to accept row $x^\dagger$, form $G_{j+1}=G_j-xx^\dagger$. Then $G_j=I-\sum_{i\le j}x_i x_i^\dagger\succeq0$ throughout. For $y=Rx$ and $l=x^\dagger y$, put $D_+=1+\alpha l$ and $D_-=1-(1-\alpha)l$. We choose between acceptance and rejection by comparing the two resulting values of the potential below. Accept precisely when
\begin{equation}
 D_->\beta\quad\text{and}\quad y^\dagger(cI+\omega G_{j+1})y\le D_+D_- .
 \label{eq:largefraction-test}
\end{equation}
Let $A_j$ count the rows accepted after $j$ inspections. Update $R$ by Eq.~\eqref{eq:stream-update}, with $\sigma=\alpha-1$ on acceptance and $\sigma=\alpha$ on rejection. We round the result down in the positive semidefinite order as in Appendix~\ref{sec:rows}, using the same mesh $h_{\rm row}$. The initial $R=(128/15)I$ is a fixed rational; it can be used exactly in the first step, after which all stored inverses lie on the dyadic grid.

We prove that this deterministic test never decreases
\begin{equation}
 \Phi_j=A_j+(m_0-j)a-\Tr\!\big[R(cI+\omega G_j)\big].
\end{equation}
To show that one of the two decisions preserves this potential, we first compare their weighted average. This is only a proof device; the algorithm will choose the better decision deterministically. Give acceptance weight $q=\alpha\max\{0,D_--\beta\}$ and rejection weight $1-q$. The definitions imply $0\le q\le1$ and $q\ge a-\omega l$. When $q>0$, both updates are feasible. Their average unrounded inverse is at most $R$ in positive semidefinite order, because its difference from $R$ is $yy^\dagger$ times
\begin{equation}
 \frac{q(1-\alpha)}{D_-}-\frac{(1-q)\alpha}{D_+}\le0 .
\end{equation}
Indeed $q\le\alpha D_-$, and $(1-\alpha)D_+ +\alpha D_-=1$. When $q=0$ only the decreasing rejection update enters the average. We now compare the potentials, taking this same weighted average. The accepted-row count gains $q$, while the term $(m_0-j)a$ loses $a$. The change from $G_j$ to $G_{j+1}$ contributes $\omega l$, since $G_j-G_{j+1}=xx^\dagger$. Finally, replacing $R$ by an average inverse no larger than $R$ can only increase the negative trace term, because $cI+\omega G_{j+1}\succeq0$. Thus
\begin{equation}
 \mathbb E[\Phi_{j+1}^{\rm unrounded}]-\Phi_j
 \ge q-a+\omega l\ge0,
 \label{eq:largefraction-averagegain}
\end{equation}
where the expectation refers only to these two hypothetical choices.

At least one of the choices must therefore preserve the potential. When both have positive weight, their difference is
\begin{equation}
 \Phi_{j+1}^{\rm accept}-\Phi_{j+1}^{\rm reject}
 =1-\frac{y^\dagger(cI+\omega G_{j+1})y}{D_+D_-},
 \label{eq:largefraction-choicegain}
\end{equation}
before rounding. Equation~\eqref{eq:largefraction-test} selects the larger value; when $q=0$, it selects rejection. Downward rounding can only increase the chosen potential, again because $cI+\omega G_{j+1}\succeq0$. We have therefore proved $\Phi_{m_0}\ge\Phi_0$ for the deterministic scan.

Here $a=63/512$ and $(\omega+c)/b_0=113/120$, so
\begin{equation}
 A_{m_0}\ge \Phi_{m_0}\ge \Phi_0=m_0a-(\omega+c)s/b_0=(63/32-113/120)s>s .
\end{equation}
The same invariant implies $c\Tr R\le m_0$ after every initial sequence of inspected rows. On acceptance the denominator in Eq.~\eqref{eq:stream-update} exceeds $\beta$, and on rejection it is at least one. Since $b_0+\alpha+1/1024<1$, Eq.~\eqref{eq:stream-backward} applies with unchanged mesh and error bound. For the first $s$ accepted rows the true block therefore obeys
\begin{equation}
 \norm{Y_{\mathcal I}}\le(256/255)\sqrt{31/128+1/2048}+1/512<0.497 .
\end{equation}
We still use the contraction bound $1/2$ of Appendix~\ref{sec:feedback} throughout the quantum construction. The second matrix--vector product and the update of $G_j$ change only the constant in the bit cost $\mathcal{O}(ds^2(1+\log d)^2)$. For a fixed terminal cutoff the leading number of stages is now $\ln N/\ln(16/15)$ instead of $\ln N/\ln(128/127)$, a reduction by a factor of about $8.23$. To see that the floors change this count by only a bounded additive term, note that the depth-$j$ dimension with denominator $k$ lies between $(1-1/k)^jN$ and $(1-1/k)^jN+k$; the cutoff $256$ exceeds both $16$ and $128$. Larger $s$ increases the classical work per stage, so the reduction in depth is not a comparable wall-clock speedup. Alternatively, keeping $s=\lfloor d/128\rfloor$ with this second test requires inspecting only the first $16s$ rows.

\subsection{Qubit and Boolean query counts in the original OpenAI construction}\label{app:release-count}

Theorem~1.1 of Ref.~\cite{openai} gives polynomial bounds at full diamond-norm error $1/2$. We derive explicit powers for the total qubits and Boolean queries using the parameters printed in that paper. We count $O_f$ as one elementary query, as in Table~\ref{tab:general}; the width includes the oracle input register but excludes the internal implementation of $f$.

\paragraph{Qubits.}
Equations~(3.4), (3.8) and (6.3) of Ref.~\cite{openai} take the depth bound to be $J=32768(n+1)^3$ and the truncation degree to be $L=10000J$. Each phase register thus occupies
\begin{equation}
 K=(L+1)\bigl(nL+\lceil\log(L+1)\rceil\bigr)=\mathcal{O}(n^7)
\end{equation}
qubits. Although there is only one smaller recursive call per level, it is controlled by the phases of all preceding levels. Their registers must remain live. The two encoders at one level share a layout of $\mathcal{O}(K+n+\lceil\log(L+1)\rceil)$ fresh qubits. With no external control labels, Eq.~(6.4) of Ref.~\cite{openai} and the sum in its proof therefore give the programmable circuit width
\begin{equation}
 W=\mathcal{O}\!\left(J[K+n+\lceil\log(L+1)\rceil]\right)
   =\mathcal{O}(n^{10}).
 \label{eq:release-width}
\end{equation}
Compilation into Boolean queries preserves this bound. A programmable slot applies a one-qubit unitary selected by the joint value of its controls. For a circuit with $S_{\rm slot}$ such slots and gate sequences of length $\ell$, the proof of Proposition~7.2 of Ref.~\cite{openai} uses a single oracle input register of $\mathcal{O}(W+\log(S_{\rm slot}+1)+\log(\ell+1))$ bits. Both $S_{\rm slot}$ and $\ell$ are polynomial in $n$, as shown below. Each sequence is read one symbol at a time: the symbol bits are uncomputed, and the phase work qubit can be reused across slots by the proposition's error bound. Thus the copied oracle input adds at most $\mathcal{O}(W+\log n)$ qubits, rather than space proportional to the total number of symbols. The large width in Eq.~\eqref{eq:release-width} comes from the retained phase registers. At the same fixed accuracy, our construction has only $\mathcal{O}(n)$ levels, each with $\mathcal{O}(n\log(n+1))$ phase qubits, and uses $\mathcal{O}(n^2\log(n+1))$ total qubits including the oracle input register.

\paragraph{Boolean queries.}
Proposition~5.2 of Ref.~\cite{openai} uses $\mathcal{O}(L(K+n+\lceil\log(L+1)\rceil)+K)$ slots per encoder. Summing over the levels gives the slot bound in its Proposition~6.2, Eq.~(6.4):
\begin{equation}
 S_{\rm slot}=\mathcal{O}\!\left(J\,[L(K+n+\lceil\log(L+1)\rceil)+K+n]\right)
   =\mathcal{O}(n^{13}).
\end{equation}
The exponent $13$ therefore counts slots before the Boolean oracle has been introduced.

The proof of Theorem~1.1 of Ref.~\cite{openai} assigns approximation error $\eta=1/[100(S_{\rm slot}+1)]$ to each slot. Its Proposition~7.2 uses two gate sequences per slot: one for the determinant-one part of the selected unitary, and one to retain its scalar phase coherently. The proposition pads both sequences to length $\ell=\lceil K_{\rm w}(2/\eta)^3\rceil$, where $K_{\rm w}$ is an absolute constant from Lemma~7.1. At each position it reads the two bits specifying a gate symbol and makes the same two queries again to erase them. Thus the specified implementation uses
\begin{equation}
 Q_{\rm release}=2\,S_{\rm slot}\ell\,(2+2)
     =8S_{\rm slot}\left\lceil K_{\rm w}\,[200(S_{\rm slot}+1)]^3\right\rceil
     =\mathcal{O}(n^{52})
\end{equation}
Boolean queries. This is an upper bound for the released parameter choices, not a lower bound on the method or a claim about the time to construct the oracle.

For perspective, these choices are conservative even within that proof. At the same fixed accuracy, before substituting the published value of $L$, its explicit exponential tail bound is $18J(3/4)^L$ [Ref.~\cite{openai}, proof of Proposition~6.2]. Choosing $L=\lceil\log_{4/3}(1800J)\rceil$ instead keeps that error at most $1/100$. With this changed degree, $K=\mathcal{O}(n\log^2 n)$, so the same width and slot calculations give $\mathcal{O}(n^4\log^2 n)$ qubits and $S_{\rm slot}=\mathcal{O}(n^4\log^3 n)$. Also, the commutator construction in its proof of Lemma~7.1 multiplies sequence length by five while replacing an error $e$ by at most $C e^{3/2}$ for an absolute $C$. Starting with $C^2 e<1$, iteration gives sequence length $\mathcal{O}((1+\log(1/\eta))^{\log 5/\log(3/2)})$, with exponent less than four. Shortening the padding accordingly yields the conservative fixed-error bound $\mathcal{O}(n^4\log^7 n)$. These retuned bounds describe a different parameter choice from the published one, for which Eq.~(6.4) of Ref.~\cite{openai} states $\mathcal{O}((n+1)^{10})$ qubits and for which we derived the $\mathcal{O}(n^{52})$ query bound above.

\section{Relation to the Lean development}\label{sec:lean}

The accompanying Lean project~\cite{formalisation} verifies the deterministic synthesis bounds of Theorem~\ref{thm:refined} and Table~\ref{tab:general}. Under the stated accuracy assumption on the dense input matrix, the Boolean gate list written by the classical compiler computes the oracle queried by the uniformly generated elementary quantum circuit. The proof bounds the size of that list in Boolean gates, the time to generate and write it, and the time to evaluate it on any input. It proves the error bound for the channel on the data register for one use of the complete circuit and the clean-isometry and joint-channel bounds for the amplified variant.

The declaration \texttt{refined\_wire\_gen\_D} combines these guarantees.
The formal interval circuit includes the rotation workspace in its zero test, as in the derivation of Eq.~\eqref{eq:interval-coefficient-error}. The formal evaluator receives the gate count and the bit length of each gate index along with the list. The verified generation time at fixed accuracy is $\mathcal{O}(N^3n^4)$ bit operations. The faster estimate in Appendix~\ref{subsec:fast-bits} is a separate analysis of the cost of generating the gate list.

For the randomised construction of Appendix~\ref{app:subcubic-random}, Lean proves the elementary quantum error and resource bounds under the external mathematical hypotheses listed in the accompanying project documentation~\cite{formalisation}. Assuming the cited $9/4$ bound on the exponent of matrix multiplication over $\mathbb{Q}$, it proves the subcubic Boolean size and evaluation bounds for interval data containing the left endpoint $\ell_x$, length $d_x$ and phase integer $k_x$. The elementary circuit additionally queries $h_x=\lceil\log d_x\rceil$ for an occupied interval and the encoded flag angle used to erase the interval offset. Appendix~\ref{subsec:sr-compile} explains how the classical evaluator computes these two quantities, with both set to zero for an empty interval. The manuscript proof in Appendix~\ref{app:subcubic-random} covers these additional quantities. The Lean project does not yet prove the subcubic classical bounds for that extended oracle, the time for one indexed program to write the complete randomised oracle file, or uniform generation of the randomised construction's elementary quantum circuit. The project documentation lists the formal statements, their hypotheses and the scope of verification for the auxiliary results.

\section{Randomised classical compilation using fast matrix multiplication}
\label{app:subcubic-random}

The deterministic compiler of Theorem~\ref{thm:refined} has two cubic costs: selecting a contracting block by a sequence of rank-one updates, and forming the smaller feedback matrix. Fast matrix multiplication accelerates the second calculation but does not directly accelerate the first. Here we change the first calculation. We sample short gate sequences defining output bases and test a fixed block in each proposed basis by matrix multiplication. The short description of the basis is also needed by the quantum circuit: after the smaller synthesis and decoder, it must undo this change of output basis to recover the target unitary. On accepting a basis, we evaluate the feedback matrix using matrix products as well. We prove a bit-complexity bound for generating the explicit classical gate list, including the computation of the Boolean output identifiers that specify the inputs to later gates.

\begin{theorem}[Randomised subcubic compiler]\label{thm:subcubic-random}
Fix $\gamma>0$. Write $N=2^n$, $p=\lceil\log(1/\eps)\rceil$ and $r_\delta=\lceil\log(1/\delta)\rceil$, where $n\ge1$, $0<\eps\le1/2$ and $0<\delta<1/2$. For a given unitary and a sufficiently accurate dense dyadic input as in Appendix~\ref{app:model}, a randomised classical compiler constructs a bounded-fan-in Boolean circuit for one function $f$. In the indexed bit-cost model of Appendix~\ref{sec:boolean-input}, the time to construct and write its gate list, its gate count, and the time to evaluate the explicit list at one input are each at most
\begin{equation}
 C_\gamma N^{9/4+\gamma}(1+n+p+r_\delta)^{c_\gamma}
 \label{eq:sr-main}
\end{equation}
for constants independent of $n,p,\delta$ and of the target. These are worst-case bounds over the compiler's random bits. It suffices to supply $\mathcal O(n+p)$ fractional bits per real component with the input error chosen as below.

For each fixed target and input as above, with probability at least $1-\delta$ the compiled oracle works simultaneously on all phase histories. On this event a target-independent quantum circuit makes $\mathcal O(n)$ Boolean queries and achieves diamond-norm error at most $\eps$ for the channel on the data register. The variant with final amplitude amplification gives the clean-isometry and joint-output guarantees of Theorem~\ref{thm:refined} with the same oracle. The quantum circuit can be generated in time polynomial in $n+p$ and uses polynomially many qubits and elementary gates outside the oracle.
\end{theorem}

The randomised construction thus retains the linear query count and the output guarantees of Theorem~\ref{thm:refined}. For this version we establish polynomial bounds on the qubits and elementary gates. The sharper bounds in Table~\ref{tab:general} use the deterministic implementation.

At fixed accuracy and fixed failure probability, the randomised compilation cost is $\mathcal O_\eta(N^{9/4+\eta})$ bit operations for every fixed $\eta>0$. To see this, take $\gamma=\eta/2$ and absorb the polynomial in $\log N$ into $N^{\eta/2}$. The implied constant can depend on $\eta$.

\begin{proof}[Proof of Theorem~\ref{thm:subcubic-random}]
We first establish the exact matrix-product cost that we will use for both testing a basis and evaluating feedback. We then construct the finite distribution of candidate bases and show how one sampled collection suffices for all histories of the compiled oracle.

\subsection{Exact products of finite-precision matrices}
\label{subsec:sr-products}

The matrix multiplication exponent counts field operations. To use it for a classical oracle circuit we need control of the bit lengths and an algorithm for emitting the gates. We use the $9/4$ upper bound over $\mathbb Q$ proved by Amanov, van den Berg and Zuiddam~\cite[Theorem~1.1, stated for every field, with the tensor-rank definition of the exponent in Sec.~2.2]{amanovMatrixPolynomials}. Using their rational-field version of OpenAI's complex-field result~\cite{openaiMatrixMultiplication} avoids an assumption about representing arbitrary complex constants.

For any fixed $\gamma>0$ choose a fixed block side $k\ge2$ with an exact rational bilinear formula of rank $R<k^{9/4+\gamma}$. Such a $k$ exists by the definition of the exponent in terms of exact tensor rank, taking a slightly smaller exponent slack before choosing $k$. The formula takes $R$ products of pairs of linear forms in the two input blocks and recombines them linearly. All three maps have rational coefficients. The compiler may hardwire this finite formula; no advice depends on the input dimension, on the precision, or on the target. Equivalently, for rational exponent slack one can enumerate rational formulae and check the coefficient identities until one qualifies. No useful search cost as a function of $\gamma$ is asserted.

Scale dyadic inputs to integers and pad the dimension $d$ to $k^\ell$ with $\ell=\lceil\log_k d\rceil$. Choose a positive integer $D_0$ clearing all coefficients of the fixed formula and use the corresponding integer weights in each of the three maps. A height-$\ell$ product then gives $D_0^{3\ell}$ times the desired integer product: each level contributes one factor $D_0$ on each input and one on the output. Divide exactly at the root and restore the dyadic scale. If the input integers have at most $w$ bits, linear combinations on the descent increase magnitudes by at most a fixed factor per level. Leaf products double the resulting bit length, and output recombination adds at most a constant number of bits per level. All intermediate integers thus require $\mathcal O_\gamma(w+\ell)$ bits. Four real products suffice for complex inputs.

The number of scalar operations obeys $T_{\rm op}(k^\ell)\le R\,T_{\rm op}(k^{\ell-1})+\mathcal O_\gamma(k^{2\ell})$. The exact division at each final output and all scalar operations can use schoolbook Boolean arithmetic. We obtain
\begin{equation}
 d^{9/4+\gamma}\poly_\gamma(w+\log(d+1))
 \label{eq:sr-bitproduct}
\end{equation}
as a bound on Boolean gates and on the bit operations to emit them, where $\poly_\gamma$ denotes a polynomial with constants and degree allowed to depend on $\gamma$. For the emission bound we assign Boolean output identifiers locally within the product circuit, reserving padded ranges of identifiers for the recursion nodes and scalar subcircuits. We charge the conversion to global Boolean output identifiers separately when assembling the full gate list below. Subtree lengths and array strides depend only on their fixed dimensions; compute them by height. The identifiers of the inputs to each gate follow from the block indices, fixed coefficient lists and offsets at at most $\ell$ levels, with integer arithmetic on $\mathcal O_\gamma(w+\log(d+1))$ bits. Traversing the recursion and writing the resulting identifiers therefore incurs only the polynomial overhead in Eq.~\eqref{eq:sr-bitproduct}. Rectangular factors of side at most $d$ are padded with zeroes. This construction computes the dyadic product exactly; rounding, where desired, is a separate operation.

\subsection{A finite distribution of testable output bases}
\label{subsec:sr-bases}

We seek an output basis in which a fixed set of $s$ input coordinates can be eliminated with a contracting feedback block. At active dimension $d$, let $q=2^{\lfloor\log d\rfloor}$ and $s=\lfloor c q\rfloor$, where $c>0$ is an absolute dyadic constant chosen below. We leave the input coordinates fixed and mix the first $q$ \emph{output} coordinates by a $q\times q$ unitary $Q$; on the full current matrix this is left multiplication by $Q\oplus I_{d-q}$. Let $Y\in\mathbb C^{q\times s}$ be the restriction of the fixed $s$ input columns to these first $q$ output rows in the exact current unitary. Restricting a unitary to rows and columns gives $\norm Y\le1$. If $P_s$ extracts the first $s$ of the $q$ rows, the block we test is
\begin{equation}
 D_Q:=P_sQY.
 \label{eq:sr-mixedblock}
\end{equation}
After mixing, we move these first $s$ rows to the eliminated output positions with a fixed permutation $P_{\rm rows}$. Thus the full change of output basis is $P_{\rm rows}(Q\oplus I_{d-q})$; only $Q$ is sampled. We show that above an absolute dimension cutoff the compiler can sample, using a fixed polynomial number of fair bits and steps in $\log q$, a gate sequence for which
\begin{equation}
 \Pr\{\norm{D_Q}\le1/4\}\ge1/2
 \qquad\text{for each fixed contraction }Y.
 \label{eq:sr-hit}
\end{equation}

First take $Q$ Haar random, with the unitary-invariant probability distribution. We reduce the norm estimate to the case in which the columns of $Y$ are orthonormal. The polar decomposition writes $Y=V_YH_Y$, where $H_Y=(Y^\dagger Y)^{1/2}$ has norm at most one. Even if $Y$ has deficient rank, we can complete the orthonormal columns used by its polar factor to obtain an isometry $V_Y:\mathbb C^s\to\mathbb C^q$. Hence
\begin{equation}
 \norm{D_Q}=\norm{P_sQV_YH_Y}\le\norm{P_sQV_Y}.
 \label{eq:sr-polarcomparison}
\end{equation}
For fixed unit vectors on the two $s$-dimensional sides of $P_sQV_Y$, Haar invariance makes its squared matrix element distributed as the squared first coordinate of a uniform complex unit vector in dimension $q$. Normalising independent standard complex Gaussians gives upper tail $(1-x)^{q-1}$ at squared magnitude $x$.

To pass from one matrix element to the operator norm, choose a $1/4$-net on each unit sphere: a finite set within distance $1/4$ of every unit vector. The volume bound gives at most $9^{2s}$ points per net. Approximating the left and right unit vectors in a matrix element by net points changes it by at most $(1/4+1/4)\norm{P_sQV_Y}$. Thus some pair of net points attains at least half the operator norm. If that norm exceeds $1/8$, a tested matrix element exceeds $1/16$, whose square exceeds $1/256$. A union bound over at most $9^{4s}$ pairs therefore gives
\begin{equation}
 \Pr_{\rm Haar}\{\norm{D_Q}>1/8\}
 \le 9^{4s}\exp[-(q-1)/256]\le e^{-a q}
 \label{eq:sr-haar}
\end{equation}
for some $a>0$ and all sufficiently large $q$ if $4c\ln 9<1/256$.

We cannot sample a Haar unitary with a fixed finite number of bits, so we next identify the averaging property that a finite distribution must reproduce. Take $t=3\lceil\log(s+1)\rceil$. For a distribution $\mu$ of $q\times q$ unitaries, its $t$-copy averaging channel is
\begin{equation}
 \mathcal T_\mu^{(t)}(X):=\mathbb E_{Q\sim\mu}
 \bigl[Q^{\otimes t}X(Q^\dagger)^{\otimes t}\bigr],
 \qquad X\in\mathbb C^{q^t\times q^t}.
 \label{eq:sr-twirl}
\end{equation}
The Haar twirl $\mathcal T_{\rm H}^{(t)}$ is this same channel with $Q$ Haar random. It averages the action of the same unitary on all $t$ copies, which is exactly the dependence on $Q$ needed to estimate $\Tr[(D_Q^\dagger D_Q)^t]$. We will construct a finite distribution satisfying
\begin{align}
 \norm{\mathcal T_\mu^{(t)}-\mathcal T_{\rm H}^{(t)}}_\diamond
 &\le\xi,
 \label{eq:sr-twirlgoal}
 \\
 \xi&:=(64s)^{-t}.
 \label{eq:sr-twirltolerance}
\end{align}
Here $\xi$ bounds an approximation to an averaging operation used in the classical success analysis. It is distinct from the probability $\delta$ that the compiled oracle fails and from the final quantum error tolerance $\eps$.

To see why Eq.~\eqref{eq:sr-twirlgoal} suffices, first split the Haar expectation according to Eq.~\eqref{eq:sr-haar}. On the good event every singular value of $D_Q$ is at most $1/8$, and on the other event $\norm{D_Q}\le1$. Consequently
\begin{equation}
 \mathbb E_{\rm Haar}\Tr[(D_Q^\dagger D_Q)^t]
 \le s(64^{-t}+e^{-a q}).
 \label{eq:sr-haarmoment}
\end{equation}
To relate this moment to the averaging channel, let $\mathsf C_t$ be the unitary that cyclically permutes the $t$ copies of $\mathbb C^q$. The identity $\Tr[\mathsf C_t A^{\otimes t}]=\Tr(A^t)$ gives
\begin{equation}
 \begin{aligned}
 &\mathbb E_{Q\sim\mu}\Tr[(D_Q^\dagger D_Q)^t]
 =\Tr\!\left[\mathsf C_t(P_s^\dagger P_s)^{\otimes t}
       \mathcal T_\mu^{(t)}\!\left((YY^\dagger)^{\otimes t}\right)\right].
 \end{aligned}
 \label{eq:sr-moment-twirl}
\end{equation}
Thus the moment is a linear functional of the $t$-copy average. The input $(YY^\dagger)^{\otimes t}$ has trace norm at most $s^t$, while the test operator $\mathsf C_t(P_s^\dagger P_s)^{\otimes t}$ has norm at most one. Equation~\eqref{eq:sr-twirlgoal} therefore changes the Haar expectation by at most $\xi s^t$. A norm greater than $1/4$ forces the trace to exceed $16^{-t}$. Markov's inequality then bounds the bad probability by
\begin{equation}
 16^t\bigl[s(64^{-t}+e^{-a q})+\xi s^t\bigr]<1/4
 \label{eq:sr-design}
\end{equation}
beyond a fixed cutoff. Here $(s+1)4^{-t}\le(s+1)^{-5}$ and the remaining exponential dominates $s16^t$.

We now construct the finite distribution by taking a random sequence of local Clifford+$T$ gates on $n_q:=\log q$ qubits. Two estimates make this possible. We first show that averaging over a fixed finite set of two-qubit gates approaches local Haar averaging at a rate independent of $t$. We then compare a finite-gate step on an adjacent pair with a Haar-random gate on that pair, and use the convergence of this local Haar walk to Haar averaging on the full register. The resulting convergence bound will tell us how long a gate sequence is needed for Eq.~\eqref{eq:sr-twirlgoal}.

For the local gate set, start with the nine physical gates $H,T,T^\dagger$ on either site, CNOT in both directions, and the identity. For the analysis we multiply them by algebraic scalar phases to make their determinants one. We leave the identity and Hadamards unchanged and choose conjugate phases for $T$ and $T^\dagger$. We also include the two distinct inverses of the determinant-one CNOT representatives, since these representatives are not involutions in $SU(4)$. This gives $11$ algebraic elements of $SU(4)$, closed under inverses; we sample them through $11$ equally weighted slots. The corresponding physical gate is recorded with each slot. We next check the density assumption needed by the spectral-gap theorem. Single-qubit Clifford+$T$ sequences approximate arbitrary one-qubit gates up to phase~\cite{boykin}. Together with CNOT, arbitrary one-qubit gates implement every two-qubit unitary, so our physical gate set is dense up to an overall phase. Passing to determinant-one representatives leaves this projective action unchanged. Only four scalar matrices have determinant one in dimension four: $I,iI,-I,-iI$. The translates of the closure of the generated subgroup by these four scalars cover $SU(4)$. Distinct translates are disjoint and closed, so connectedness implies that the closure is all of $SU(4)$.

The theorem is stated using complex Zariski density in $SL_4(\mathbb C)$, the group of complex $4\times4$ matrices with determinant one. This density condition means that any complex polynomial in the matrix entries vanishing on the generated subgroup also vanishes on all of $SL_4(\mathbb C)$. For subgroups of $SU(4)$, this condition is equivalent to ordinary topological density, as noted explicitly in Ref.~\cite[footnote~1 to Theorem~1]{bg}. Thus the gate-density argument supplies precisely the hypothesis we need, without changing the physical gates sampled by the compiler.

We apply Theorem~1 of Bourgain and Gamburd~\cite{bg} to this fixed gate set. Its Hecke operator sums the translates of a function on $SU(4)$ obtained by multiplying the argument on the left by each gate and its inverse. The unnormalised sum has $22$ terms and leaves constant functions with eigenvalue $22$. The theorem bounds its eigenvalues on $L^2_0(SU(4))$, the square-integrable functions with zero Haar mean, by a constant $\lambda_{\rm BG}<22$. Thus the normalised average has a fixed gap below its constant eigenvalue:
\begin{equation}
 \delta_{\rm gap}:=1-\lambda_{\rm BG}/22>0.
 \label{eq:sr-localgapconstant}
\end{equation}
For our purpose, this bounds how much the local $t$-copy averaging can preserve a component that local Haar averaging removes. More precisely, let $T_{\rm loc}$ be the $t$-copy conjugation channel for a uniformly chosen local slot, and let $P$ be the local Haar-twirl projector on the same two-qubit copies. We regard these maps as operators on matrices with the Hilbert--Schmidt inner product and its associated norm,
\begin{equation}
 \langle X,Y\rangle_{\rm HS}:=\Tr(X^\dagger Y),
 \qquad \norm X_{\rm HS}:=\sqrt{\Tr(X^\dagger X)}.
 \label{eq:sr-hsconvention}
\end{equation}
Scalar phases cancel in $U^{\otimes t}\otimes\bar U^{\otimes t}$, so Haar averaging over $SU(4)$ and over $U(4)$ gives the same $P$, and the physical gates give the same $T_{\rm loc}$ as their determinant-one representatives.

To transfer the function-space bound to this channel, take a matrix $\mathsf X$ on $(\mathbb C^4)^{\otimes t}$ with $P(\mathsf X)=0$, and choose an orthonormal Hilbert--Schmidt matrix basis $\{\mathsf E_\alpha\}$. Its coefficients after conjugation define functions
\begin{equation}
 \varphi_\alpha(U):=\big\langle\mathsf E_\alpha,
    U^{\otimes t}\mathsf X(U^\dagger)^{\otimes t}\big\rangle_{\rm HS},
 \qquad U\in SU(4).
 \label{eq:sr-gap-functions}
\end{equation}
Each function has Haar mean zero because $P(\mathsf X)=0$. Let $\mathcal H$ average a function over the right translations $U\mapsto Ug$ for the eleven equally weighted local gate slots. Inversion $U\mapsto U^{-1}$ preserves Haar measure and conjugates left multiplication by $g$ to right multiplication by $g^{-1}$. Since the slots are closed under inversion, $\mathcal H$ is unitarily equivalent to the normalised Hecke average and has the same spectral gap. Right translation acts on $\mathsf X$ by conjugation with $g^{\otimes t}$. These coefficients, as $\mathsf X$ varies in $\ker P$, span a finite-dimensional invariant subspace on which $\mathcal H$ is self-adjoint. Applying the function-space bound to each coefficient and summing gives
\begin{equation}
 \begin{aligned}
 \big\langle\mathsf X,T_{\rm loc}(\mathsf X)\big\rangle_{\rm HS}
 &=\sum_\alpha\langle\varphi_\alpha,\mathcal H\varphi_\alpha\rangle_{L^2}\\
 &\le(1-\delta_{\rm gap})\sum_\alpha\norm{\varphi_\alpha}_{L^2}^2
  =(1-\delta_{\rm gap})\norm{\mathsf X}_{\rm HS}^2.
 \end{aligned}
 \label{eq:sr-gap-transfer}
\end{equation}
The two equalities use orthonormality of the matrix basis and preservation of the Hilbert--Schmidt inner product by unitary conjugation; the $L^2$ inner product uses normalised Haar measure. The channel $T_{\rm loc}$ fixes the image of $P$ and preserves its orthogonal complement, so this gives the gap bound for arbitrary matrices. Together with the identity slot of weight $1/11$, we obtain, uniformly in $t$,
\begin{align}
 I-T_{\rm loc}&\succeq\delta_{\rm gap}(I-P),
 \label{eq:sr-localgap}\\
 T_{\rm loc}&\succeq-9I/11.
 \label{eq:sr-locallower}
\end{align}
The first inequality controls eigenvalues below one on the subspace removed by $P$. For the second, the average of the conjugations in the other ten slots is self-adjoint because the slots occur with their inverses. Its norm is at most one, so its eigenvalues are at least $-1$. Including the identity slot therefore raises the lower bound to $1/11-10/11=-9/11$. Both bounds will be needed to control powers of the averaging operator.

We pass from a local gate to the full register by choosing one of the $n_q-1$ adjacent pairs uniformly along the open chain. Let $\mathcal M$ be the resulting one-step $t$-copy averaging channel, and let $\mathcal M_{\rm H}$ be the channel obtained by replacing the finite local choice by a Haar-random two-qubit gate on that pair. Averaging Eqs.~\eqref{eq:sr-localgap} and~\eqref{eq:sr-locallower} over the pairs gives
\begin{align}
 I-\mathcal M&\succeq\delta_{\rm gap}(I-\mathcal M_{\rm H}),
 \label{eq:sr-chaingapcomparison}\\
 \mathcal M&\succeq-9I/11.
 \label{eq:sr-chainlower}
\end{align}
The remaining question is how fast this Haar-random local walk approaches Haar averaging on all $n_q$ qubits. Write $P_{\rm glob}:=\mathcal T_{\rm H}^{(t)}$ for that global Haar-twirl projector; its image consists of the matrices unchanged by $t$-copy conjugation by every $q\times q$ unitary. When $3\lceil\log(4t)\rceil\le n_q$, Theorem~5, item~1, of Brand{\~a}o, Harrow and Horodecki~\cite{bhh} gives, on the orthogonal complement of this image,
\begin{align}
 I-\mathcal M_{\rm H}&\succeq\frac{I}{F(n_q,t)},
 \label{eq:sr-haarchaingap}
 \\
 F(n_q,t)&:=42500\,n_q\lceil\log(4t)\rceil^2\cdot4\,t^{5+3.1/\ln 2}.
 \label{eq:sr-haarchaingapfactor}
\end{align}
We use the theorem numbering of arXiv:1208.0692v4. The stated condition implies its Lemma~18 regime $n_q\ge\lceil2.5\log(4t)\rceil$. Applying this theorem and the Bourgain--Gamburd theorem separately also avoids the $SU(4)$ versus $U(4)$ mismatch in the printed statement of Corollary~7 of Ref.~\cite{bhh}; the equality of the local twirls was checked above.

Combining the gap comparison with the lower spectral bound now controls convergence from both sides of the spectrum. With $\delta'_{\rm gap}:=\min(\delta_{\rm gap},2/11)$, we obtain
\begin{equation}
 \norm{\mathcal M^g-P_{\rm glob}}_{2\to2}
 \le\bigl(1-\delta'_{\rm gap}/F(n_q,t)\bigr)^g.
 \label{eq:sr-hscontraction}
\end{equation}
Here $\norm{\cdot}_{2\to2}$ is the norm induced by the Hilbert--Schmidt norm of matrices. The upper bound separates noninvariant eigenvalues from one, while the $-9/11$ lower bound prevents eigenvalues near minus one from persisting under repeated steps. We require diamond-norm error in Eq.~\eqref{eq:sr-twirlgoal}. For a linear map $\Phi$ on $q^t\times q^t$ matrices, we use the bound
\begin{equation}
 \norm\Phi_\diamond\le q^t\norm\Phi_{2\to2}.
 \label{eq:sr-normtransfer}
\end{equation}
To see why the factor is $q^t$, consider first a rank-one input operator $X$ on the system and a reference of arbitrary dimension. Each of its left and right singular vectors has Schmidt rank at most $q^t$. Applying $\Phi$ to the system cannot enlarge either of the two reference subspaces, so the output $Y=(\Phi\otimes{\rm id})(X)$ has rank at most $q^{2t}$. Consequently,
\begin{equation}
 \norm Y_1\le q^t\norm Y_{\rm HS}
 \le q^t\norm\Phi_{2\to2}\norm X_{\rm HS}
 =q^t\norm\Phi_{2\to2}\norm X_1 .
 \label{eq:sr-rankone-norm}
\end{equation}
The second inequality follows by expanding $X$ in an orthonormal matrix basis on the reference and applying the Hilbert--Schmidt bound to each coefficient. Summing over the singular-value decomposition of a general input gives Eq.~\eqref{eq:sr-normtransfer}.

Since $q^t=2^{n_qt}$, the distribution of a length-$g$ random gate sequence therefore satisfies
\begin{equation}
 \norm{\mathcal M^g-P_{\rm glob}}_\diamond
 \le 2^{n_qt}\bigl(1-\delta'_{\rm gap}/F(n_q,t)\bigr)^g.
 \label{eq:sr-diamondcontraction}
\end{equation}

We can now choose a polynomial sequence length that makes this error at most $\xi$. Choose the dyadic constant $c\le2^{-15}$, which also satisfies $4c\ln9<1/256$ in Eq.~\eqref{eq:sr-haar}. Since $s\le q$, we have
\begin{align}
 \log(4/\xi)&\le2+(6+n_q)t,
 \label{eq:sr-xibits}\\
 \lceil\log(4t)\rceil^2t^{5+3.1/\ln2}&\le(t+1)^{12}.
 \label{eq:sr-tpolynomial}
\end{align}
These inequalities bound the logarithm of the required accuracy and the $t$-dependence of $F(n_q,t)$. Substituting them into Eq.~\eqref{eq:sr-diamondcontraction}, there is an integer constant $C_0$, depending only on the gate set, such that the length
\begin{equation}
 g:=C_0(n_q+1)(t+1)^{12}\bigl(3+n_qt+(6+n_q)t\bigr)
 \label{eq:sr-walklength}
\end{equation}
reaches additive twirl error at most $\xi$ whenever
\begin{equation}
 n_q\ge30,\qquad 32768\,s\le2^{n_q},\qquad
 3\lceil\log(4t)\rceil\le n_q.
 \label{eq:sr-walkregime}
\end{equation}
For our choice $t=3\lceil\log(s+1)\rceil$, these conditions hold above a fixed dimension cutoff, and $g$ is polynomial in $n_q$. A longer sequence is no worse: every further step composes the channel difference with a mixture of unitary conjugations, which fixes the Haar twirl and cannot increase the diamond norm. The scalar phases introduced for the analysis do not affect this argument. In the algorithm, however, every sampled symbol specifies its corresponding \emph{actual} Clifford+$T$ gate, including when the resulting basis later acts only on a subspace.

The ideal walk chooses a neighbouring pair and a gate slot uniformly at each step. With $K_{\rm step}=11(n_q-1)$ choices per step, a length-$g$ walk has $M=K_{\rm step}^g$ equally likely sequences of pair and gate-slot choices. Different sequences can implement the same physical operation. We must sample with a fixed number of fair bits even when $M$ is not a power of two. We use $b_{\rm draw}:=\lceil\log(4M)\rceil$ random bits to draw a uniform integer below $2^{b_{\rm draw}}$. If it is below $M\lfloor2^{b_{\rm draw}}/M\rfloor$, use its residue modulo $M$ as the sequence number. Every residue occurs equally often in this range, so conditional on this case the sequence has exactly the ideal distribution. Its base-$K_{\rm step}$ digits specify the successive steps.

The fewer than $M$ remaining integers select a fixed default sequence. Their probability is at most $M/2^{b_{\rm draw}}\le1/4$. Even if every default is bad, adding this probability to the ideal bad probability in Eq.~\eqref{eq:sr-design} gives a total below $1/2$, proving Eq.~\eqref{eq:sr-hit}. At this point we only need the constant probability of obtaining a contracting block; we have already used the twirl tolerance $\xi$ to prove that probability for the ideal walk. The local gate set, a polynomial walk-length upper bound, and the small-dimension cutoff are fixed throughout.

\subsection{Simultaneous success and compilation cost}
\label{subsec:sr-compile}

We use the phase grid of Appendix~\ref{sec:phasegrid} and the encoders of Appendices~\ref{sec:encoder}--\ref{sec:assembly}. The predetermined dimensions follow $d\mapsto d-s$. For $d$ above a sufficiently large fixed cutoff, $s\ge cd/4$, so there are $J=\mathcal O(n)$ reductions. At or below the cutoff use the terminal column circuit in Appendix~\ref{sec:assembly}, increasing its fixed number of amplification rounds so that Eq.~\eqref{eq:terminalattenuation} holds up to the new cutoff. Its query cost is still a constant. The contraction parameter used by the encoders remains $1/2$.

\paragraph{Testing a block using finite arithmetic.}
From the current numerical matrix and a candidate gate sequence, we form a dyadic approximation $\widehat D$ to $D_Q$, with $\norm{\widehat D-D_Q}\le1/64$ whenever the earlier stages have kept the current matrix within its error allowance. This only requires taking the matrix-error allowance smaller than $1/128$ and allowing the same bound for applying and rounding the candidate. In detail, each local gate acts on rows of the dense array, costing $\mathcal O(d^2)$ scalar operations; the gate sequence and its gate locations are fixed when that candidate's classical circuit is emitted. We may apply the sequence exactly to a dyadic matrix in the fixed number field $\mathbb Q(e^{i\pi/4})$: a Hadamard introduces at most one factor of two in the common denominator, and multiplication by a gate changes coefficient bit lengths by at most a constant. Here an entry is represented uniquely by four rational coefficients:
\begin{equation}
 \sum_{a=0}^3 r_a e^{ia\pi/4},\qquad r_a\in\mathbb Q.
 \label{eq:sr-numberfieldcoordinates}
\end{equation}
Products reduce to this form using $e^{i\pi}=-1$. At the end convert these four rational coordinates to dyadic real and imaginary parts, using a dyadic approximation to $1/\sqrt{2}$ (obtainable by bisection). Allow guard bits for the coefficient lengths and for converting entrywise to operator error. Numerical work for each candidate sequence costs $d^2\poly(n+p)$.

To test the norm with exact arithmetic, let $u=4\lceil\log(s+1)\rceil$ and compute $\Theta:=\Tr[(\widehat D^\dagger\widehat D)^u]$ \emph{exactly}, using Eq.~\eqref{eq:sr-bitproduct}. We accept when $\Theta<(3/8)^{2u}$, comparing integers after clearing denominators. There is no numerical matrix root. The trace is the sum of the $2u$th powers of the singular values of $\widehat D$, so the Schatten moment inequality gives
\begin{equation}
 \norm{\widehat D}\le \Theta^{1/(2u)}
       \le s^{1/(2u)}\norm{\widehat D}\le2^{1/8}\norm{\widehat D}.
 \label{eq:sr-test}
\end{equation}
If $\norm{D_Q}\le1/4$ then $2^{1/8}(1/4+1/64)<3/8$, so the test passes. If it passes, $\norm{D_Q}<3/8+1/64<1/2$. A product of $j$ dyadic matrices with $w$ bits per entry and side at most $d$ has exact entries requiring $\mathcal O(j(w+\log(d+1)))$ bits when common binary denominators are used. Here $j\le2u$, so computing the moment exactly has only polynomial bit overhead. At a passing candidate we use the transformed matrix at full working precision, not its coarse test copy. There is no requirement for rounded and exact arithmetic to select the same candidate.

\paragraph{One sampled list per depth.}
Let $b_{\rm hist}$ be an upper bound, determined by $n,p$, on the number of bits in any phase history (zero padding suffices). From the phase allocation and $J=\mathcal O(n)$, $b_{\rm hist}=\poly(n+p)$; it is not necessary to enumerate these histories. At each depth draw independently
\begin{equation}
 R_{\rm list}=b_{\rm hist}+\lceil\log(J+1)\rceil+r_\delta+2
 \label{eq:sr-R}
\end{equation}
independent candidates and hardwire the lists into the classical evaluator. A single list must work on all histories at its depth, even though each history can select a different candidate from that list.

To prove simultaneous success, first fix a realisation of all earlier lists that succeeds on all their histories. At any one current history, this fixes the exact unitary obtained using the earlier \emph{actual} basis choices, as well as its sufficiently accurate numerical approximation. The fresh candidates at the current depth are independent, and each passes with probability at least $1/2$. Their list therefore misses this fixed history with probability at most $2^{-R_{\rm list}}$.

There are at most $2^{b_{\rm hist}}$ histories at this depth. A union bound gives failure probability at most $2^{b_{\rm hist}-R_{\rm list}}$, conditional on any successful earlier lists. Averaging over those earlier lists preserves the bound. Finally, every failure has a first failing depth, so a second union bound gives
\begin{equation}
 \Pr\{\text{some history fails at some depth}\}
 \le J\,2^{b_{\rm hist}-R_{\rm list}}\le\delta.
 \label{eq:sr-allhistoriesfailure}
\end{equation}
Independence is used between candidates, whereas the union bounds also cover dependent histories. The resulting success event concerns the one classical oracle compiled for the specified target; the quantum queries use that fixed oracle throughout.

\paragraph{Feedback evaluation by exact matrix products.}
For a supplied history the evaluator uses the first passing candidate. We mix all $q$ output rows in the chosen subspace and move the first $s$ of them to the internal output positions by a fixed permutation. The only choice that depends on the history is which candidate passes. Compute the candidate arrays and select the first passing one with Boolean masks, costing $\mathcal O(R_{\rm list}d^2w)$ gates for the selection itself on $w$-bit components. Thus no scan over every possible source row for each destination and column is needed.

For the phase grid of Appendix~\ref{sec:phasegrid}, let $M_{\rm grid}$ denote the common modulus. To compute a diagonal phase, we first reduce its integer exponent modulo $M_{\rm grid}$. Starting from the sine and cosine of $\pi/2$, we use the half-angle recursion of Eq.~\eqref{eq:stream-halving} to compute the primitive root of unity. We then raise it to the reduced exponent by repeated squaring and multiplication. Each of the $\mathcal{O}(\log M_{\rm grid})$ steps amplifies a sufficiently small error by at most a constant factor, so $\mathcal{O}(\log M_{\rm grid})$ guard bits suffice. Since $\log M_{\rm grid}=\mathcal{O}(n+\log(L+1))$, the cost per phase is polynomial in $n+p$.

Write $A',B',C',D'$ for the numerical blocks of the selected matrix and round the diagonal phase matrix to $\widetilde Z$ as in Appendix~\ref{sec:precision}. Provided that the earlier stages have stayed within their matrix-error allowances, $\norm{D'\widetilde Z}<5/8$. To use fast matrix products throughout this update, we put $X=D'\widetilde Z$ and truncate the geometric series for $(I-X)^{-1}$. This gives the approximation
\begin{equation}
 A'+ B'\widetilde Z \sum_{j=0}^{m-1}X^j C' .
 \label{eq:sr-feedback}
\end{equation}
The omitted tail has norm at most $\norm{B'\widetilde Z}\norm{C'}(5/8)^m/(1-5/8)$. The prefactor is bounded by an absolute constant; choose $m=\mathcal O(1+\log(1/\tau))$ to leave at most a fixed fraction of a one-step error allowance $\tau$. Horner iteration uses $\mathcal O(m)$ exact dyadic matrix products, then we round the output once. With common denominators the numbers of bits required during the sum are $\mathcal O((m+3)(w+\log(d+1)))$, including the additions (equivalently sum after aligning all binary denominators). This costs $d^{9/4+\gamma}\poly_\gamma(n+p)$ rather than requiring an unproved stability estimate for a fast floating-point solver.

For clarity on the precision induction, the exact comparison target at the next stage uses the same selected $Q$ and the exact diagonal $Z$. Exact unitary mixing preserves the incoming operator error. Its numerical rounding, the approximation of $Z$, the geometric tail and final rounding can each be assigned a sufficiently small constant fraction of the local allowance. The resolvent bound of Eq.~\eqref{eq:feedbackdifference} then gives $e_{j+1}\le16e_j+\tau$ for the stage matrix error, with a smaller constant fraction for pre-feedback rounding if needed. Choose the tolerance $e_{\rm mat}$ in Eq.~\eqref{eq:matrixallowance} also below $1/128$, use the new $J$ and terminal amplification constant there, and set $\tau=16^{-(J+1)}e_{\rm mat}$. Equation~\eqref{eq:uniformhistoryerror} gives $e_j<e_{\rm mat}$ after every successful stage if the input error is at most $\tau$. As in Eq.~\eqref{eq:precisionbits}, $\log(1/\tau)=\mathcal O(n+p)$; entrywise rounding to $\tau$ divided by a sufficiently large multiple of $N$ gives the claimed input precision. At the end of each stage round back to this specified working mesh. The numbers of bits in intermediate exact values grow polynomially within a stage, not multiplicatively over the whole history.

\paragraph{Full cost and coherent execution.}
Each input specifies one padded history. Use fixed loops over the predetermined numbers of levels and sampled candidates, with a failure flag and fixed default if no candidate passes. Bound the widths of the stored stage outputs; on overflow set the flag rather than allowing an unbounded integer into the next stage. The crude bound on the number of bits in a product holds even on a failing path with these bounded inputs; when the earlier stages have succeeded within their error allowances, no cap is hit if the caps accommodate the bounds just proved. This makes the Boolean circuit total, with the same cost bound for malformed inputs or unsuccessful choices of the compiler's random bits.

All remaining operations fit the exponent. In particular, one requested encoder column takes $\mathcal O(L)$ matrix--vector products on $d$ rows, with $L=\mathcal O(p+\log(n+2))$. Selecting the input column, calculating its interval masses, and looking up the requested preparation data by a bounded scan each fit $d^2\poly(n+p)$ at the stage (including padding). Column norms and phases are those of the finite preparation procedure in Appendix~\ref{sec:precision}; the comparison with its ideal encoders uses only the contraction and the matrix-error allowance. For the equal-register grid the prime is of order at most $\mathcal O(N+L)$ by Bertrand's postulate; even checking every candidate by trial division costs at most $(N+L)^2\poly(n+p)$ bit operations. Newton identities and testing all allowed roots in the decoder likewise fit $N^2\poly(n+p)$. The quantum register sizes can be fixed from the preceding upper bound on that prime without performing this search in the quantum circuit generator. Terminal dimension is bounded by an absolute constant. None of these operations constructs a table with one entry for every history.

We must also supply the elementary circuit with the same interval data used in its analysis. The base interval-data oracle supplies a binary string encoding the left endpoint $\ell_x$, length $d_x$ and phase integer $k_x$. Appendix~\ref{sec:lean} gives the scope of the formal verification: the subcubic size and evaluation bounds in Lean apply to this base oracle, whereas the elementary circuit queries an extended binary string with two additional quantities. We now show why computing these quantities preserves the classical bounds. We compute the binary string before taking the parity specified by the query mask. Lemma~\ref{lem:interval} also uses $h_x=\lceil\log d_x\rceil$ and the binary encoding of the flag angle of Eq.~\eqref{eq:intervalflagangle}. Both are determined by $d_x$: for $d_x>0$, compute the bit length of $d_x-1$ and use the integer square root and angle computation of Eq.~\eqref{eq:flagangleargument}. For $d_x=0$ both quantities are zero. The two lookups in Lemma~\ref{lem:interval} consequently give the same two values for the same interval, as required for uncomputation.

Even if the starting Boolean circuit returns only a masked parity, we can recover the base preparation data: keep the input apart from the mask fixed and set the mask to each unit vector in turn. One copy of the circuit per bit gives the entire binary string, including any label carried alongside the interval data.

To see how we recover the interval length from these bits, let $Q_{\rm int}$ be the number of integers partitioned into intervals in Lemma~\ref{lem:interval} and let $B_{\rm ph}$ be its phase modulus. The Lean implementation encodes the interval data as the integer
\begin{equation}
 r_x:=k_x+B_{\rm ph}\bigl[d_x+(Q_{\rm int}+1)\ell_x\bigr].
 \label{eq:packed-data}
\end{equation}
Since $0\le k_x<B_{\rm ph}$ and $0\le d_x\le Q_{\rm int}$, we recover the length by
\begin{equation}
 d_x=\left\lfloor r_x/B_{\rm ph}\right\rfloor\bmod(Q_{\rm int}+1).
 \label{eq:packed-length}
\end{equation}
We apply this calculation to the unsigned integer represented by the returned bits, excluding any accompanying label, for every lookup type.

For interval lookups the packed record and the separate fields in
Appendix~\ref{sec:interval} encode the same data but need not have the same bits.
In addition to the length, we recover
$k_x=r_x\bmod B_{\rm ph}$ and
$\ell_x=\lfloor r_x/[B_{\rm ph}(Q_{\rm int}+1)]\rfloor$.
Between the two lookups the quantum circuit can reversibly extract the fields, use them and uncompute them with only
polynomially many gates in $n+p$.

For the parity query the evaluator retains the original bits, including any label and the packed record for an interval lookup. It appends $h_x$ and the encoded flag angle computed from the decoded length and takes the parity of this extended string with the extended mask. The circuit that undoes the change of output basis reads only the original gate-sequence bits. An all-zero string has decoded length zero, so both appended values are zero. The string length and the cost of computing the two values are polynomial in $n+p$. These copies and the final parity are inside the classical evaluator, so they multiply its cost by at most a polynomial in the fixed bit widths and add no quantum queries.

There are $\poly(n+p+r_\delta)$ candidates and levels in total. For each candidate, the only local arithmetic operations more expensive than $N^2\poly(n+p)$ are polynomially many products covered by Eq.~\eqref{eq:sr-bitproduct}. We still need to charge for converting local Boolean output identifiers to global ones and writing them. We arrange the sparse gate applications, first-passing masks and local arithmetic in fixed loops, and include the sampled gate sequences and supplied target entries as constants. A gate or memory identifier has $\mathcal O_\gamma(n+\log(n+p+r_\delta+2))$ bits, and computing and writing each identifier costs only a polynomial in these parameters. Generating the sampled lists requires only polynomially many random bits and bit operations in $n+p+r_\delta$: we sample the fixed number of random bits per sequence specified above and decode each sampled integer by division in the fixed radix $K_{\rm step}$.

To complete the emitted evaluator, we include the gate count and operand-index width in the file header so the evaluator can read the gate list without any auxiliary input beyond the oracle input string. This proves Eq.~\eqref{eq:sr-main} for construction and explicit emission. Evaluating the circuit in gate order, charging for the identifiers and for access to each stored bit, obeys the same upper bound.

Finally the change of basis at history $h$ is $P_{\rm rows}(Q_h\oplus I)$ with $P_{\rm rows}$ fixed by the stage dimensions. After the smaller synthesis and decoding, we undo the permutation, load the binary description of the gate sequence for $Q_h$ by the parity lookup of Section~\ref{ov:sec:oracleaccess}, apply the adjoints of its gates in reverse order on the designated subspace to implement $Q_h^\dagger$, and erase the description using the same lookup. The evaluator returns the actual gate sequence, including its scalar phase. This matters because $Q_h$ acts on only one subspace: changing its scalar phase would change the relative phase between that subspace and its complement.

Controlled $H$ is implemented as in Eq.~\eqref{eq:controlledhadamard}; controlled $T$ uses a clean AND, and controlled CNOT is Toffoli. We test once whether the data label is in the first $q=2^{n_q}$ positions. For each instruction we scan the $n_q-1$ adjacent pairs, apply the indicated adjoint conditional on this test and a match of the pair and gate indices, and uncompute each match. This costs $\mathcal O(n_q\log n_q)$ gates per instruction. The subspace test uses only the unchanged high bits, so computing and undoing it costs $\mathcal O(n)$ gates per level. We pad the description to the fixed length for that depth. Each recursive level of the quantum circuit thus stores one selected gate-sequence description, independent of the number of candidates and of $\delta$, and adds only a constant number of queries per level.

It remains to apply the error analysis to this circuit. Choose the more stringent of the two error allocations in Appendix~\ref{sec:assembly} from the outset, so that one oracle suffices for both output conventions. The encoders use the phase grid of Appendix~\ref{sec:phasegrid} and the binary angles of Lemma~\ref{lem:interval}. The selected-block error analysis and final amplification in Appendix~\ref{sec:assembly} apply unchanged. This final amplification uses the completed circuit twice and its inverse once. The success event already covers all retained phases, so this substitution is valid on coherent superpositions and inputs entangled with a reference. This completes the proof of Theorem~\ref{thm:subcubic-random}.
\end{proof}

\end{document}